\documentclass[a4paper,11pt]{article}
\usepackage{jheppub} % for details on the use of the package, please see the JINST-author-manual
\usepackage{lineno}
\usepackage{macros}
\usepackage{amsthm}
\usepackage[T1]{fontenc}
\usepackage[utf8]{inputenc}
\usepackage{subcaption}
\usepackage{cleveref}
\DeclareUnicodeCharacter{2010}{-}

\usepackage{listings}

\usepackage{color}
\definecolor{dark-gray}{gray}{0.20}
\definecolor{gray}{gray}{0.30}
\definecolor{light-gray}{gray}{0.80}
\definecolor{dark-red}{rgb}{0.7,0,0}
\definecolor{dark-green}{rgb}{0.1,0.4,0}
\definecolor{dark-blue}{rgb}{0.3,0.3,0.7}
\definecolor{dark-blue2}{RGB}{0, 114,178}
\definecolor{light-blue}{rgb}{0.8,0.8,1}
\definecolor{swamp}{RGB}{240, 199, 197}
\definecolor{antiquefuchsia}{rgb}{0.57, 0.36, 0.51}

\def\dd{{\mathrm{d}}}
\newcommand{\volume}{\mathrm{{\small} vol}\, }

\newcommand{\be}{\begin{equation}}
\newcommand{\ee}{\end{equation}}
\newcommand{\beq}{\begin{equation}}
\newcommand{\eeq}{\end{equation}}
\newcommand{\ba}{\begin{aligned}}
\newcommand{\ea}{\end{aligned}}

\newcommand{\bea}{\begin{eqnarray}}
\newcommand{\eea}{\end{eqnarray}}

\newcommand{\cO}{\mathcal{O}}

\newcommand{\cF}{\mathcal{F}}
\newcommand{\cI}{\mathcal{I}}

\newcommand{\cM}{\mathcal M}

\newcommand{\dP}{{\mathrm{dP}}}

\usepackage{hyperref}
\usepackage{cleveref}

\hypersetup{
	colorlinks=true,
	linkcolor=dark-blue2,
	citecolor=dark-blue2,
	urlcolor=dark-blue2,
	linktoc=section
}

\usepackage{tocloft}
\title{Bounds on the Asymptotic Growth of Field Spaces} % punny title from chatgpt: How Many Dimensions Fit in Field Space? 

\author{Naomi Gendler$^{a,b}$,}
\author{Damian van de Heisteeg$^c$, }
\author{David H. Wu$^a$}

\affiliation[a]{Jefferson Physical Laboratory, Harvard University, Cambridge, MA 01238, USA}
\affiliation[b]{Institute for Advanced Study, Einstein Drive, Princeton, NJ, USA}
\affiliation[c]{Theoretical Physics Department, CERN, 1211 Geneva 23, Switzerland}

\abstract{It has been proposed that volumes of finite regions in string theory moduli spaces grow as power laws in the radii of the regions. Using the emergent string conjecture, we argue that in $d$-dimensional theories with sufficient supersymmetry this power is no greater than $11-d$. We demonstrate this growth explicitly in a variety of settings, such as F-theory and M-theory Calabi--Yau threefold compactifications.  In the resulting theories,  the proposed bound is greatly undersaturated: when the volume of a given sector diverges, it grows at most quadratically. We compute these volume growths implementing numerical volume estimators adapted for use in field spaces with $h^{1,1}\leq 4$. For geometries with finitely generated moduli spaces, we show that for K\"ahler bases in 6d F-theory compactifications the volume must be finite for $h^{1,1} \geq 3$, while for Calabi--Yau threefolds the volume grows at most linearly for $h^{1,1} \geq 4$ and must be finite for $h^{1,1} \geq 21$. 
}

\begin{document}\emergencystretch 3em
\hypersetup{pageanchor=false}
\makeatletter
\let\old@fpheader\@fpheader
\preprint{CERN-TH-2026-319}

\maketitle

\flushbottom

\section{Introduction}
A central goal of understanding quantum gravity is to make contact with real-world observations. A conventional approach is to extract statistical signals from the known landscape of string theory compactifications. Reliable sampling of this nature requires a notion of measure over the configuration space, which includes a choice of background topology, as well as a choice of deformation parameters.  A natural measure over the space of deformations is the field space metric, but to weigh different topologies one might consider the relative volume growth rates, since total moduli space volumes are typically infinite. From this perspective, one might expect geometries with large numbers of scalar fields to dominate the measure. However, we will argue that even high-dimensional field spaces of quantum gravity exhibit slow volume growth rates.

Specifically, we define ``volume growth rate'' as the rate at which the volume of a geodesic ball embedded in moduli space grows as a function of its radius. Naively, one might expect this growth rate to scale as a power-law in the number of fields, or even exponentially with the radius. Previously in \cite{Delgado:2024skw} it was argued that the finiteness of quantum gravity favors Euclidean growth over exponential; see also \cite{Grimm:2025lip, Baines:2025upi} for related studies of moduli space volumes. Here we show something stronger: the upshot of this paper is that naive dimension counting vastly overestimates the asymptotic growth of moduli space volumes. 

We note that there are two qualitatively distinct mechanisms for slowing the volume growth rate in a moduli space: on the one hand, the moduli space may be tiled by isomorphic copies of a fundamental domain. This happens if underlying dualities relate physical theories in different parts of the parameter space. In this case, the volume is reduced by this quotient, which was the driving mechanism behind \cite{Delgado:2024skw}. On the other hand, the moduli space may pinch off in directions that allow for infinite length geodesics, effectively lowering the dimension in these regions. The latter effect is the subject of the present work.

We take two complementary approaches to establishing this fact. One is based on the general asymptotic structures of field space that are predicted by the distance and emergent string conjecture \cite{Ooguri:2006in, Lee:2019wij}. The other is utilizing volume estimators for the numerical volume growth in particular examples.

Our first observation is that the volume growth is determined by the fingerprints of infinite distance limits in a given compactification. From the emergent string conjecture \cite{Lee:2019wij} one expects such limits to be classified by decompactifications or weak string-coupling. The corresponding radion or dilaton fields cause the volume growth, hence limiting the exponent by $11-d$, where $d$ is the number of spacetime dimensions. From this asymptotic approach, we also give a general argument for bounds on the volume growth in Calabi--Yau compactifications of M/F-theory using asymptotic Hodge theory \cite{Grimm:2018ohb,Corvilain:2018lgw,Grimm:2018cpv}, resulting in at most quadratic or linear scaling in the respective vector and tensor multiplet moduli spaces.\footnote{This result concerns the volume of K\"ahler cones at fixed volume of the Calabi--Yau threefold (5d) or K\"ahler base (6d). Relaxing this condition contributes an additional factor of the radius to the volume scaling. We also stress that we consider the real K\"ahler moduli space, in contrast to the complexified moduli spaces encountered in four dimensions, whose volume has already been shown to be finite~\cite{Lu:2005bj, Todorov:2004jg}.  }  

This observation is supported by numerical analysis of specific examples. In particular, to compute the volume growth, we first discretize the field space and approximate the geodesic distances between neighboring points. We then employ a shortest path algorithm to approximate the geodesic distance between \textit{any} two points on the field space. Lastly, using numerical volume estimators, we can compute the volume of a geodesic ball and determine its growth as a function of its radius.

Our second observation concerns the volume growth of high-dimensional K\"ahler cones of Calabi--Yau threefolds. While in general we expect at most quadratic growth (on the slice of constant Calabi--Yau threefold volume), we notice for larger number of fields that the volume grows linearly or remains finite. We attribute this phenomenon to the presence of additional field theory sectors, which compactify the moduli space in those directions similar to axions in complex field spaces.\footnote{For related studies of moduli space curvature and gravity decoupling, see \cite{Marchesano:2023thx, Marchesano:2024tod, Castellano:2024gwi, Blanco:2025qom, Castellano:2026bnx, Aoufia:2026mqb, trenner2010asymptoticcurvaturemodulispaces}.} In fact, we propose that for $h^{1,1} \geq 21 $ the volume growth should always be finite. This is supported by the analysis of the volume growth using asymptotic Hodge theory. 

The rest of the paper is organized as follows. In Sec.~\ref{sec:bound}, we will provide an argument that the volume growth rate is bounded in terms of the number of extra dimensions. In Sec.~\ref{sec:MonteCarlo}, we describe our algorithm for computing volume growth rates numerically. In Sec.~\ref{sec:6d} and Sec.~\ref{sec:5d}, we will showcase a number of examples that come from compactifications of F-theory and M-theory down to six dimensions and five dimensions, respectively. In particular, we exhibit geometries whose volume grows quadratically or even slower, despite the number of fields being greater than two. In addition, we find cases where the volume is finite even in the asymptotic limit, and provide evidence that this is the case for Calabi--Yau compactifications above a threshold number of moduli.

\section{Bound on the volume growth of field spaces} \label{sec:bound}
The geometrical examples we consider in Secs.~\ref{sec:6d} and \ref{sec:5d} exhibit moduli space volumes that grow polynomially with the radius. The exponents we find, however, are smaller than those of Euclidean space of the same dimension. In this section we explain this behavior using the emergent string conjecture: the maximal exponent is set by the number of extra dimensions that can decompactify, together with a string coupling when present. 

\subsection{Volume growth bound from the emergent string conjecture}
Here we present our argument for how the volume growth of field spaces is bounded through the number of extra spacetime dimensions. In \cite{Delgado:2024skw}, it was argued that because of dualities and finiteness, the volume of field space should grow at most as Euclidean space, i.e.~$\text{Vol}(B_R)\lesssim R^{n}$, where $n$ is the number of scalars and $R$ the field space distance. Here we refine this bound to something stronger, using the structure of the moduli space: we argue for the general bound $\text{Vol}(B_R) \lesssim R^{11-d}$ for a theory in $d$ spacetime dimensions, irrespective of the number $n$ of scalar fields. 

We consider an effective field theory (EFT) living in $d$ spacetime dimensions with $n$ scalar fields $\phi^i$, with $i=1,\ldots, n$. The kinetic terms for these scalar fields read
\begin{equation}
    S = \frac{M_{{\rm pl}, d}^{d-2}}{2} \int \text{d}^d \sqrt{-g} \bigg( R - \frac{1}{2} g_{ij} \, \partial_\mu  \phi^i \, \partial^\mu \phi^j \bigg)\, .
\end{equation}
Throughout this work we refer to $\mathcal{M}$ as the field space spanned by the coordinates $\phi^i$, which we restrict to its fundamental domain when duality symmetries are at play. The coefficients $g_{ij}(\phi)$ of the kinetic terms define a metric on $\mathcal{M}$. We denote the geodesic distance between two points $\phi_1 ,\phi_2 \in \mathcal{M}$ computed by this metric as $d(\phi_1,\phi_2)$. In order to define the volume growth of field space, let us fix a reference point $\phi_0 \in \mathcal{M}$ and take all points within a geodesic distance $R$ from it. This defines a finite region inside field space
\begin{equation}
    B_R = \{\phi \in \mathcal{M} \ | \ d(\phi, \phi_0)\leq R \}\, .
\end{equation}
In other words, $B_R$ is a geodesic ball in field space of radius $R$ centered at $\phi_0 \in \mathcal{M}$. Since we are mainly interested in the asymptotic growth of $\text{Vol}(B_R)$ with $R$, we suppress the dependence on $\phi_0$. 

Let us now consider the points $\phi\in \mathcal{M}$ that lie far away from $\phi_0$. According to the distance conjecture \cite{Ooguri:2006in}, we expect an infinite tower of states to become light as we move $\phi$ further and further away. In fact, the emergent string conjecture \cite{Lee:2019wij} predicts that these towers should either correspond to a decompactification limit to a higher-dimensional theory, or an emergent string limit where a single fundamental string becomes tensionless. Turning this around, the geometry of the field space is dictated by the nature of the infinite distance limit, and should be governed by the radion fields and string coupling associated to the infinite distance limit. Since within superstring theory we expect at most $11-d$ radions or $10-d$ radions and a dilaton, we expect that the growth rate of the volume should be dominated by the growth of these fields. Furthermore, as shown in \cite{Delgado:2024skw}, we expect dualities to render volume growth in any other field directions finite. Dualities therefore lead to a Euclidean volume growth in the directions of the dilaton and radions.  Hence, we expect a bound
\begin{equation}\label{eq:bound}
    \text{Vol}(B_R) \lesssim R^{11-d}\, .
\end{equation}
In other words, if the volume growth had a larger exponent than $11-d$, then there would be additional directions in which we could take an infinite distance limit, on top of the radion and dilaton fields already present. These directions then should come with their own towers which, according to the emergent string conjecture, should be realized by KK modes or string excitations. 

This bound is stronger than the compactifiability criterion put forward in \cite{Delgado:2024skw}, which only bounded the volume growth by $R^n$, where the number $n$ of scalars could be arbitrarily large. Whereas that argument only required finiteness of quantum gravity \cite{Vafa:2005ui, Acharya:2006zw}, and in particular the number of ground states, our argument instead relies on the emergent string conjecture. Our bound \eqref{eq:bound} becomes significantly more restrictive in the case of large-dimensional field spaces: where \cite{Delgado:2024skw} only requires Euclidean volume growth for an $n$-dimensional field space, our bound \eqref{eq:bound} implies that its volume can grow at most like $(11-d)$-dimensional Euclidean space. For instance, consider a Calabi--Yau threefold compactification of M-theory: for the Calabi--Yau threefold with the largest known Hodge number $n=h^{1,1}=491$, we still expect at most a $6$-dimensional volume growth of the vector multiplet moduli space; in fact, we find that its volume remains finite with the radius, as we will explain in section \ref{sec:5d}. For general Calabi--Yau threefolds we find at most quadratic volume growth.

\subsection{Further evidence and caveats}\label{ssec:evidence}
Given the volume bound \eqref{eq:bound}, let us now give some further motivation for it, and also point out some possible caveats.

Let us begin by considering the bound \eqref{eq:bound} in some examples. To warm-up, we first consider 10d Type IIA string theory as a trivial example, whose moduli space is spanned by the dilaton and hence given by the real line $\mathcal{M} = \mathbb{R}$. The volume grows therefore linearly with the diameter, which in one direction corresponds to the weak-coupling limit of Type IIA string theory, while the other direction yields the decompactification limit to 11d M-theory. 

As a second example, we take M-theory compactified on a Klein bottle down to a 9d $\mathcal{N}=1$ supergravity, or equivalently an asymmetric orbifold of Type IIA on $S^1$; this setting was previously considered in \cite{Aharony:2007du,Hellerman:2005ja}; see also \cite{Delgado:2024skw} for its volume analysis. Now the moduli space is given by $\mathcal{M} = \mathbb{R}^2/\mathbb{Z}_2$, whose volume grows quadratically. Again, this agrees with the bound \eqref{eq:bound} for a theory in $d=9$ dimensions. The possible infinite distance limits correspond to the combinations of decompactification limits to 10 and 11 dimensions, or weak string-coupling possibly combined with a decompactification to 10 dimensions. 

However, a given theory does not need to saturate the bound \eqref{eq:bound} with the volume growth of its moduli space. In fact, this is often times the case for moduli spaces parametrized by complex scalar fields. For instance, consider 10d Type IIB string theory, which has a two-dimensional moduli space parametrized by the axio-dilaton $\tau = a+i e^{-\phi}$ with metric
\begin{equation}
    ds^2 = \dd\phi^2 + e^{2\phi} \dd a^2 \, .
\end{equation}
In the limit $\phi \to -\infty$, the circle parametrized by the axion as $-\tfrac{1}{2} \leq a \leq \tfrac{1}{2}$, has a radius that goes to zero exponentially fast; and hence, this part of the moduli space actually contributes a finite amount to its volume, instead of a power-law divergence. On the other hand, the limit $\phi \to \infty$ seems much more problematic: the circle radius diverges exponentially, and therefore the volume would grow exponentially with $R$. However, this is where SL$(2,\mathbb{Z})$ duality of Type IIB string theory comes to the rescue, restricting the axio-dilaton to $|\tau|\geq 1$ and hence bounding $\phi$ from above. In fact, this was precisely one of the motivating examples of \cite{Delgado:2024skw} that uses the so-called compactifiability of moduli spaces to argue for the emergence of dualities. As an aside, dualities on the K\"ahler moduli space may play a similar role: according to the Kawamata--Morrison conjecture, any infinitely-generated K\"ahler cone is tiled by a finitely generated fundamental domain (see \cite{Brodie:2020fiq,Brodie:2021ain,Brodie:2021nit,Gendler:2022qof} for examples). This fact may restrict fast volume growth, but we leave a full investigation of this to future work.

The last example already hints at a broader question about our bound \eqref{eq:bound} on the volume growth: how do other scalar fields, in addition to the radion and dilaton fields realizing the infinite distance limit, contribute to the volume? For instance, instead of $f(\phi)=e^{-2\phi}$, we could imagine a moduli space whose axion circle grows power-law in radius, e.g.~$f(\phi) \sim \phi^2$ for large $\phi$. In this case, the moduli space looks asymptotically like $\mathbb{R}^2$, so its volume would grow quadratically, and hence violate the bound \eqref{eq:bound} for a theory in $d=10$ dimensions. However, such a moduli space would also be in direct contradiction with the distance conjecture \cite{Ooguri:2006in}: we could wind around the axion circle whilst keeping $\phi$ fixed but large, and thus move a parametrically large distance without having a tower of states that becomes light.

The same logic can be extended to more general moduli spaces. Take a collection of radion and dilaton fields that realize the volume growth \eqref{eq:bound}, and consider the submanifold spanned by the remaining scalar fields. Let us assume that it has finite volume, but that there is some infinite distance limit along the radion and dilaton fields for which the volume of this submanifold grows; otherwise, its volume is bounded and hence cannot increase the power-law growth. Then we can consider a path within this submanifold whilst keeping the radion and dilaton fields fixed but large. In this way, we can realize an arbitrarily large super-Planckian distance, and hence a trajectory inside the submanifold should be an infinite distance limit as well. Thus, according to the emergent string conjecture it should contribute a radion or dilaton field to the set of infinite distance fields, which would thereby increase the exponent of the volume growth above $11-d$. 

While the above explanation provides a heuristic intuition for why the volume cannot grow faster than $(11-d)$-dimensional Euclidean space, it should be taken with a grain of salt. The most obvious caveat is that the moduli space does not need to factorize between the infinite distance fields and the compact directions, but it should rather be viewed as some sort of fibration. For this reason, geodesics do not need to keep the radion and dilaton fields fixed, but they can vary as we move across the submanifold spanned by the other moduli. In principle, this could drastically shorten the geodesic length between two points in the submanifold, potentially rendering it finite even as we send the radion and dilaton fields to infinity.

Instead of addressing this issue for general forms of geometries, in this work we will consider explicit settings where the number of fields can largely exceed the power-law growth rate expected from the possible infinite distance limits. Specifically, in sections \ref{sec:6d} and \ref{sec:5d} we turn to F-theory and M-theory compactifications on (elliptic) Calabi--Yau threefolds. The moduli space of the resulting 6d/5d supergravity theories factorizes between a tensor/vector multiplet sector and a hypermultiplet sector. The global metric and domain of the hypermultiplet moduli space are not known in general, so we cannot reliably compute its volume. On the other hand, the tensor/vector multiplet moduli space is fully determined by the K\"ahler moduli space associated to the compactification geometry, so we choose to restrict to this sector. As we will discuss, from the classification of infinite distance limits we expect at most linear or quadratic volume growths for these sectors respectively. However, the Hodge numbers of these geometries determine the dimension of these moduli spaces; from this one would naively expect volume growths like $\mathcal{O}(100)$-dimensional Euclidean space to be possible. Nevertheless, we give general arguments and consider explicit examples (both analytically and numerically), showing that in both cases we expect only linear or quadratic volume growth rates with the diameter. 

Finally, while much of our focus lies on theories with sufficient supersymmetry, in less-supersymmetric cases one could encounter scalar potentials for the moduli fields. On the one hand, the scalar potentials can restrict the moduli fields to a minimum by giving them a vacuum expectation value, making the notion of volume growth irrelevant. However, one could also consider a so-called pseudo-moduli space, where we can explore only regions where $V \leq \Lambda^2 M_{\rm pl}^{d-2}$ for the moduli fields, with $\Lambda$ some cut-off scale associated to the EFT.\footnote{See \cite{Hebecker:2018vxz,Scalisi:2018eaz, vandeHeisteeg:2023uxj} for constraints imposed by the infinite distance behavior of the quantum gravity cut-off scale $\Lambda$.} Similar to the situation without scalar potentials, we could then consider the volume growth of these pseudo-moduli spaces. While we would presumably expect the power-law growth again to be bounded by $11-d$, it would be interesting to investigate the interplay with the scalar potential in future work. For instance, compared to the case with $V=0$, turning on a potential may break duality symmetries, such that one should consider the so-called marked moduli space \cite{Raman:2024fcv} or Teichm\"uller space instead of the usual fundamental domain. This may drastically alter the volume growth, as for instance the upper-half plane has exponential volume growth, while its SL$(2,\mathbb{Z})$ fundamental domain has finite volume, cf.~\cite{Delgado:2024skw, Grimm:2025lip}; it would be interesting to understand how this is resolved, also from the point of view of the general expectation from finiteness of Euclidean volume growth of \cite{Delgado:2024skw}.

\section{Numerical volume estimators}\label{sec:MonteCarlo}

We now explain the numerical techniques used to compute the volumes of geodesic balls in a moduli space. There are only three ingredients needed for such a computation: 1) the coordinate description of the moduli space; 2) the metric on the moduli space; and 3) a numerical domain sufficiently large to contain the geodesic ball of interest. With such geometric information, we approximate the moduli space with a graph. Then, via a shortest-path algorithm, we can approximate the geodesic distance between any two points in the moduli space. Lastly, we can approximate the volume of the moduli space with a numerical volume estimator.\footnote{The relevant code that computes the volumes of moduli spaces can be found in the ancillary files along this paper.}

Consider an $n$-dimensional Riemannian manifold $\cM$ with (local) coordinates $\phi^i$ where $i=1,\dots,n$ and a metric $\dd s^2=g_{ij}(\phi)\dd \phi^i\dd \phi^j$. Then, the geodesic ball with radius $R$ centered at $\phi_0\in \cM$ is defined as
\begin{equation}
    B_R(\phi_0)=\big\{\phi\in \cM\, \vert\, d_{g}(\phi_0,\phi)\leq R\big\}\,,
\end{equation}
where $d_g(\phi_0,\phi)$ denotes the geodesic distance, associated with the metric $g$, between $\phi_0$ and $\phi$.
While the volume of a geodesic ball at finite radius (e.g., $R\lesssim \cO(1)$) depends on the choice of $\phi_0$, its asymptotic behavior is independent of $\phi_0$. 
Hence, in the following discussions, we will not emphasize its dependence in $\volume(B_R)$. The volume of this geodesic ball is then
\begin{equation}
\label{eq:geodesic ball volume}
    \volume(B_R)=\int_{B_R}\sqrt{\det g_{ij}}\dd^n \phi\,.
\end{equation}

\subsection{Grid sampling}
With the coordinates and metric specified for $\cM$, to carry out the numerical computation of \cref{eq:geodesic ball volume}, we lastly specify the finite computational domain of the integral $\Omega\subset \mathbb{R}^n$ and sample a collection of points 
\begin{equation}
    V=\{\phi^i_A\}_{A=1}^N\subset \Omega\,.
\end{equation}
We can choose to sample these points from a regular lattice, a random sequence, or an ordinary Monte Carlo sample. Additionally, points that do not lie within the moduli space are assigned zero integration weight. Such points are also excluded from the graph which we later use for shortest-path calculations. For the implementations below, we will primarily use a regular Cartesian grid (in suitable coordinates) together with a fixed local neighborhood graph.

It is often the case that a particular choice of coordinates may not be the most optimal for numerical sampling, e.g., the K\"ahler parameters $X^I$ relevant for the parametrization of the K\"ahler 2-form in Calabi--Yau threefold compactifications of M-theory where $I=1,\dots,n+1$. The metric is then simply $G_{IJ}=-\frac12 \partial_I\partial_J\log \cF$ in these coordinates. However, as the volume is independent of the choice of local coordinates, we can introduce coordinates $\phi^\alpha$ together with a coordinate map $X^I=X^I(\phi)$ that, in the case of M-theory compactified on Calabi--Yau threefolds, better parameterize the constant-volume moduli space. Then, the metric in the $\phi^i$ coordinates is the pullback of the original metric in the $X^I$ coordinates
\begin{equation}
    g_{ij}(\phi)=G_{IJ}(X(\phi))\partial_i X^I\partial_j X^J\,,
\end{equation}
where $i,j=1,\dots,n$ while $I,J=1,\dots,n+1$.
Consequently, the volume measure becomes
\begin{equation}
    \dd \,\volume_{g}=\sqrt{\det g_{ij}}\dd^{n}\phi\,.
\end{equation}

In the case of M-theory compactified on Calabi--Yau threefolds, we can introduce the projective coordinates $\phi^i=X^i/X^{n}$ such that the prepotential can be expressed as $\cF=(X^{n+1})^3P(\phi)$. Restricting to the constant-volume slice $\cF=1$ then amounts to 
\begin{equation}
    X^{n+1}=P(\phi)^{-1/3}\,,\qquad X^i=\phi^iP(\phi)^{-1/3}\,,
\end{equation}
where $P(\phi)>0$ can be found explicitly for a given Calabi--Yau threefold.
We choose to parameterize $\phi^i$ via introducing logarithmic coordinates 
\begin{equation}
    \phi^i=e^{u^i}\,.
\end{equation}
To capture the shape of the Calabi--Yau threefold and extend the numerical sampling into regions with large coordinate hierarchies, we can then parameterize $u^i$ as
\begin{equation}
    u^i=u_0\sinh(s^i)\,,
\end{equation}
where we define a uniform numerical grid in the variables $s^i$ over a box of size $[-R,R]^{n}$. Hence, $s^i$ will be the choice of coordinates we work with for these theories in which the volume measure becomes
\begin{equation}
    \dd\, \volume=\sqrt{\det g(\phi(s))}\prod_{i=1}^n[u_0\phi^i(s)\cosh(s^i)]\dd^n s\,.
\end{equation}

With the sampled points in a choice of coordinates, we can represent the moduli space by a weighted graph. Namely, each sampled point $\{\phi^i_A\}$ defines a vertex, and nearby vertices are connected by edges. For example, in the present case where the points are sampled from a Cartesian grid, each interior vertex is connected to $3^n-1$ vertices in the adjacent lattice cells.
Namely, for a grid spacing $h$, the allowed edges are specified $h\mathbf{m}$ where $\mathbf{m}\in\{-1,0,1\}^n\backslash \{0\}$. This gives an undirected and sparse graph. More generally, we can also enlarge the stencil $k$, parameterizing the connectivity of the graph, to include additional primitive grid directions $\mathbf{m}\in\mathbb{Z}^n$ where $|\mathbf{m}|\leq k$ and $\mathrm{gcd}(|m_1|,\dots,|m_n|)=1$ with $|\mathbf{m}|=\mathrm{max}_i|m^i|$ denoting the maximum norm. Here, $h$ controls the spatial resolution while $k$ controls the admissible directions of the graph edges. The purpose of using these local vertices and edges is to approximate the continuum geometry while avoiding numerical shortcuts from non-local connections. In all such cases, our final results are chosen with a sufficient small $h$ and large $k$ such that the volume growth in the asymptotic regime becomes numerically stable. For a detailed convergence test, see \cref{sec:convergence}.

Hence, the graph is now represented by $G=(V,E)$.
The same construction can also be applied to moduli spaces where only a local descriptions are available, such as a local metric within each chamber of an extended K\"ahler cone. To do so, we sample within each chamber separately using the prescription above. The local graph representations are then glued across the common interfaces by identifying the sampled points representing the same physical point, as one does in patching local coordinates together via transition maps. It is also sufficient to connect sufficiently nearby vertices on the two sides of the interface. In this case, when an edge connects two vertices across different chambers, the weight (which we will discuss below) is evaluated piecewise with each local metric.

\subsection{Approximation of geodesic distance}

The next step is to assign weights to each edge in the weighted graph. The weight of an edge $e_{AB}$ connecting two vertices $\phi_A$ and $\phi_B$ is simply the geodesic distance between these two points which can be computed as
\begin{equation}
    d_g(\phi_A,\phi_B)=\mathrm{inf}_{\substack{\gamma(0)=\phi_A\\ \gamma(1)=\phi_B}}\int_0^1\sqrt{g_{ij}(\gamma(\tau))\dot{\gamma}^i(\tau)\dot{\gamma}^j(\tau)}\dd\tau\,.
\end{equation}
For neighboring vertices, we can approximate this distance using the coordinate segment $\gamma_{AB}(\tau)=\phi_A+\tau\Delta_{AB}$ with $\Delta_{AB}^i=\phi^i_B-\phi^i_A$ and $\tau\in[0,1]$ such that the length is
\begin{equation}
    L(\phi_A,\phi_B)=\int_{0}^1\sqrt{(\Delta_{AB}^T)^ig_{ij}(\gamma_{AB}(\tau))\Delta_{AB}^j}\,\dd\tau\,.
\end{equation}
When $N\gg 1$, computing this integral along every local edge is computationally expensive. Hence, when the sampling is sufficiently dense and $\cM$ has a smooth metric, the metric between sufficiently nearby points can be approximated by
\begin{equation}
    \big(\overline{g}_{AB}\big)_{ij}=\frac12 \big[g_{ij}(\phi_A)+g_{ij}(\phi_B)\big]\,.
\end{equation}
Then, the weight of this edge can be computed as\footnote{One can also improve precision by approximating the metric at the midpoint, or use a higher-order quadrature approximation.}
\begin{equation}
    w(e_{AB})=\sqrt{\Delta_{AB}^T\overline{g}_{AB}\Delta_{AB}}\,.
\end{equation}

\subsubsection*{Shortest path problem}

With the above weighted graph constructed, computing the graph approximation to the geodesic distance between $\phi_0$ and $\phi_f$ amounts to the following minimization process
\begin{equation}
    d_{G}(\phi_0,\phi_f)=\min_{P: \phi_0\to \phi_f}\sum_{(\phi_A,\phi_B)\in P}w(x_A,x_B)\,,
\end{equation}
where the minimum is taken over all graph paths $P$ connecting $\phi_0$ to $\phi_f$.

To find such a minimum path, we will make use of \textit{Dijkstra's algorithm}. Dijkstra's algorithm computes this minimum by assigning to each vertex $v\in V$ a tentative distance $\tilde{d}(v)$. The algorithm starts by assigning the $\tilde{d}(v)$ at $x_0$ to 0 while all other vertices have infinite distances. At each step, the algorithm selects the unvisited vertex $v$ with the smallest tentative distance. The value $\tilde{d}(v)$ is then finalized, since the non-negativity of the edge weights guarantees that no path passing through a vertex of larger tentative distance can subsequently produce a shorter route to $v$. For every neighbor $u$ of $v$, the algorithm tests whether the path from $x_0$ to $u$ through $v$ is shorter than the best path found previously. This is the relaxation step, namely $\tilde{d}_{\rm new}(u)=\min (\tilde{d}(u),\tilde{d}(v)+w(e_{uv}))$. If $\tilde{d}(v)+w(e_{uv})<\tilde{d}(u)$, then $\tilde{d}(u)$ is replaced by $\tilde{d}(v)+w(e_{uv})$. (At the same time, $v$ becomes the predecessor of $u$. The predecessor data allow the shortest path itself to be reconstructed after the algorithm terminates.)

\begin{figure}
    \centering

\tikzset{
    every picture/.style={line width=0.75pt},
    sample point/.style={
        circle,
        draw=blue!70!black,
        fill=blue!65,
        line width=0.6pt,
        inner sep=0pt,
        minimum size=7.5pt
    },
    in ball point/.style={
        sample point,
        draw=red!55!black,
        line width=1.15pt
    },
    source point/.style={
        circle,
        draw=red!55!black,
        fill=red!80,
        line width=1.2pt,
        inner sep=0pt,
        minimum size=9pt
    },
    target point/.style={
        circle,
        draw=red!55!black,
        fill=blue!65,
        line width=1.4pt,
        inner sep=0pt,
        minimum size=9.5pt
    },
    knn edge/.style={
        draw=black!38,
        line width=0.55pt,
        shorten <=3.5pt,
        shorten >=3.5pt
    },
    shortest path/.style={
        draw=red!85!black,
        line width=2.1pt,
        -{Latex[length=2.5mm,width=1.7mm]},
        shorten <=3.5pt,
        shorten >=3.5pt
    },
    edge weight/.style={
        fill=white,
        fill opacity=0.91,
        text opacity=1,
        inner sep=0.8pt,
        font=\tiny
    },
    path weight/.style={
        fill=white,
        fill opacity=0.96,
        text opacity=1,
        text=red!85!black,
        inner sep=1pt,
        font=\scriptsize\bfseries
    }
}
\begin{tikzpicture}[x=0.70pt,y=0.70pt,yscale=-1,xscale=1]

% ------------------------------------------------------------------
% Open boundary of the moduli-space region
% ------------------------------------------------------------------

\draw[line width=0.9pt]
    (24,14)
    .. controls (163,52) and (276,45) .. (328,47)
    .. controls (380,49) and (529,56) .. (624,19);

\draw[line width=0.9pt]
    (23,24)
    .. controls (84,76) and (115,109) .. (115,148)
    .. controls (115,187) and (46,255) .. (18,278);

\draw[line width=0.9pt]
    (39,280)
    .. controls (108,242) and (268,251) .. (310,251)
    .. controls (352,251) and (522,251) .. (627,287);

\draw[line width=0.9pt]
    (623,34)
    .. controls (598,45) and (571,133) .. (575,163)
    .. controls (579,193) and (586,214) .. (633,267);

% ------------------------------------------------------------------
% Sampled vertices
% ------------------------------------------------------------------

\coordinate (v01) at (125,73);
\coordinate (v02) at (175,62);
\coordinate (v03) at (228,78);
\coordinate (v04) at (282,65);
\coordinate (v05) at (338,76);
\coordinate (v06) at (395,64);
\coordinate (v07) at (455,80);
\coordinate (v08) at (520,72);

\coordinate (v09) at (140,120);
\coordinate (v10) at (200,110);
\coordinate (v11) at (258,125);
\coordinate (v12) at (325,113);
\coordinate (v13) at (390,122);
\coordinate (v14) at (455,115);
\coordinate (v15) at (520,135);

\coordinate (v16) at (145,178);
\coordinate (v17) at (205,170);
\coordinate (v18) at (265,185);
\coordinate (p0)  at (310,155);
\coordinate (v19) at (365,175);
\coordinate (v20) at (430,165);
\coordinate (v21) at (500,185);

\coordinate (v22) at (170,225);
\coordinate (v23) at (235,232);
\coordinate (v24) at (300,220);
\coordinate (v25) at (370,230);
\coordinate (v26) at (440,218);
\coordinate (q)   at (510,230);

% ------------------------------------------------------------------
% Undirected union k=3 nearest-neighbor graph
% ------------------------------------------------------------------

\draw[knn edge]
    (v11) --
    node[edge weight,sloped,below,pos=0.42] {15}
    (p0);

\draw[knn edge]
    (p0) --
    node[edge weight,sloped,above,pos=0.50] {5}
    (v12);

\draw[knn edge]
    (p0) --
    node[edge weight,sloped,above,pos=0.58] {12}
    (v18);

\draw[knn edge]
    (v24) --
    node[edge weight,sloped,above,pos=0.50] {11}
    (p0);

\draw[knn edge]
    (q) --
    node[edge weight,sloped,above,pos=0.58] {13}
    (v15);

\draw[knn edge]
    (q) --
    node[edge weight,sloped,above,pos=0.50] {14}
    (v26);

\draw[knn edge]
    (v01) --
    node[edge weight,sloped,below,pos=0.58] {7}
    (v02);

\draw[knn edge]
    (v01) --
    node[edge weight,sloped,below,pos=0.42] {7}
    (v09);

\draw[knn edge]
    (v01) --
    node[edge weight,sloped,above,pos=0.50] {14}
    (v10);

\draw[knn edge]
    (v02) --
    node[edge weight,sloped,below,pos=0.58] {8}
    (v03);

\draw[knn edge]
    (v02) --
    node[edge weight,sloped,above,pos=0.42] {10}
    (v10);

\draw[knn edge]
    (v03) --
    node[edge weight,sloped,above,pos=0.50] {11}
    (v04);

\draw[knn edge]
    (v03) --
    node[edge weight,sloped,above,pos=0.58] {9}
    (v10);

\draw[knn edge]
    (v11) --
    node[edge weight,sloped,below,pos=0.42] {8}
    (v03);

\draw[knn edge]
    (v04) --
    node[edge weight,sloped,above,pos=0.50] {6}
    (v05);

\draw[knn edge]
    (v04) --
    node[edge weight,sloped,below,pos=0.58] {11}
    (v12);

\draw[knn edge]
    (v05) --
    node[edge weight,sloped,below,pos=0.42] {8}
    (v06);

\draw[knn edge]
    (v05) --
    node[edge weight,sloped,below,pos=0.50] {4}
    (v12);

\draw[knn edge]
    (v06) --
    node[edge weight,sloped,above,pos=0.58] {13}
    (v07);

\draw[knn edge]
    (v06) --
    node[edge weight,sloped,below,pos=0.42] {13}
    (v13);

\draw[knn edge]
    (v07) --
    node[edge weight,sloped,below,pos=0.50] {14}
    (v08);

\draw[knn edge]
    (v07) --
    node[edge weight,sloped,below,pos=0.58] {9}
    (v14);

\draw[knn edge]
    (v08) --
    node[edge weight,sloped,above,pos=0.42] {17}
    (v14);

\draw[knn edge]
    (v08) --
    node[edge weight,sloped,below,pos=0.50] {13}
    (v15);

\draw[knn edge]
    (v09) --
    node[edge weight,sloped,below,pos=0.58] {10}
    (v10);

\draw[knn edge]
    (v09) --
    node[edge weight,sloped,below,pos=0.42] {7}
    (v16);

\draw[knn edge]
    (v10) --
    node[edge weight,sloped,above,pos=0.50] {12}
    (v11);

\draw[knn edge]
    (v17) --
    node[edge weight,sloped,below,pos=0.58] {10}
    (v10);

\draw[knn edge]
    (v14) --
    node[edge weight,sloped,below,pos=0.42] {16}
    (v13);

\draw[knn edge]
    (v13) --
    node[edge weight,sloped,below,pos=0.50] {9}
    (v19);

\draw[knn edge]
    (v13) --
    node[edge weight,sloped,above,pos=0.58] {11}
    (v20);

\draw[knn edge]
    (v15) --
    node[edge weight,sloped,below,pos=0.42] {12}
    (v14);

\draw[knn edge]
    (v14) --
    node[edge weight,sloped,above,pos=0.50] {6}
    (v20);

\draw[knn edge]
    (v15) --
    node[edge weight,sloped,below,pos=0.58] {5}
    (v21);

\draw[knn edge]
    (v16) --
    node[edge weight,sloped,below,pos=0.42] {15}
    (v17);

\draw[knn edge]
    (v16) --
    node[edge weight,sloped,below,pos=0.50] {9}
    (v22);

\draw[knn edge]
    (v17) --
    node[edge weight,sloped,above,pos=0.58] {15}
    (v18);

\draw[knn edge]
    (v22) --
    node[edge weight,sloped,below,pos=0.42] {16}
    (v17);

\draw[knn edge]
    (v18) --
    node[edge weight,sloped,above,pos=0.50] {10}
    (v23);

\draw[knn edge]
    (v18) --
    node[edge weight,sloped,below,pos=0.58] {7}
    (v24);

\draw[knn edge]
    (v20) --
    node[edge weight,sloped,below,pos=0.50] {6}
    (v26);

\draw[knn edge]
    (v22) --
    node[edge weight,sloped,below,pos=0.42] {15}
    (v23);

\draw[knn edge]
    (v23) --
    node[edge weight,sloped,below,pos=0.50] {16}
    (v24);

\draw[knn edge]
    (v25) --
    node[edge weight,sloped,below,pos=0.58] {12}
    (v24);

% ------------------------------------------------------------------
% Highlighted Dijkstra path
% ------------------------------------------------------------------

\draw[shortest path]
    (p0) --
    node[path weight,sloped,above,pos=0.50] {6}
    (v19);

\draw[shortest path]
    (v19) --
    node[path weight,sloped,below,pos=0.50] {5}
    (v25);

\draw[shortest path]
    (v25) --
    node[path weight,sloped,above,pos=0.50] {14}
    (v26);

\draw[shortest path]
    (v26) --
    node[path weight,sloped,below,pos=0.50] {8}
    (v21);

\draw[shortest path]
    (v21) --
    node[path weight,sloped,above,pos=0.50] {5}
    (q);

% ------------------------------------------------------------------
% Draw each vertex exactly once
% ------------------------------------------------------------------

% Outside the radius-38 ball
\foreach \p in {v08,v16}{
    \node[sample point] at (\p) {};
}

% Inside or on the radius-38 ball
\foreach \p in {v01,v02,v03,v04,v05,v06,v07,v09,v10,v11,v12,v13,v14,v15,v17,v18,v19,v20,v21,v22,v23,v24,v25,v26}{
    \node[in ball point] at (\p) {};
}

\node[source point] at (p0) {};
\node[target point] at (q) {};

% ------------------------------------------------------------------
% Labels
% ------------------------------------------------------------------

\node[
    font=\small,
    text=red!85!black,
    anchor=east
] at (299,151) {
    $x_0$
};

\node[
    font=\small,
    text=blue!80!black,
    anchor=west
] at (518,236) {
    $x_f$
};

\node[
    font=\large,
    text=black,
    anchor=west
] at (100,15) {
    $\mathcal{M}$
};

\end{tikzpicture}
    \caption{A schematic illustration of a graph constructed on a Riemannian manifold $\cM$. The integer values indicate the weight of an edge. The red path indicates the shortest path between $x_0$ and $x_f$ which is computed by the Dijkstra algorithm. The points with red boundaries have geodesic distances $\leq 38$.}
    \label{fig:shortest}
\end{figure}
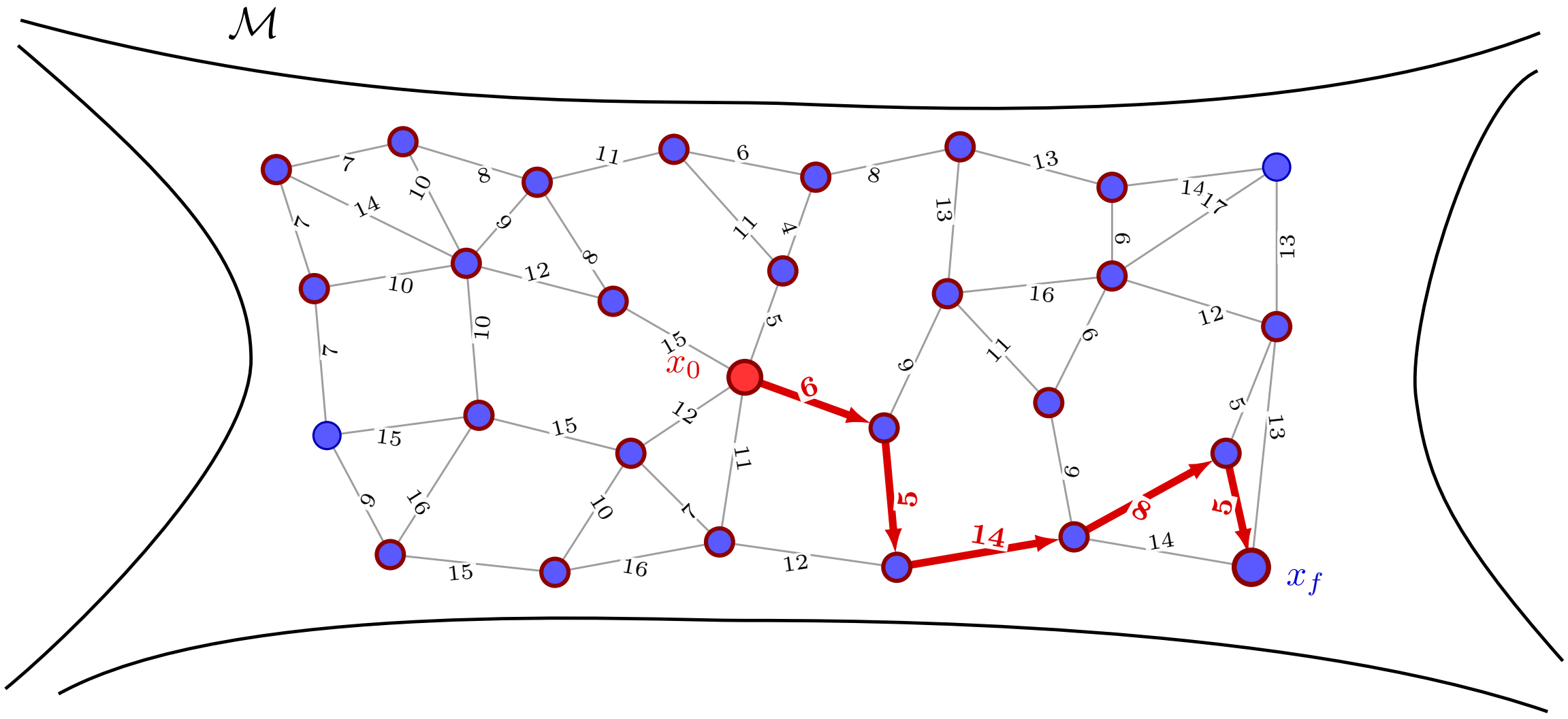

This process is repeated until the target vertex $\phi_f$ is selected as the unvisited vertex with the smallest tentative distance. At that point, $\tilde{d}(\phi_f)=d_G(\phi_0,\phi_f)$ and the shortest path is obtained by following the predecessor map backward from $\phi_f$ to $\phi_0$. In our computations, we perform a single-source Dijkstra traversal from the center of the geodesic ball to all reachable vertices such that all relevant graph approximated geodesic distances are determined at once.

The Dijkstra algorithm is available from the \verb+scipy+~\cite{virtanen2020scipy} library where the computational cost is $\cO(N\log N)$.\footnote{Note that for the standard heap-based implementation, the computation cost is $\cO((N+|E|)\log N)$. However, when the graph is sparse graph and has a fixed local connectivity, $|E|=\cO(N)$, resulting in $\cO(N\log N)$.}

\subsection{Numerical volume estimator}

We choose an initial point $\phi_0$ in the weighted graph. Then, we run Dijkstra's algorithm over the entire weighted graph to obtain the approximate geodesic distance of all vertices to $x_0$. For efficiency, we also sort all vertices by their geodesic distances for faster volume computations. 

With this data, we can then estimate the volume of the geodesic ball in the moduli space via the following formula
\begin{equation}
\label{eq:monte carlo volume}
    \volume(B_R)\approx \sum_{A=1}^N h^nH(R-d_A)\sqrt{\det g(\phi_A)}\,,
    % \frac{(2R_{\rm min})^n}{|V|}\sum_{i=1}^{|V|}H\big(r-l(p_0,q_i)\big)\sqrt{\det g^{(s)}(q_i)}\delta s^n\,,
\end{equation}
where $H(R-d_A)$ is the Heaviside step function which contributes to the volume only when $d_A\leq R$. 

Lastly, as we are interested in the volume growth of geodesic balls in a moduli space, we sort the vertices according to their geodesic distances to the center of the geodesic ball. We can then define the weighted volume contribution of each sampled point by
\begin{equation}
    \Delta \volume_A=h^n\sqrt{\det g(\phi_A)}\,.
\end{equation}
With this, the corresponding cumulative sums are $C_m=\sum_{A=1}^m\Delta \volume_A$. For any radius $R$, let $\tilde{m}$ be the largest index such that $d_{\tilde{m}}\leq R$. Then, the volume of the geodesic ball is simply $\volume(B_R)\approx C_{\tilde{m}}$.

For completeness, the outline of the algorithm is the following.
Given the inputs: metric $g_{ij}$, domain $\Omega$, sample size $N$, radii $R$, center $p$, we proceed with the following process
\begin{enumerate}
\item Sample points $V=\{x_i\}_{i=1}^N$ in $\Omega$.

\item Construct the nearest-neighbor graph $G=(V,E)$ 
with metric-dependent edge weights $w$.

\item Initialize Dijkstra's algorithm:
\begin{enumerate}
\item Initialize an array $d$ denoting the shortest distances between $p$ to $v$ (found so far in the algorithm)  by setting all $v\neq p$ to $d[v]=\infty$ and $d[p]=0$ and a priority queue $Q$ storing $(d[v],v)$ ordered by distance. Initially, $Q=\{(0,p)\}$.

\item While $Q$ is not empty, we iteratively pop out minimum distance entries of $Q$, $(d_{\rm min}[v],v)$. For the given minimum entry, we iterate through their neighboring points $\{u_i\}$ and compute $\tilde{d}[u_i]=d_{\rm min}[v]+w(v,u_i)$. Then, if $\tilde{d}[u_i]<d[u_i]$, we insert $(\tilde{d}[u_i],u_i)$ into $Q$.

\end{enumerate}
\item Compute volume from sampled points and calculated distances enclosed inside the geodesic ball with radius $R$.
\end{enumerate}

Lastly, in carrying out this computation, the construction of the graph $G=(V,E)$ has a systematic bias towards an overestimation of geodesic distances between points $(p,q)$ which evades the convergence tests done in \cref{sec:convergence}. This will result in an underestimation of the volume of the geodesic ball at a given radius $R$. However, this does not affect the volume growth behavior of the geodesic ball in the large-$R$ limit, nor does it affect the total finite volumes of field spaces shown in e.g., \cref{tab:volume dPr}.

\section{6d \texorpdfstring{$\mathcal{N}=(1,0)$}{N=(1,0)} supergravities from F-theory}\label{sec:6d}
In this section we analyze the asymptotic growth of moduli spaces in 6d supergravity theories. We focus on the tensor multiplet sector, where the only possible infinite distance limits are emergent string limits. We therefore expect the bound 
\[\volume B_R \lesssim R\]
to hold for these moduli spaces, and we find that it does. In fact, in most situations the total volume turns out to be finite. Our evidence is twofold. First, an asymptotic analysis in section \ref{ssec:6dvolumes} of the volume growth shows that the volume grows at most linearly in $R$. Second, a broad numerical survey of examples confirms this: the moduli spaces of del Pezzo surfaces all have finite volume, those of Hirzebruch surfaces grow linearly, while adding blow-ups again makes the volume finite, however many moduli are involved. In fact, we also argue that the volume must necessarily be finite for $n_T>1$ tensor multiplets.

\subsection{Physics and geometry of the tensor multiplet sector}
Let us begin by reviewing the setup and fixing conventions. F-theory compactifications on elliptic Calabi--Yau threefolds give rise to 6d $\mathcal{N}=(1,0)$ supergravity theories, whose tensor multiplet sector will be our focus; cf.~\cite{Kumar:2010ru, Bonetti:2011mw} for a general discussion. There are $n_T = h^{1,1}(B_2)-1$ tensor multiplets, where $h^{1,1}(B_2)$ is the number of harmonic $(1,1)$-forms on the base $B_2$ of the elliptic fibration. We may expand the K\"ahler form of $B_2$ as $J = X^I J_I$, where $X^I$ are the K\"ahler moduli (with $I = 0, \ldots, n_T$), and the $J_I \in H^{1,1}(B_2, \mathbb{Z})$ form a basis of two-forms. The tensor multiplet moduli space sits inside the K\"ahler moduli space of $B_2$ as the constant-volume hypersurface
\begin{equation}
    \mathcal{F}(X) = \frac{1}{2}\int_{B_2} J \wedge J = \frac{1}{2} C_{IJ} X^I X^J = 1 \, ,
\end{equation}
where  $C_{IJ}$ is the intersection pairing and has mostly minus signature $(1,n_T)$. We denote the $n_T$ scalar fields parametrizing this $\mathcal{F}=1$ hypersurface by $\phi^i$ (with $i=1,\ldots,n_T$). The metric on the scalar field space is obtained by a pull-back
\begin{equation}
    g_{ij} = G_{IJ}(X(\phi)) \, \partial_i X^I(\phi) \partial_j X^J(\phi)\, ,  \quad G_{IJ} = -\frac{1}{2}\partial_I \partial_J \log \mathcal{F}  = -\frac{1}{2\mathcal{F}}(C_{I J}-\frac{1}{\mathcal{F}}X_I X_J)\, ,
\end{equation}
where we wrote $X_I = C_{IJ}X^J$. The line elements between these two metrics are related as
\begin{equation}
G_{IJ} \dd X^I \dd X^J = \frac{d\rho^2}{\rho^2}+ g_{ij} \dd\phi^i \dd\phi^j\, ,
\end{equation}
where we parametrize the volume of the K\"ahler base as $\mathcal{F} = \rho^2$. The volume measure on the $(n_T+1)$-dimensional K\"ahler cone follows from the metric determinant
\begin{equation}\label{eq:det6d}
    \det G_{IJ} = \frac{|\det C_{IJ}|}{(2\mathcal{F})^{n_T+1}}\, ,
\end{equation}
which can be seen by using the determinant identity $\det(A+ u v^T) = (1+v^T A^{-1} u) \det A$, choosing matrix $A = -C_{IJ}/(2\mathcal{F})$ and vectors $u_I = v_I = X_I/(\sqrt{2}\mathcal{F})$. We save the volume measure on the $n_T$-dimensional $\mathcal{F}=1$ hypersurface for later, when we have fixed a more explicit coordinate parametrization of it.

In addition to this hypersurface constraint, we must also restrict the $X^I(\phi)$ to lie in the K\"ahler cone. When the basis $J_I$ generates the K\"ahler cone, this simply amounts to $X^I(\phi)\geq 0$. Throughout this work it will often be convenient to work in such a \textit{K\"ahler cone basis}. We stress, however, that this is \textit{not} the most general situation: in some examples the K\"ahler cone is \textit{non-simplicial}, meaning that it has more generators than the dimension of the K\"ahler moduli space. Even then, the cone may be divided into simplicial subcones, each of which can be treated in its own K\"ahler cone basis with $X^I \geq 0$. By bounding the volume in each subcone individually, we bound the total volume growth of the full cone, since the volume is additive.  The treatment of the non-simplicial K\"ahler cone is discussed in more detail in appendix \ref{app:gradients}. The only exception arises when there are infinitely many simplicial subcones, in which case the overall volume growth depends on the fundamental domain of the moduli space.

Since we want to compute the volume asymptotics, let us next review the infinite distance limits, which are the regimes where the volume can diverge. As analyzed in detail in \cite{Lee:2018urn,Lee:2018spm, Lee:2019xtm}, only one type of infinite distance limit occurs: an emergent string limit. This can already be seen from the geometry of the field space. In the K\"ahler cone basis the intersection numbers are non-negative, $C_{IJ}\geq 0$. Reaching infinite distance requires at least one K\"ahler modulus to diverge, which we take to be $X^0 \to \infty$. Since the volume constraint $\tfrac{1}{2}C_{IJ} X^I X^J = 1$ contains only non-negative terms in this basis, holding it fixed forces $C_{00}=0$. Some $C_{0i}$ must nevertheless be non-zero---otherwise $X^0$ would drop out of $\mathcal{F}$ altogether---and the corresponding moduli must then be taken to zero, $X^i \to 0$.

Physically, this limit produces a tensionless string from a D3-brane wrapping a curve $C_0 \subset B_2$ of zero self-intersection, with the generator $J_0$ the two-form Poincar\'e dual to this curve. Its tension in 6d Planck units is
\begin{equation}
    T = \int_{C_0} J  = \int_{B_2} J_0 \wedge J = C_{0i}X^i\, .
\end{equation}
Since $C_{0i}X^0 X^i \leq 1$ asymptotically while $X^0 \to \infty$, we have $T \lesssim 1/X^0 \to 0$. The nature of the string is determined by \cite{Lee:2019wij}
\begin{equation}
    \int_{B_2} c_1(B_2) \wedge J_0 = \begin{cases}
        0 \qquad \text{Type II string}\, , \\
        2 \qquad \text{Heterotic string.}
    \end{cases}
\end{equation}
Let us now proceed and determine the volume measure $\det g$ on the $\mathcal{F}=1$ hypersurface, assuming that there is an infinite distance limit for $X^0$; if there were no infinite distance points at all, then the volume would be finite anyway. Since $X^0$ then appears only linearly in the prepotential, we can solve the constraint $\mathcal{F}=1$ straightforwardly as
\begin{equation}
    X^0 = \frac{1}{X_0}(1- \frac{1}{2}C_{ij}X^i X^j)\, ,
\end{equation}
while the other coordinates $\phi^i \equiv X^i  $ (with $i=1,\ldots, n_T$) can be thought of as parametrizing the hypersurface. In particular,  the denominator $X_0 = C_{0i}X^i$ is independent of $X^0$ by construction. In this coordinate system the line element simplifies to
\begin{equation}
    g_{ij} \dd \phi^i \dd \phi^j = \big(-\frac{1}{2}C_{ij} + \frac{C_{0i}X_j + C_{0j}X_i}{2 X_0}\big)\dd X^i \dd X^j\, ,
\end{equation}
which follows by using that $C_{00}=0$ and writing $dX^0 = - \tfrac{X_i}{X_0} dX^i$ with $X_i = C_{0i} X^0 + C_{ik}X^k$. Accordingly, the volume measure reduces to the convenient expression
\begin{equation}\label{eq:6dmeasure}
    \det g = 2^{1-n_T} \frac{|\det C_{IJ}|}{(X_0)^2}\, ,
\end{equation}
where the coordinate dependence is captured completely by the denominator through $X_0$. Finally, the volume integral of a geodesic ball can now be given as
\begin{equation}\label{eq:6dvolume}
    \vol B_R = \int_{B_R} \sqrt{\det g} \  \dd^{n_T} \phi = 2^{(1-n_T)/2} \sqrt{|\det C_{IJ}|} \int_{\mathcal{M}_R}  \frac{d^{n_T}\phi}{X_0}\, .
\end{equation}
We have not specified an explicit region for the geodesic ball $\mathcal{M}_R$ yet, as doing so requires us to estimate the lengths of geodesics. Rather, we will first work out the convergence of $\vol \mathcal{M}_R$ in asymptotic regimes, and subsequently impose integration limits only when certain integrals are divergent. This analysis will be the subject of the next subsection.

\subsection{Asymptotic growth of field space volume}\label{ssec:6dvolumes}
In this subsection we use asymptotic approximations to argue that the volume grows at most linearly with the radius $R$. The strategy is to cover the $\mathcal{F}=1$ hypersurface by finitely many asymptotic regimes and argue, for each of them, that the volume growth is at most linear.

Let us begin by fixing such an asymptotic regime. As established above, we consider the limit $X^0 \to \infty$, and accordingly impose $X^0 \geq c^0$ for some finite constant $c^0 \in \mathbb{R}$. However, we still need to specify the ranges of the other coordinates. To this end, it is useful to note that for each $X^i$ either $C_{0i} \neq 0$ or $C_{ii} \neq 0$; otherwise, the metric fails to be positive-definite, as discussed in more detail in appendix \ref{app:uniqueness}. Consequently, in the limit $X^0 \to \infty$ all other moduli must remain finite, which leads us to the asymptotic regime
\begin{equation}\label{eq:6dasymp}
    \mathcal{M}_{\rm asymp} = \{ X^I \geq 0 \ | \ X^0 \geq c^0\, , \  X^i \leq c^i\, , \ \tfrac{1}{2} C_{IJ} X^I X^J = 1\}\, , \qquad c^I \in \mathbb{R}\, .
\end{equation}
Relabeling the coordinates to account for the remaining limits $X^i \to \infty$ at finite $X^0$, these asymptotic regimes cover the entire $\mathcal{F}=1$ hypersurface up to an interior region of finite volume.

Let us first compute the total volume of this asymptotic regime $\mathcal{M}_{\rm asymp}$, setting aside for the moment the restriction to the geodesic ball $\mathcal{M}_R$ of finite radius $R$. Inserting the explicit volume measure \eqref{eq:6dmeasure}, the volume integral reads
\begin{equation}\label{eq:6dvolume}
    \vol (\mathcal{M}_{\rm asymp} )= 2^{(1-n_T)/2} \sqrt{|\det C_{IJ}|} \int_{\prod_i [0, c^i]} \frac{\dd^n X }{C_{0i}X^i}\, ,
\end{equation}
where each coordinate $X^i$ is integrated over its respective interval. Whether this integral converges is governed entirely by the denominator $C_{0i}X^i$. The integrand becomes singular only where all coordinates $X^i$ with $C_{0i}\neq 0$ vanish simultaneously, while those with $C_{0i}=0$ drop out of the denominator altogether. For the total volume, the only relevant quantity is therefore the index
\begin{equation}
   k \equiv  \# \{ i : C_{0i} \neq 0\} = n_T \, .
\end{equation}
In general, all $k=n_T$ components $C_{0i}$ are strictly positive when $C_{00}=0$. To see this, fix a K\"ahler class $J$ in the interior of the K\"ahler cone. Each generator $J_I$ has positive intersection with $J$, so we may rescale the generators to satisfy $J \cdot J_I = 1$ for the sake of this argument. The orthogonal subspace $J^{\perp}$ is negative definite with respect to the intersection pairing. In particular, it now contains $J_0-J_i$, which therefore must have negative self-pairing
\begin{equation}
    (J_0-J_i)^2 = C_{ii} - 2 C_{0i} <0\, .
\end{equation}
Since we work in a basis for the K\"ahler (sub)cone, all intersection numbers are non-negative, so this can only be true if $C_{0i}>0$ for each $i=1,\ldots , n_T$. 

The integral over the $n_T$ moduli that appear in the denominator is conveniently performed in spherical coordinates centered on this singular locus, where the radial integral takes the schematic form $\int_0^c r^{n_T-2}\dd r$. This converges precisely when $n_T\geq 2$, so that
\begin{equation}
    \vol (\mathcal{M}_{\rm asymp} ) \begin{cases}
        < \infty \quad \text{ if $n_T \geq 2$,}\\
        = \infty \quad \text{ if $n_T=1$.}
    \end{cases}
\end{equation}
It therefore remains to estimate the volume growth in the case $n_T=1$. The volume divergence with the radius depends on the integration domain of $X^1$---specifically, how its lower endpoint depends on $R$. This is controlled by the gradient norm $\| \nabla \log X^1 \|$ of appendix \ref{app:gradients}: as argued there above \eqref{eq:X1app}, this norm stays bounded for $X^1 \to 0$. Using this so-called \textit{Lipschitz continuity}, we get the lower bound on the coordinate
\begin{equation}
    X^1 \geq b e^{-a R}\, , 
\end{equation}
with positive constants $a,b \in \mathbb{R}$. Using this bound for the volume integral, we find for the case $n_T=1$ that
\begin{equation}
    \vol (B_R \cap \mathcal{M}_{\rm asymp} ) \sim \int_{be^{-aR}}^{c^1}\dd X^1 \, \frac{1}{X^1} \sim R\, .
\end{equation}
The volume in the asymptotic regime \eqref{eq:6dasymp} thus grows at most linearly with the radius. Since the same conclusion holds in each of the finitely many asymptotic regimes, the total volume of $\mathcal{M}_R$ can grow at most linearly with $R$. Moreover, when $n_T>1$ the volume must necessarily be finite. The only caveat to the above results that can potentially arise is when the K\"ahler cone has infinitely many generators; in this case the moduli space has infinitely many simplicial sub-cones, whose summed volume could have a different behavior than the individual chambers.

\subsection{Del Pezzo surfaces: finite volumes}
\begin{figure}
    \centering
    \includegraphics[width=0.5\linewidth]{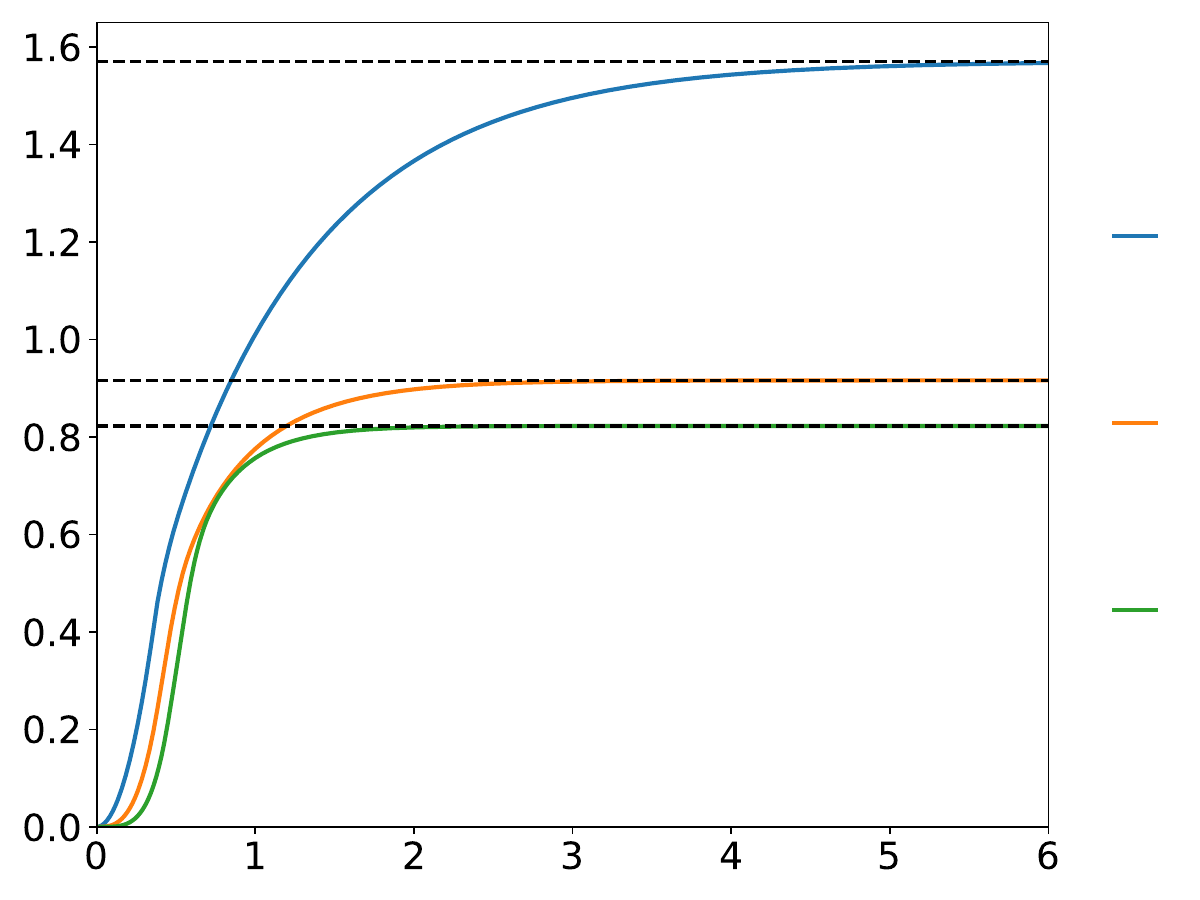}
    \begin{picture}(0,0)\vspace*{-1.2cm}
    \put(-120,-10){\footnotesize $R$}
    \put(-260,75){\footnotesize $\volume(B_R)$}
    \put(0,117){\footnotesize $\dP_2$}
    \put(0,83){\footnotesize $\dP_3$}
    \put(0,50){\footnotesize $\dP_4$}
    \end{picture}\vspace{0.5cm}
    \caption{The volume of geodesic balls in the tensor branch of moduli space when the base of the elliptic Calabi--Yau threefold is $B=\dP_r$ in F-theory compactifications.}
    \label{fig:dPr}
\end{figure}
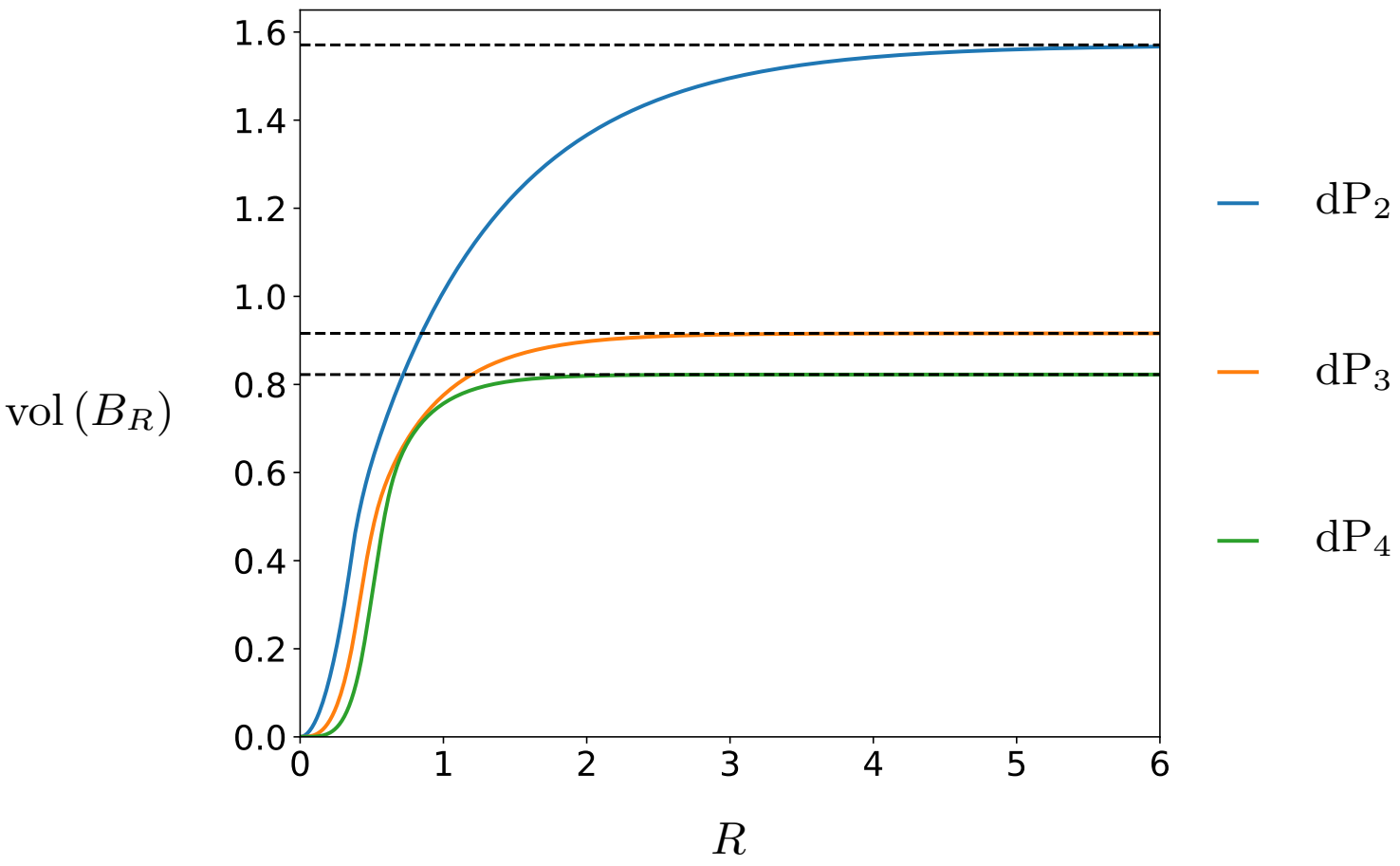

Having established the moduli space geometry and general asymptotics of 6d tensor multiplet moduli spaces, let us now turn to some examples. To start off, we look at del Pezzo surfaces. These can have fairly many moduli, running over $3 \leq h^{1,1} \leq 9$; we focus on the range $3 \leq h^{1,1} \leq 5$, so up to four-dimensional moduli spaces. We find all these models to have a moduli space of finite volume, even though they possess multiple infinite distance limits. The values have been computed and listed in table \ref{fig:dPr}.

\begin{table}[tp!]
    \centering
    \makebox[\textwidth][c]{
    \begin{tabular}{c|c|c|c}
        $r$ & 2 & 3 & 4 \\
        \hline
        $\volume(\cM[\mathrm{dP}_r])$ & $1.571$ & $0.916$ & $0.822$ \\
        \hline
        $W(\mathrm{Pic}(\dP_r))$ & $W(SU(2))\cong \mathbb{Z}_2$ & $W(SU(3))\times W(SU(2))$ & $W(SU(5))$\\
        \hline
        $\volume(\widetilde{\cM[\mathrm{dP}_r]})$ & $0.785$ & $0.0763$ & $0.00685$ \\
        \hline
        ratio & $2.00$ & $12.00$ & $120.00$ \\
        \hline
        $|W(\mathrm{Pic}(\dP_r))|$ & 2 & 12 & 120\\
        \hline
    \end{tabular}
    }
    \caption{The numerical volume of the K\"ahler cone of $\mathrm{dP}_r$ along its constant volume slice and the numerical volume of their associated hyperbolic Coxeter polytopes~\cite{johnson1999size}. The ratio is taken as $\volume(\cM[\mathrm{dP}_r])/\volume(\widetilde{\cM[\mathrm{dP}_r]})$ where there is agreement with the associated Weyl group order. }
    \label{tab:volume dPr}
\end{table}

Let us begin by describing the geometry underlying del Pezzo surfaces. The del Pezzo surface $dP_r$ is realized as a blow-up of $\mathbb{P}^2$ in $r$ generic points. Its K\"ahler moduli space has dimension $h^{1,1}=r+1$. As basis of curves on $dP_r$, we take the hyperplane class $L$ inherited from $\mathbb{P}^2$ and the $r$ blow-up curves $E_i$, $i=1,\ldots, r$. These curves have intersections
\[
L.L=1\,,\qquad E_i.E_j=-\delta_{ij}\,,\qquad L.E_i=0\,.
\]
We expand the K\"ahler form in this basis as
\[
J=X^0L-\sum_{i=1}^rX^iE_i\,.
\]
We stress that this is \textit{not} a K\"ahler cone basis, so we return later to specifying the ranges of these K\"ahler parameters $X^I$. The prepotential in this basis reads
\begin{equation}
\cF=\frac{1}{2}(X^0)^2- \frac{1}{2}\sum_{i=1}^r(X^i)^2\,.
\end{equation}
Restricting to the $\cF = 1$ hypersurface, we use the following parameterization
\begin{equation}
\label{eq:dPr reparameterization}
X^0=\sqrt{2} \cosh[x]\,,\qquad X^i= \sqrt{2} u^i\sinh[x]\,,\qquad \sum_{i=1}^r(u^i)^2=1\,,
\end{equation}
where the coordinates $u^i$ parametrize the $(r-1)$-dimensional sphere $S^{r-1}$, which one may parametrize by the standard spherical coordinates. The pull-back metric on the $\mathcal{F}=1$ hypersurface then reads
\begin{equation}
\label{eq:dPr metric}
    \dd s^2=\dd x^2+\sinh[x]^2\dd \Omega_{r-1}^2\,,
\end{equation}
where $\dd \Omega_{r-1}^2$ denotes the line element of $S^{r-1}$. We still have to specify the constraints imposed on these coordinates by restricting to the K\"ahler cone. The Mori cone for $r \leq 4$ is generated by the curves $E_i$ and $L-E_i-E_j$ (with $i\neq j$); for $r\geq 5$ we refer the reader to \cite{Donagi:2004ia, Anderson:2017aux} for the complete set of generators. Demanding the volumes of the former to be positive amounts to
\begin{equation}
\begin{aligned}
    \volume(E_i)&=\sqrt{2}u^i\sinh[x]\geq 0\,,\\
    \volume(L-E_i - E_j)&=\sqrt{2}\big(\cosh[x]-\sinh[x](u_i+u_j)\big)\geq 0\,.
\end{aligned}
\end{equation}
Hence, the moduli space on the $\mathcal{F}=1$ hypersurface is given by
\begin{equation}
    \cM[\mathrm{dP}_r]=\left\{(x,u^i)\ \Bigg\vert \ x\geq 0\, , \ 0 \leq u^i\in S^{r-1}\, , \ u^i+u^j\leq \coth[x] \ \ (i \neq j)\right\}\,.
\end{equation}
As center of the geodesic ball we pick the point 
\begin{equation}
    X_{\rm ctr}^0=3 \sqrt{\frac{2}{9-r}}\,,\qquad X_{\rm ctr}^i=\sqrt{\frac{2}{9-r}}\,,
\end{equation}
corresponding to $u^1 = \ldots = u^r =1/\sqrt{r}$ and $x = \text{arccosh}[3/\sqrt{9-r}]$. This coincides with the so-called desert point where the species scale is extremized, cf.~\cite{vandeHeisteeg:2023dlw}.

\paragraph{Del Pezzo surface $\dP_2$.} As simplest example, we first consider $dP_2$ for concreteness. The tensor multiplet moduli space on the $\mathcal{F}=1$ hypersurface has dimension $r=2$. Let us first fix a parametrization for it. Using an angular coordinate $\theta \in [0, 2\pi]$ on $S^1$, the parametrization \eqref{eq:dPr reparameterization} reduces to 
\[
    X^0=\sqrt{2}\cosh[x]\,,\qquad X^1=\sqrt{2}\cos\theta\sinh[x]\,,\qquad X^2=\sqrt{2}\sin\theta\sinh[x]\,.
\]
In these coordinates the metric components are given by
\[
g_{ij}=G_{IJ}\partial_iX^I\partial_jX^J=\begin{pmatrix}
    1&0\\
    0&\sinh[x]^2
\end{pmatrix}\,,
\]
where the indices $i,j$ refer to the coordinates $(x,\theta)$. The volume constraints from the Mori cone generators can be combined as
\begin{equation}\label{eq:Omegatheta}
    \Omega_\theta[x] = \{ \theta \in [0, \pi/2] \, | \, \cos \theta+\sin \theta \leq \coth[x]\}\, ,
\end{equation}
where we indicated explicitly that it depends on $x$. The domain $[0,\pi/2]$ ensures that the curves $E_{i=1,2}$ have positive volume, while the inequality follows from the curve $L-E_1-E_2$. The volume of the geodesic ball in $\mathcal{M}[dP_2]$ is then given by the integral
\begin{equation}\label{eq:dP2volume}
    \volume(B_R)=\int_0^R\sinh[x]\int_{\Omega_{\theta}[x]}\dd\theta\dd x\,.
\end{equation}
Ignoring the integral over $\theta$, the integral over $x$ is exponentially divergent in $R$. However, crucially, the domain $\Omega_\theta[x]$ shrinks as $x \to \infty$. To make this precise, let us expand the inequality in \eqref{eq:Omegatheta} for large $x$ as
\begin{equation}
    \cos \theta + \sin \theta \lesssim 1 + 2 e^{-2 x}\, .
\end{equation}
Restricting first to the leading order part---so dropping the term exponentially small in $x$---we are left with the points $\theta = 0, \pi/2$. Going to second order, we see that for large $x$ the domain $\Omega_\theta$ pinches off into cusp-like regions
\begin{equation}
    \Omega_\theta[x] \simeq \{\theta \in [0, \pi/2] \ | \ 0 \leq \theta \leq 2 e^{-2x}\, \text{ or } \, \pi/2 - 2e^{-2x} \leq \theta \leq \pi/2\}\, .
\end{equation}
So instead of the volume integral \eqref{eq:dP2volume} being exponentially divergent in $R$, the divergent factor of $\sinh x$ competes with an angular domain $\Omega_\theta$ that shrinks exponentially fast. Carrying out this asymptotic integral explicitly, we find that
\begin{equation}
    \vol(B_R ) \sim \int_{0}^R e^x e^{-2x} = 1 - e^{-R}\,,
\end{equation}
where we dropped order-one factors for convenience. Hence, for large radius, the volume of the geodesic balls approaches a constant value. The explicit volume is computed numerically and shown as the blue line in fig.~\ref{fig:dPr} where we see that the volume does indeed asymptote towards a constant in the large-radius regime.

\paragraph{Del Pezzo surface $\dP_r$.}
The above discussion generalizes to the remaining del Pezzo surfaces. The same competition between the exponentially growing radial factor $\sinh[x]$ and the exponentially pinching angular domain takes place, now on $S^{r-1}$ rather than $S^1$. Consequently, the volume of $\cM(\dP_r)$ behaves as 
\begin{equation}
    \volume(B_R)\sim \text{const.}-e^{(1-r)R}+\dots \,,
\end{equation}
at large $R$. As $R \to \infty$ the volume therefore converges, so the moduli space has finite volume despite containing infinite distance limits. This is confirmed by the numerical volumes plotted in \cref{fig:dPr}, and the resulting volumes are recorded in \cref{tab:volume dPr}.

The literature provides a relevant check for the numerical volumes quoted in table \ref{tab:volume dPr}. Volumes of del Pezzo moduli spaces have been computed \cite{johnson1999size} up to automorphisms given by the relevant Weyl groups. It is instructive to go through this reformulation, as it casts the volumes in yet another light, namely as integrals over particular hyperbolic geometries. We denote the volume of the quotiented moduli space by
\begin{equation}
    \volume(\widetilde{\cM[\mathrm{dP}_r]})=\frac{\volume(\cM[\dP_r])}{|W(\mathrm{Pic}(dP_r))|}\,.
\end{equation}
The relevant Weyl groups, which act as automorphisms of $\mathrm{Pic}(\dP_r)$, have been classified in e.g.~\cite{dolgachev2008reflection,Iqbal:2001ye}. We collected their orders in \cref{tab:volume dPr}. Since their orders are finite, quotienting leaves the conclusions about asymptotic volume growth unchanged. The quotients have been studied in \cite{amerik2016hyperbolic,johnson1999size,JOHNSON2002119}, where they are referred to as (hyperbolic) Coxeter polytopes. Their volumes are computed by the integrals
\begin{equation}
\label{eq:coxeter vol}
    \volume(\widetilde{\cM[\mathrm{dP}_r]})=\int_{\Delta_r}\frac{\dd^rx}{\big(1-|x|^2\big)^{(r+1)/2}}\,,
\end{equation}
over the (hyperbolic) Coxeter $r$-simplex
\[
\Delta_r=\bigg\{\{x_1,\dots,x_r\}\in \mathbb{H}^r\bigg\vert x_i\geq 0\,,x_{i}\geq x_{i+1}, \sum_ix_i\leq 1\bigg\}\,.
\]
The numerical results are listed alongside in \cref{tab:volume dPr}: the ratio between the volumes with and without quotienting by the Weyl group indeed reproduces the order of the corresponding Weyl group. 
Using this correspondence, we can determine the volumes of $\cM[\dP_r]$ analytically. The volumes of hyperbolic Coxeter polytopes are~\cite{johnson1999size}
\begin{equation}
    \volume(\widetilde{\cM[dP_2]})=\frac{\pi}{4}\,,\qquad \volume(\widetilde{\cM[dP_3]})=\frac{G}{12}\,,\qquad \volume(\widetilde{\cM[dP_4]})=\frac{\pi^2}{1440}\,,
\end{equation}
where $G$ denotes the Catalan's constant.
Therefore, we have
\begin{equation}
    \volume(\cM[dP_2])=\frac{\pi}{2}\,,\qquad \volume(\cM[dP_3])=G\,,\quad \volume(\cM[dP_4])=\frac{\pi^2}{12}\,.
\end{equation}

\subsection{Hirzebruch surfaces: linear growth}
Our next family of geometries is given by elliptic Calabi--Yau threefolds whose base is a Hirzebruch surface, cf.~\cite{Morrison:1996pp}. In contrast to the del Pezzo case, these examples yield volumes that diverge linearly with the radius $R$. We denote the Hirzebruch surfaces by $\mathbb{F}_n$, with $n=1,\ldots,8$ and $n=12$. The Mori cone is generated by the curves $H$ and $F$, whose intersections are
\begin{equation}
    H.H=-n\,,\qquad F.H=H.F=1\,,\qquad F.F=0\,,
\end{equation}
where $H$ denotes an exceptional divisor while $F$ is the fiber. We expand the K\"ahler form in the dual basis as
\begin{equation}
    J=h\tilde{H}+f\tilde{F}\,,
\end{equation}
where this choice of basis is related via the identifications $\tilde{F}\sim F,\tilde{H}\sim H+nF$. Computing the prepotential for this K\"ahler form yields
\begin{equation}
    \cF=hf+\frac{1}{2}nh^2\,.
\end{equation}
The $\mathcal{F}=1$ hypersurface is conveniently parametrized by 
\begin{equation}
    h=\sqrt{2}e^{-x}\,,\qquad f=\frac{1}{\sqrt{2}}(e^x-ne^{-x})\,,
\end{equation}
which normalizes the metric to $g_{xx}=1$. Positivity of the curve volumes, $h,f \geq 0$, restricts the coordinate range to the half-line $x\geq \log[n]/2$. We take its endpoint as the center of the geodesic ball, $x_{\rm ctr} = \log[n]/2$. The moduli space is thus one-dimensional and flat, so the volume growth follows immediately as
\begin{equation}
    \volume(B_R)=\int_{\log[n]/2}^{R+\log[n]/2}\dd x=R\,,
\end{equation}
The volume of the moduli space for any Hirzebruch surface therefore grows linearly with the geodesic distance.

Let us again consider the effect of quotienting the K\"ahler cone by the Weyl group. The root system associated to the Picard lattice is defined as \cite{Dolgachev_2012}
\begin{equation*}
    \bigg\{\alpha\in \mathrm{Pic}(\mathbb{F}_n)\bigg\vert \alpha^2=-2\,,\, \alpha.K_{\mathbb{F}_n}=0\bigg\}\,.
\end{equation*}
Solving these two conditions for the divisor classes in $\mathbb{F}_n$, we can see that the Weyl group of the Picard lattice of $\mathbb{F}_n$ is simply~\cite{dolgachev2008reflection,Dolgachev_2012}
\begin{equation}
    W(\mathrm{Pic}(\mathbb{F}_n))=
    \begin{cases}
        1\,,&n=1\pmod{2}\,,\\
        SU(2)\,,&n=0\pmod{2}\,.
    \end{cases}
\end{equation}
The moduli space of Hirzebruch surfaces hence remains of infinite volume after the quotient, 
\begin{equation}
    \volume(\widetilde{\cM[\mathbb{F}_n]})(R)\sim R\,,
\end{equation}
and continues to grow linearly with the geodesic distance.

As the volume of geodesic balls in the K\"ahler cones of Hirzebruch surfaces grows linearly, one might wonder how the volume grows in moduli spaces associated to successive blowups of Hirzebruch surfaces. It turns out that this renders the volume finite. This is supported by the arguments presented in section~\ref{ssec:6dvolumes}. Additionally, the finite volume of these moduli spaces can also be seen from volumes of hyperbolic geometry. In particular, with each blowup done on these base manifolds, the resulting toric surface $X$ remains projective and continues to have a nef cone which is a convex rational polyhedral cone~\cite[Th. 6.3.22]{cox2011toric}. As the signature on the nef cone is $(1, h^{1,1}-1)$ and we restrict to the constant-volume slice, the moduli space becomes a hyperboloid in $\mathbb{H}^{h^{1,1}-1}$. The extremal rays of the nef cone can be categorized into finite and ideal vertices by how they intersect the hyperboloid~\cite{ratcliffe2006foundations}. Then, while finite vertices always contribute finite volume, the volume near the ideal vertices are finite only when $h^{1,1}(X)>2$.

\section{5d supergravities from M-theory}\label{sec:5d}
In this section we analyze the asymptotic volume growth of moduli spaces in 5d supergravity theories. We focus on the vector multiplet sector, where the possible infinite distance limits are decompactifications to 6d supergravity and emergent string limits; in fact, the general physical structure underlying this setting motivated the emergent string conjecture \cite{Lee:2019wij}. From the fact that there are only two possible infinite distance limits, we expect the growth bound 
\begin{equation}
    \text{Vol}(B_R) \lesssim R^2
\end{equation}
for geodesic balls on the hypersurface $\mathcal{F}=1$ of constant volume for the Calabi--Yau manifold. We argue for this result in two independent ways: we present a general asymptotic argument using the methodology of asymptotic Hodge theory, cf.~\cite{Grimm:2018ohb, Grimm:2018cpv, Corvilain:2018lgw}, and verify it numerically in a number of examples.

\subsection{Physics and geometry of the vector multiplet sector}
\label{sec:5d review}
We consider the vector multiplet moduli spaces for Calabi--Yau threefold compactifications of M-theory. These field spaces are spanned by the K\"ahler moduli $X^I$ of the Calabi-Yau manifold (with $I = 1, \ldots, h^{1,1}$), subject to the constraint that the overall volume of the manifold remains constant
\begin{equation}
    \mathcal{F}(X) = \frac{1}{6}C_{IJK} X^I X^J X^K = 1\, ,
\end{equation}
where $C_{IJK}$ are the intersection numbers of the Calabi--Yau manifold. We denote the $n_V = h^{1,1}-1$ scalar fields that parametrize the $\mathcal{F}=1$ hypersurface by $\phi^i$, with $i=1,\ldots,h^{1,1}-1 $. For brevity we write $h^{1,1}=n$ sometimes. The metric on this field space is then obtained as a pull-back
\begin{equation}\label{eq:metric}
\begin{aligned}
    g_{ij} &= G_{IJ}(X(\phi)) \, \partial_i X^I(\phi) \partial_j X^J(\phi)\, , \\
    G_{IJ}(X) &= -\frac{1}{2}\partial_I \partial_J \log \mathcal{F}(X) = \frac{1}{2\mathcal{F}(X)} \left(\frac{1}{\mathcal{F}(X)}\mathcal{F}_I(X) \mathcal{F}_J(X) - \mathcal{F}_{IJ}(X)\right)\, ,
\end{aligned}
\end{equation}
where we introduced the short-hands $\mathcal{F}_I = \partial_I \mathcal{F} $ and $\mathcal{F}_{IJ} = \partial_I \partial_J \mathcal{F}$. The line elements between these two metrics are related as
\begin{equation}\label{eq:lineelement}
    G_{IJ} \dd X^I \dd X^J = \frac{3}{2} \frac{\dd \rho^2}{\rho^2} + \, g_{ij} \dd \phi^i \dd \phi^j\, . 
\end{equation}
where we parametrize the volume of the Calabi--Yau threefold as $\mathcal{F} = \rho^3$. The volume measure on the $(n_V+1)$-dimensional K\"ahler cone can be obtained from the metric determinant
\begin{equation}\label{eq:det}
    \det G_{IJ} = \frac{(-1)^{n+1}}{2^{n+1} \mathcal{F}^n} \det \mathcal{F}_{IJ} \, ,
\end{equation}
in a similar fashion as for 6d supergravity in \eqref{eq:det6d}. To be precise, we used again the determinant identity $\det(A+u v^T) = (1+v^T A^{-1} u) \det A $, now choosing matrix $A = -\mathcal{F}_{IJ}/(2\mathcal{F})$ and vectors $u_I=v_I = \mathcal{F}_I /(\sqrt{2} \mathcal{F})$. In \eqref{eq:det} the numerator $\det \mathcal{F}_{IJ}$ is a homogeneous polynomial of degree $n$ in the coordinates $X^I$, while the denominator $\mathcal{F}^n$ is a homogeneous polynomial of degree $3n$. 

Let us now turn to the infinite distance limits within this field space, following the classifications of \cite{Grimm:2018ohb,Corvilain:2018lgw,Grimm:2018cpv, Lee:2019wij}. Similar to the discussion of 6d supergravity theories from F-theory in section \ref{sec:6d}, we consider a basis for the $X^I$ that generates a simplicial K\"ahler (sub)cone. This gives the domain $X^I\geq 0$ and non-negative intersection numbers $C_{IJK} \geq 0$; in particular, note that all terms in $\mathcal{F}$ are non-negative in this basis. We consider a limit where $k$ K\"ahler coordinates are sent to infinity, i.e.~$X^a \to \infty $ with $a=1,\ldots, k$. In order to keep the volume $\mathcal{F}$ finite at the same time, we must have $C_{abc}=0$ for all $a,b,c=1,\ldots,k$; moreover, some of the other coordinates $X^{k+1}, \ldots, X^{n}$ must be sent to zero accordingly to compensate. The type of infinite distance limit that arises then depends on the structure of the intersection numbers \cite{Grimm:2018ohb, Lee:2019wij}:
\begin{itemize}
    \item Decompactification limit to 6d supergravity, corresponding to a Type III limit, with 
    \begin{equation}
        C_{abI} \neq 0\, ,\qquad \text{for some $a,b=1,\ldots, k$ and $I=k+1,\ldots,n$.}
    \end{equation}
    These intersection numbers imply that the Calabi--Yau threefold must be elliptically fibered. In turn, the limit $X^1,\ldots , X^k \to \infty $ makes the volume of the base large relative to the elliptic fiber. In this limit we recover the 6d supergravity theory arising from F-theory compactified on the same Calabi-Yau threefold. The leading Kaluza-Klein tower is given by M2-branes that wrap the elliptic fiber, decaying faster than the Kaluza-Klein modes of the K\"ahler base with respect to the 5d Planck scale.
    \item Emergent string limit, corresponding to a so-called Type II limit, with
    \begin{equation}
        \begin{aligned}
            C_{abI} &= 0 \, , \qquad \text{for all $a,b=1,\ldots, k$ and $I=k+1,\ldots, n$,}\\
            C_{aIJ} &\neq 0\, , \qquad \text{for some $a=1,\ldots,k$ and $I,J=k+1,\ldots,n$. }
        \end{aligned}
    \end{equation}
    In fact, in this case we must have $k=1$ as argued in \cite{Lee:2019wij}; this underscores the uniqueness of the emergent string limit, since additional moduli taken to infinity result in a decompactification to six dimensions. These intersection numbers imply that the Calabi--Yau threefold has a K3 or $T^4$ fibration. In turn, M5-branes that wrap this fiber give rise to heterotic or Type II strings that become weakly coupled.
\end{itemize}

Let us now turn to the volume of geodesic balls on the $\mathcal{F}=1$ hypersurface. We work in a simplicial K\"ahler subcone and fix a reference point $q$ in the interior of this hypersurface. To determine the volume growth of a ball $B_R(q)$, it suffices to compare it with regions of the form
\begin{equation}\label{eq:box}
    \mathcal{M}_{\rm box}(L) = \big\{ X^I \ \big| \ X^I \leq e^L X^I(q)\, , \ \mathcal{F}(X) =1 \big\}\, .
\end{equation}
As shown in appendix~\ref{app:gradients}, the geodesic ball lies between two such regions
\begin{equation}
    \mathcal{M}_{\rm box}(a_- R+\log b_-) \subseteq B_R(q) \subseteq \mathcal{M}_{\rm box}(a_+ R  + \log b_+)\, ,
\end{equation}
for some constants $a_{\pm} >0$ and $b_{\pm }>0$ independent of $R$. The outer inclusion follows from uniform bounds on the logarithmic gradient norm of normalized divisor volumes $\mathcal{V}_D = \partial_D \log \mathcal{F}$; this bounds each $X^I$ exponentially in the distance $R$ from $q$. The inner inclusion follows by constructing a path of length at most $R$ from $q$ to each point in the smaller box. Thus, whenever the box volume grows as a power of $L$, the ball volume grows with the same power of $R$. 

While this establishes upper bounds on the coordinates, whether a coordinate is also bounded from below depends on the nature of the wall at $X^A=0$ \cite{Wilson1992KahlerCone, Witten:1996qb}. If $\mathcal{F}(X^A=0)=0$ on this face, approaching it at fixed $\mathcal{F}=1$ forces another coordinate to diverge, placing the wall at infinite distance. In this case every monomial in $\mathcal{F}$ contains $X^A$, so the upper bound on the other coordinates implies
\begin{equation}\label{eq:XAlower}
X^A \geq b' \, e^{-a'R}\, ,
\end{equation}
for some $a',b'>0$. On the other hand, if $\mathcal{F}(X^A =0) \neq 0$ on the face, the wall is at finite distance and $X^A$ can become arbitrarily small within a sufficiently large ball. We return to these lower cutoffs when they enter in divergent integrals over coordinate ratios.

Let us now write the volume integral explicitly. By \eqref{eq:det}, the volume measure on the full $n$-dimensional K\"ahler cone $\mathcal{K}$ is
\begin{equation}
    \dd V_{\mathcal{K}} = \frac{1}{2^{(n+1)/2}} \frac{\sqrt{|\det \mathcal{F}_{IJ}|}}{\mathcal{F}^{n/2}} \, \dd^n X\, .
\end{equation}
Writing $X^I = \rho Y^I$ with $\mathcal{F}(Y)=1$, the product metric \eqref{eq:lineelement} gives $\dd V_{\mathcal{K}} = \sqrt{3/2} \, (\dd \rho/\rho)\, \dd V_{\mathcal{F}=1}  $. Equivalently, eliminating $X^n$ by the constraint $\mathcal{F}=1$ gives the induced measure
\begin{equation}
    \dd V_{\mathcal{F}=1} = \frac{\sqrt{3}}{2^{n/2}}\, \frac{\sqrt{|\det \mathcal{F}_{IJ}|}}{|\partial_n \mathcal{F}|} \dd X^1 \cdots \dd X^{n-1}\, ,
\end{equation}
For the asymptotic analysis it is convenient to keep all $n=h^{1,1}$ coordinates, so that we can read off the scaling of the homogeneous functions $\mathcal F$ and $\det \mathcal{F}_{IJ}$ directly from the intersection numbers. To this end, we extend the box along the radial direction $\rho$ as
\begin{equation}
    \mathcal{M}_{\rm box}^n(L) = \big\{ X=\rho Y \ \big|\ Y \in \mathcal{M}_{\rm box}(L)\, , \ e^{-L} \leq \rho \leq e^L \big\}\, .
\end{equation}
Using the product form of the metric \eqref{eq:lineelement}, the radial integral gives exactly $\sqrt{6}L$, so the volume of the box on the $\mathcal{F}=1$ hypersurface can be written as
\begin{equation}\label{eq:volintegral}
    \vol \mathcal{M}_{\rm box}(L) = \int_{\mathcal{M}_{\rm box}(L)} \dd V_{\mathcal{F}=1} = \frac{1}{2^{(n+1)/2}\sqrt{6} L} \int_{\mathcal{M}_{\rm box}^n(L)} \frac{\sqrt{|\det \mathcal{F}_{IJ}}}{\mathcal{F}^{n/2}}\, \dd^n X\, .
\end{equation}
As a consequence, when the volume of the full-dimensional box $\mathcal{M}_{\rm box}^n(L)$ grows as $L^{k+1}$, the geodesic ball on the $\mathcal{F}=1$ hypersurface grows as $R^k$. In the next subsection we determine this power by comparing the scaling of $\det \mathcal{F}_{IJ}$ and $\mathcal{F}$ in each asymptotic limit.

\subsection{Asymptotic volumes of field spaces}\label{ssec:5dvolumes}
In this section we perform a detailed asymptotic analysis of the volume integral \eqref{eq:volintegral}. This argument relies heavily on the machinery of asymptotic Hodge theory \cite{Schmid, CattaniKaplanSchmid}, see e.g.~\cite{vandeHeisteeg:2022gsp,Monnee:2024gsq} for reviews. We argue that the physical moduli space volume can grow at most quadratically, $\vol B_R \lesssim R^2$. Moreover, from the ranks associated from the limit types, we argue that $\vol B_R$ can grow at most linearly for $h^{1,1} \geq 4$, and has to be finite for $h^{1,1} \geq 21$.

As first step, we approximate the integrand by dividing the domain \eqref{eq:box} into finitely many asymptotic regimes. Specifically, we will impose an ordering on the coordinates $X^I$. By arguing that the volume of any of these regions cannot grow more than cubically with $R$, the total volume cannot grow faster than that either, as there are finitely many of them. These asymptotic regimes were dubbed \textit{growth sectors} in the application of asymptotic Hodge theory to string compactifications, cf.~\cite{Grimm:2018ohb, Grimm:2018cpv, Grimm:2019wtx,Gendler:2020dfp, Bastian:2020egp}. We parametrize them in our context as
\begin{equation}\label{eq:asympregime}
    \mathcal{M}_{12 \cdots n} = \Big\{ X^I \, \Big| \, X^1 \geq X^2 \geq \ldots \geq X^n \} \, .
\end{equation}
By relabeling the coordinates we cover all possible orderings among the coordinates $X^I$, and consequently all of the positive orthant $X^I \geq 0$. We have made a slight modification here compared to the standard approach in asymptotic Hodge theory: there one would impose stricter conditions, $X^1/X^2 \geq  C$ up to $X^{n-1}/X^n \geq  C$ and $X^n \geq C$, with $C>1$ sufficiently large for the asymptotic approximation to hold. We have opted for \eqref{eq:asympregime} because it covers the moduli space exactly, as otherwise we should also estimate the volume of the region left out.\footnote{For the purposes of the volume the region $1 \leq X^I/X^{I+1} \leq C$---where strictly speaking the asymptotic approximation $X^I \gg X^{I+1}$ is not valid---does not matter. We integrate over the ratios $t^I = X^{I}/X^{I+1} \in [1, \infty)$, and while we do not control the integrand on the finite range $t^I \in [1, C]$, it is bounded there uniformly and contributes at most a constant factor. Only the tails $t^I \in [C, \infty)$ can produce growth with $R$.}

We now break down the behavior of the measure \eqref{eq:det} in the regime \eqref{eq:asympregime}, taking hierarchies $X^1 \gg X^2 \gg \ldots \gg X^{n}$ to check whether the volume integral diverges asymptotically. We begin with the asymptotic behavior of the numerator $\det\cF_{IJ}$ in \eqref{eq:det}. Since it is a homogeneous polynomial of degree $n$, we simply need to select the leading monomial, for which we write
\begin{equation}\label{eq:detFIJasymp}
    \det \cF_{IJ} \sim  (X^1)^{p_1} (X^2)^{p_2-p_1} \cdots (X^n)^{p_n-p_{n-1}} = \Big(\frac{X^1}{X^2}\Big)^{p_1} \cdots \Big(\frac{X^{n-1}}{X^{n}}\Big)^{p_{n-1}} (X^n)^{p_n}\, , 
\end{equation}
for some suitable exponents $p_1,\ldots,p_n$ associated to the asymptotic regime \eqref{eq:asympregime}. We will determine their values in terms of rank properties of the intersection numbers later in \eqref{eq:rank}. We have also rewritten its scaling in terms of ratios $ X^I/X^{I+1}$ in line with the asymptotic regime \eqref{eq:asympregime}. The fact that $\det \cF_{IJ}$ is a polynomial of degree $n$ tells us moreover that
\begin{equation}
    0 \leq p_1 \leq p_2 \leq \ldots \leq p_n = n\, .
\end{equation}
Similarly, the asymptotic behavior of the cubic prepotential $\cF $ is determined by its leading monomial in the regime \eqref{eq:asympregime}, which we write as
\begin{equation}\label{eq:Fasymp}
    \mathcal{F} \sim (X^1)^{q_1} (X^2)^{q_2-q_1} \cdots (X^n)^{q_n-q_{n-1}} = \Big(\frac{X^1}{X^2}\Big)^{q_1} \cdots \Big(\frac{X^{n-1}}{X^{n}}\Big)^{q_{n-1}} (X^n)^{q_n}\, , 
\end{equation}
where the exponents $q_1,\ldots , q_n$ now must satisfy
\begin{equation}
    0 \leq q_1 \leq q_2 \leq \ldots \leq q_n =3\, .
\end{equation}
Finally, we want to integrate over the ratios $t^I = X^I/X^{I+1}$ (for $I=1,\ldots, n-1$) and $t^n = X^n$. Then the differentials recombine as
\begin{equation}\label{eq:dX}
\begin{aligned}
    \dd^n X &= \dd X^1 \cdots \dd X^n = X^2 \cdots X^n \,  \dd \Big(\frac{X^1}{X^2}\Big) \cdots \dd \Big(\frac{X^{n-1}}{X^n}\Big)\dd (X^n) \\
    &= t^2  \cdots (t^{n-1})^{n-2}(t^n)^{n-1} \ \dd t^1  \cdots \dd t^{n-1}\dd t^n\, .
\end{aligned}
\end{equation}
Putting together these asymptotic scalings \eqref{eq:detFIJasymp}, \eqref{eq:Fasymp} and \eqref{eq:dX}, we find that the measure behaves asymptotically as
\begin{equation}\label{eq:asympmeasure}
    \dd V \sim (t^1)^{\frac{p_1-nq_1}{2}} (t^2)^{\frac{p_2-nq_2}{2}+1} \cdots (t^{n-1})^{\frac{p_{n-1} - n q_{n-1}}{2}+n-2} (t^n)^{-1}\dd t^1 \cdots \dd t^n\, .
\end{equation}
In these exponents of the ratios $t^I = X^I/X^{I+1}$, the part $(p_I-nq_I)/2$ is obtained straightforwardly from $\sqrt{\det G}$ from \eqref{eq:detFIJasymp} and \eqref{eq:Fasymp}, while the other part arises from the Jacobian $X^1 \cdots X^n$ due to the change of variables in \eqref{eq:dX}. The fact that $t^n = X^n$ always appears with the same exponent comes from the fact that $p_n=n$ and $q_n=3$, so $(p_n-n q_n)/2 + n = 0$. This reflects the fact that the volume measure is invariant under homogeneous rescalings of the $X^I$, so it can only depend on ratios $t^1 = X^1/X^2,\ldots , t^{n-1} = X^{n-1}/X^n$. Furthermore, when integrating over $t^n$, it signals that the total volume grows at least linearly due to the radial direction $\rho$ in the line element \eqref{eq:lineelement}. 

Given this asymptotic behavior of the measure, we turn to the volume integral \eqref{eq:volintegral}. We integrate each ratio $t^r = X^r /X^{r+1}$ over the interval $[1, \infty)$, where we regulate the upper bound as $t^r = b \, e^{a R}$ for some finite $a,b>0$. In appendix \ref{app:gradients} we argue for this bounds in detail: the numerator $X^r \to \infty$ is always bounded from above in this way, cf.~\eqref{eq:appXAupper}, while for the denominator $X^{r+1} \to 0$ it only obeys the corresponding lower bound \eqref{eq:appXAlower} when the face $X^{r+1}=\ldots = X^n = 0$ is at infinite distance, i.e.~$\mathcal{F}(X^{r+1}=\ldots=X^n=0)=0$. Since we will find that the volume integral over $t^r$ only diverges when this face lies at infinite distance, we do have the required upper bound on $t^r$ when it matters. To make more precise when the integral can diverge, we get by using the asymptotic form of the measure \eqref{eq:asympmeasure} the following behavior
\begin{equation}\label{eq:singleintegral}
    \int_{1}^{b e^{a R}} (t^r)^{\frac{p_r-nq_r}{2}+r-1 } \dd t^r \sim \begin{cases}
        \text{bounded}, \quad &\text{if }\frac{p_r-nq_r}{2}+r < 0 \, , \\
        R\, , \quad &\text{if }\frac{p_r-nq_r}{2}+r = 0 \, , \\
        e^{a(\frac{p_r-nq_r}{2}+r)R }\quad &\text{if }\frac{p_r-nq_r}{2}+r > 0 \, . \\
    \end{cases}
\end{equation}
Since we expect the volume to grow polynomially in $R$, as established by the finiteness argument of \cite{Delgado:2024skw}, we never expect the last case to arise. Only the second case is expected as divergent behavior, where the integral contributes a factor of $R$ to the volume growth. It is in this case that we will have to establish that $\mathcal{F}$ vanishes for $X^{r+1}=\cdots = X^n = 0$. 

\begin{table}[]
    \centering
    \begin{tabular}{c|c c c}
        Type & $q_r$ & $p_r$ & $\text{rk}(C^{\cI}_{IJ})$  \\ \hline
        $\mathrm{II}_b$ & 1 & $b-1$ & $b$\\
        $\mathrm{III}_c$ & 2 & $c+2$ & $c+2$\\
        $\mathrm{IV}_d$ & 3 & $d$ & $d$ \\
    \end{tabular}
    \caption{Summary of the limit types and the associated exponents and ranks. The exponents $q_r$ and $p_r$ specify the scaling of the prepotential $\mathcal{F}$ and determinant $\det \mathcal{F}_{IJ}$ with $t^r = X^r / X^{r+1}$. The rank $\text{rk}(C_{IJ}^{\cI})$ corresponds to the matrix \eqref{eq:KIJ} constructed out of the moduli with indices $\mathcal{I} = (1, \ldots, r)$.}
    \label{tab:limits}
\end{table}

In order to understand what volume behavior actually arises, we need to better understand the structure that underlies the exponents. The types of limits that can arise have been classified in the math literature \cite{kerr2019polarized}, see also \cite{Grimm:2018ohb,Corvilain:2018lgw, Grimm:2018cpv, Grimm:2019bey, Grimm:2019ixq, Monnee:2026bsj} for discussions in the physics literature. For recent investigations into the geometrical and stringy picture underlying these limits, cf.~\cite{Hassfeld:2025uoy,Monnee:2025ynn,Hattab:2025aok, Monnee:2025msf,Kaufmann:2026fli,Kaufmann:2026mha,Hattab:2026lho, Kaufmann:2026tsy, Kaufmann:2026rcn, Aoufia:2026hlb}. The details of this classification have been summarized in table \ref{tab:limits}.

Let us begin with the exponents $q_r = 1,2,3$ of the scaling of the prepotential $\mathcal{F}$ with $t^r = X^r/X^{r+1}$ in \eqref{eq:Fasymp}. This exponent indicates the type of the limit, which correspond respectively to a Type $\mathrm{II}_b$, $\mathrm{III}_c$ and $\mathrm{IV}_d$ limit following \cite{kerr2019polarized, Corvilain:2018lgw, Grimm:2018cpv}.\footnote{Type $\mathrm{I}_a$ do not arise in 5d supergravity theories, but show up in 4d supergravity theories as finite distance limits such as conifold points.} Let us decompose the coordinate indices as $I = (i,\kappa)$, where $i=1,\ldots, r$ and $\kappa = r+1, \ldots, n$. In terms of the intersection numbers they are classified as
\begin{align}\label{eq:types}
        \mathrm{II}_b &: \quad C_{ij K}= 0  \text{ for all $i,j ,K$}\, , \quad &C_{i\kappa\lambda} &\neq 0 \text{ for some $i ,\kappa, \lambda$}\, , \nonumber\\
        \mathrm{III}_c &: \quad C_{ijk} = 0 \text{ for all $i,j,k $}\, , \quad &C_{ij\kappa} &\neq 0 \text{ for some $i,j,\kappa$}\, , \nonumber \\
        \mathrm{IV}_d &: \quad C_{ijk} \neq 0 \text{ for some $i,j,k $}\, .
    \end{align}
Recalling the physical classification of infinite distance limits in the previous subsection \ref{sec:5d review}, Type $\mathrm{II}_b$ and $\mathrm{III}_c$ limits correspond to emergent string and decompactification limits; Type $\mathrm{IV}_d$ are not possible on the 5d vector multiplet moduli space, since the $\mathrm{F}=1$ hypersurface constraint has to be taken into account. Geometrically, the Type $\mathrm{II}_b$ indicates that the Calabi--Yau threefold admits a K3 fibration, while a Type $\mathrm{III}_c$ limit indicates an elliptic fibration.

Given these Roman numerals $\mathrm{II}, \mathrm{III}, \mathrm{IV}$ as main class for a limit, we next turn to the subscript index $b,c,d$. This indicates a hierarchy within the same class of limits, corresponding to the exponent $p_r$ associated to $\det \mathcal{F}_{IJ}$ in \eqref{eq:detFIJasymp}. Specifically, we can compute certain ranks out of the intersection numbers $C_{IJK}$ by considering the matrix
\begin{equation}\label{eq:KIJ}
    C_{IJ}^{\mathcal{I}} = \sum_{k \in \mathcal{I}} c^k C_{k IJ}\, , \qquad \mathcal{I} = (1,\ldots, r)\, ,
\end{equation}
where $c^i >0$. The rank of this matrix is independent of the choice of coefficients, as long as they are non-vanishing. Moreover, they can be directly associated to the scaling of $\det \mathcal{F}_{IJ}$ with $t^r = X^r/X^{r+1}$, where the exponents are related by
\begin{equation}\label{eq:rank}
    p_r = \begin{cases}
        \text{rank}(C_{IJ}^{\cI}), \qquad &\text{ for Type $\mathrm{III}$ and $\mathrm{IV}$ limits}, \\
        \text{rank}(C_{IJ}^{\cI})-1, \qquad &\text{ for Type $\mathrm{II}$ limits}.
    \end{cases}
\end{equation}
To understand this correspondence, consider the simple case where $\cI = \{ r=1\}$. Since $X^1$ appears in $\mathcal{F}_{IJ}$ with $K^{(1)}_{IJ} = C_{1IJ}$, $\det \mathcal{F}$ can have at most $\text{rank}(C_{1IJ})$ factors of $X^1$. However, this maximal exponent need not be attained.\footnote{As an instructive example, consider the example $\mathcal{F} = \tfrac{1}{2} X^1 (X^2)^2$ where $\det \mathcal{F}_{IJ} = \det \left(\begin{smallmatrix}
    0 & X^2 \\
    X^2 & X^1
\end{smallmatrix}\right) = -(X^2)^2$, which has no factor of $X^1$ even though $\text{rk}(C_{1IJ}) = 1$.} It follows from the properties of the intersection numbers given in \eqref{eq:types}, that in the case of Type III and IV limits the maximal exponent $p_1 = \text{rank}(C_{1IJ})$ is attained, while for Type II the exponent is $p_1 =\text{rank}(C_{1IJ})-1$.

Using this structure for the exponents coming from asymptotic Hodge theory, in the following part we go systematically through the different types of limits arising for $t^r = X^r/X^{r+1} \to \infty$. In each case we analyze how and when the volume integral diverges.

\subsubsection*{Type \texorpdfstring{$\mathrm{II}_b$}{IIb} limits}
As detailed in appendix \ref{app:uniqueness}, this type of limit can only happen for the first ratio $t^1 = X^1/X^2 \to \infty$, so that $r =1$; this follows from positive definiteness of the metric, and is related to the uniqueness of the emergent string limit. Whether the volume integral over this modulus diverges is controlled by the bound
\begin{equation}\label{eq:IIbound}
    \frac{p_1-n}{2}+1 \leq 0\, , 
\end{equation}
where we substituted $q_1 = 1$ since we have a Type $\mathrm{II}_b$ limit. Using table~\ref{tab:limits}, the exponent of $\det \mathcal{F}_{IJ}$ is related to the rank of the intersection numbers through $p_1 = \text{rk}(K^{(1)}_{IJ}) -1$. This rank in turn obeys the bound $\text{rank}(C_{IJ}^{(1)})\leq n-1$, since $C_{111}=C_{11I}=0$. Combining the two yields $p_1 \leq n-2$, so the bound \eqref{eq:IIbound} indeed holds, and is saturated precisely when $C_{IJ}^{(1)}$ attains its maximal rank. 

In the saturated case the volume diverges through the integral over $t^1 = X^1/X^2 \to \infty$. The rate of divergence with the radius $R$ is set by the upper bound that the geodesic ball imposes on $t^1$. As discussed above~\eqref{eq:singleintegral}, $X^1$ is always bounded from above, $X^1 \lesssim e^{a'R}$, as follows by~\eqref{eq:appXAupper}. We also need a corresponding lower bound \eqref{eq:appXAlower} on $X^2$: since $\mathcal{F} = 0$ for $X^2 = \ldots = X^n = 0$, we indeed have $X^2 \gtrsim e^{-a''R}$. Altogether, we thus find
\begin{equation}
    \int_1^{b e^{a R}} (t^1)^{\frac{p_1-n}{2}} \dd t^1 \sim \begin{cases}
        \text{finite} \qquad &\text{when $\text{rk}(K^{(1)}_{IJ}) < n-1$}\, , \\
        R \qquad &\text{when $\text{rk}(K^{(1)}_{IJ}) = n-1$}\, .
    \end{cases}
\end{equation}
so a saturated bound \eqref{eq:IIbound} contributes a factor of $R$ to the volume growth, and otherwise only a finite factor.

One may ask whether the rank bound can always be saturated, $\text{rk}(K^{(1)}_{IJ}) = n-1$, or whether for geometries with large Hodge number $n=h^{1,1}$ we have a strict inequality, $\text{rk}(K^{(1)}_{IJ}) < n-1$. From the geometrical interpretation of the limit $X^1 \to \infty$, in which $b$ appears in the signature $(1, 19-b)$ of the polarization lattice of a K3 surface, it follows that $b \leq 19$.\footnote{In fact, it was argued in~\cite{Hassfeld:2025uoy} that this bound should hold for Type $\mathrm{II}_b$ limits in any quantum gravity theory, not just those obtained from geometrical string compactifications.} The matrix $K^{(1)}_{IJ}$, of rank $b$, describes the intersection pairing of the $(1,1)$-forms orthogonal to this lattice. For the exponent $p_1$ of $\det \mathcal{F}_{IJ}$ this implies the upper bound
\begin{equation}
    p_1 = \text{rank}(K^{(1)}_{IJ})-1 \leq 18\, .
\end{equation}
Contrasted with the bound \eqref{eq:IIbound} obtained above, which yields $p_1 \leq n-2$, we find that \eqref{eq:IIbound} becomes a strict inequality for geometries with Hodge number
\begin{equation}
    n = h^{1,1}(Y_3) \geq 21\, .
\end{equation}
In other words, while geometries with Type $\mathrm{II}_b$ limits may have volumes that diverge with a factor of $R$ through the corresponding moduli, once the number $n$ of moduli is too large the integral over these moduli are nevertheless finite. From a physical perspective, this finiteness may be thought of as arising due to the presence of $h^{1,1}-b-1$ moduli of decoupled sectors: similar to how axions render the volume of complex moduli spaces finite, cf.~section \ref{ssec:evidence}, the length size associated to these non-K3 moduli goes to zero at a rate exponential in $R$, effectively compactifying the volume in this direction.

\subsubsection*{Type \texorpdfstring{$\mathrm{III}_c$}{IIIc} limits} 
We next consider limits $t^r = X^r/X^{r+1} \to \infty$ that are of Type $\mathrm{III}_c$, causing a quadratic growth $q_r = 2$ of the prepotential. Physically, they correspond to decompactification limits towards 6d supergravity. In geometrical situations these limits arise for Calabi--Yau threefolds that are $T^2$-fibered, where the volume of the K\"ahler base becomes large. First, let us consider the general situation without inferring from this geometrical structure. Using positive-definiteness of the metric, we argue in appendix \ref{app:III} that the exponent $p_r$ relevant for the volume integral is bounded as
\begin{equation}\label{eq:IIIrankbound}
    p_r = \text{rank}(C_{IJ}^{\cI}) \leq n - r +1\, .
\end{equation}
Using this bound, we find that the exponent appearing directly in the volume integral is bounded from above as
\begin{equation}
    \frac{p_{r} - 2 n}{2} + r \leq -\frac{1}{2}(n-r-1) \leq 0  \, .
\end{equation}
where we substituted $q_r=2$, and in the second step used that $r \leq n-1$. The volume integral over $t^r$ diverges when the bound is saturated, and is finite otherwise. 

Analogous to the Type $\mathrm{II}_b$ limit, the rate of divergence with the radius $R$ is set by the upper bound that the geodesic ball imposes on $t^r$. As discussed above \eqref{eq:singleintegral}, $X^r$ is always bounded from above, $X^r \leq e^{a'R}$, as follows by \eqref{eq:appXAupper}. We also need a corresponding lower bound \eqref{eq:appXAlower} on $X^{r+1}$: since $\mathcal{F} = 0$ for $X^{r+1} = \ldots = X^n = 0$ for a Type $\mathrm{III}_c$ limit, we indeed have $X^{r+1} \gtrsim e^{-a''R}$. Altogether, we thus find
\begin{equation}\label{eq:IIIvolint}
    \int^{b e^{aR}} (t^r)^{\frac{p_r-2n}{2}+r-1} \sim \begin{cases}
        \text{finite} \quad &\text{when $r < n-1$}\, , \\
                R \quad &\text{when $r = n-1$}\, .
    \end{cases}
\end{equation}
We left the rank condition on $C_{IJ}^{\cI}$ out, since for $r=n-1$ it automatically obeys $\text{rk}(C_{IJ}^{\cI})=2$, since it must be at least two. Thus at most one of the moduli resulting in a Type $\mathrm{III}_c$ limit may contribute a single factor of $R$ to the growth of the volume.

To understand the difference between the finite and divergent situation, let us switch to the geometrical setting. In this case the limit results from an elliptically fibered Calabi--Yau threefold, where $X^1,\ldots, X^r$ parametrize volumes of vertical divisors associated to the base of the elliptic fibration. In general, we expect therefore $r \leq h^{1,1}(B_2)$. Moreover, one may obtain the rank bound \eqref{eq:IIIrankbound} straightforwardly from the underlying structure of the intersection numbers, cf.~\cite{Bonetti:2011mw} for their properties. In general, the Hodge numbers of the K\"ahler base and Calabi---Yau threefold satisfy the Shioda-Tate-Wazir formula (cf.~\cite{Weigand:2018rez})
\begin{equation}\label{eq:STW}
    h^{1,1}(Y_3) = h^{1,1}(B_2)+1 + \text{rk}(\mathfrak{g}) + \text{rk(MW)}\, ,
\end{equation}
where $\text{rk}(\mathfrak{g})$ denotes the rank of the gauge algebra and $\text{rk(MW)}$ the rank of the Mordell-Weil group. The volume integral in \eqref{eq:IIIvolint} is divergent precisely when these sectors are absent: $\text{rk}(\mathfrak{g}) = \text{rk(MW)} = 0$. In other words, the moduli directions related to these sectors compactify the volume along the limit $t^r \to \infty$.

Finally, let us investigate if  the volume along Type $\mathrm{III}_c$ can always diverge, or whether for geometries with large Hodge $n=h^{1,1}(Y_3)$ it must be finite. To be concrete, we will argue for a strict inequality on the Hodge numbers, $h^{1,1}(B_2)< h^{1,1}(Y_3)-1$ for large enough $h^{1,1}(Y_3)$. Recall that a Type $\mathrm{III}_c$ limit results in a 6d supergravity theory. The Hodge number of the base counts the number of tensor multiplets as $T = h^{1,1}(B_2)-1$. Together with the number of hypermultiplets $H$ and charged vector multiplets $V$, these must obey the anomaly cancelation condition
\begin{equation}
    H-V = 273 - 29 T\, .
\end{equation}
For an elliptic fibration with $h^{1,1}(Y_3) = h^{1,1}(B_2)+1$ we have no charged vector multiplets, so $V=0$. Since the number of hypermultiplets must be non-negative, $H\geq 0$, this leads to the bound
\begin{equation}
     T = h^{1,1}(B_2) -1 \leq 9\, .
\end{equation}
The volume integral along Type $\mathrm{III}_c$ limits therefore must be finite for Calabi--Yau threefolds with
\begin{equation}
    n = h^{1,1}(Y_3) \geq 12\, .
\end{equation}
In other words, while geometries with Type $\mathrm{III}_c$ limits may have volumes that diverge with a factor of $R$ through one of these moduli, once the number $n$ of moduli is too large, these integrals are nevertheless finite. Similar to Type $\mathrm{II}_b$ limits, this finiteness may be thought of physically as arising due to other field theory sectors in \eqref{eq:STW}, i.e. the presence of gauge algebras or the Mordell-Weil group. Only without these sectors the volume can actually diverge, and otherwise they compactify the volume along this direction.

\subsubsection*{Type \texorpdfstring{$\mathrm{IV}_d$}{IVd} limits}
We finally consider limits $t^r \to \infty$ that are of type $\mathrm{IV}_d$, causing the prepotential to grow cubically with this modulus, i.e.~$q_r=3$. Strictly speaking these limits cannot be taken on the $\mathcal{F}=1$ hypersurface, because the prepotential always diverges, which cannot be compensated by sending other moduli to zero. However, we are studying the volume on the full K\"ahler cone and then truncating to the $\mathcal{F}=1$ hypersurface, so we should also take these limit types into account.

Let us begin with the exponent that appears in the volume integral over $t^r$. Bounding the rank by $p_r = \text{rk}(C_{IJ}^\cI) \leq n$, we find for the exponent of the integrand 
\begin{equation}
    \frac{p_r-3 n}{2}+r \leq r - n  \leq 0\, .
\end{equation}
In turn, we see that the volume only diverges for limits with $r=n$; $p_n=n$ follows automatically, because $\mathcal{F}_{IJ}(X^I = c^I) = C_{IJ}^{\cI}$ must be full-rank in the interior of the K\"ahler cone. To see how the volume integral diverges, we need to know how the upper bound set by the geodesic ball scales with $R$: we are taking $t^n = X^n \to \infty$ here, and know from \eqref{eq:appXAupper} that $X^n$ is always bounded from above by $X^n \leq b\,  e^{a R}$. In contrast to previous limits with $r < n$, we do not need to lower-bound a dividing modulus $X^{r+1}$ anymore. For the volume integral we then find that
\begin{equation}\label{eq:IVintegral}
    \int^{b e^{a R}} (t^r)^{\frac{p_r-3n}{2}+r-1 } \dd t^r \sim \begin{cases}
        \text{finite} \qquad &\text{when $r < n$}\, ,\\
        R \qquad &\text{when $r=n$}\, .
    \end{cases}
\end{equation}
Thus only the final modulus $t^r=t^n$ contributes a factor of $R$ to the volume, while all other previous moduli with a limit of Type $\mathrm{IV}_d$ contribute a finite factor. This divergence is related to the homogeneity of the volume measure; in \eqref{eq:volintegral} this is reflected by the fact that $t^n$ always appears as $\dd t^n/t^n$. In the expansion \eqref{eq:lineelement} of the line element, it corresponds to the integral over the overall volume modulus $\mathcal{F}=\rho^3$ of the Calabi--Yau threefold. This factor of $R$ is therefore always present in the divergence of the volume on the K\"ahler cone, but should be removed when switching to the $\mathcal{F}=1$ hypersurface.

\subsubsection*{Linearity and finiteness at large \texorpdfstring{$h^{1,1}$}{h11}}
We conclude the asymptotic analysis by combining the bounds on volume growth at large $n=h^{1,1}$. So far we have established that Type $\mathrm{II}$ limits contribute a factor of $R$ at most up to $h^{1,1} \leq 20$, while Type $\mathrm{III}$ limits can yield a factor of $R$ up to $h^{1,1} \leq 11$. We leave out Type $\mathrm{IV}$ limits from this discussion, since they only contribute a factor of $R$ to the volume growth perpendicular to the $\mathcal{F}=1$ hypersurface. While both Type $\mathrm{II}$ and $\mathrm{III}$ limits can simultaneously contribute a factor of $R$ to the volume growth, this turns out to restrict the number of moduli to $h^{1,1} \leq 3$. In other words, beyond $h^{1,1} > 3$ the volume can grow at most linearly with $R$ since only one of the two limits can contributes a factor, while for $h^{1,1}>20$ it must be finite.

To see when Type $\mathrm{II}$ and $\mathrm{III}$ limits can simultaneously contribute a factor of $R$, we have to compare the rank conditions that this imposes. For Type $\mathrm{II}$ limits it requires $p_1 = \text{rk}(C_{1IJ})-1 = n-2$, while for Type $\mathrm{III}$ limits it must be the second-to-last modulus with exponent $p_{n-1} = \text{rank}(C^{\mathcal{I}_{n-1}}_{IJ}) = 2$. The crucial point is now that the ranks $\text{rank}(C^{\mathcal{I}}_{n-1})$ obey enhancement rules between the singularity types, cf.~\cite{kerr2019polarized, Grimm:2018cpv, Corvilain:2018lgw, Grimm:2019bey}. Between a Type $\mathrm{II}_b$ and $\mathrm{III}_c$ limit this rule gives
\begin{equation}\label{eq:enhance}
    2 =c+2 = \text{rk}(C^{\mathcal{I}_{n-1}}_{IJ}) \geq \text{rk}(C_{1IJ}) = b = n-1\, .
\end{equation}
So both limits can contribute a factor of $R$ to the volume when $n = h^{1,1}\leq 3$, while for $n = h^{1,1} > 3$ the volume can grow at most linearly. This fits precisely with the absence of quadratic volume growths observed in examples with $h^{1,1}=4$ in section \ref{ssec:examplesh11=4}.

\subsection{Examples}
We now turn to examples of vector multiplet moduli spaces of Calabi--Yau threefolds with $h^{1,1} =3$ and $h^{1,1}=4$. In addition to the handful of examples displayed here, we have performed a scan across all such complete intersection Calabi--Yau threefolds \cite{Candelas:1987kf, Anderson:2017aux} within a reference chamber. We omit the case $h^{1,1}=2$: there the $\mathcal{F}=1$ hypersurface is one-dimensional, so its induced metric can always be brought to flat form---the volume grows either linearly or remains finite in the radius, depending on whether the hypersurface contains infinite distance limits. The $h^{1,1}=3$ examples serve as test cases for our numerical method of computing moduli space volumes, since there the results can oftentimes still be checked against analytical computations. We always find a Euclidean behavior of the volume, with at most a quadratic growth rate as expected for these two-dimensional moduli spaces. For $h^{1,1}=4$ analytical control is largely lost, but our numerical and asymptotic results consistently give
\begin{equation}
    \volume B_R \lesssim R\, ,
\end{equation}
for geodesic balls on the $\mathcal{F}=1$ hypersurface. This is surprising in two respects. First, dimensional counting would suggest cubic growth, but as explained in section \ref{ssec:5dvolumes}, asymptotic Hodge theory generally bounds this to be quadratic, regardless of the dimension. Second, even this quadratic growth is never attained among the $h^{1,1}>3$ examples we studied; this matches precisely with the bound we obtained from the enhancement rule \eqref{eq:enhance} between Type $\mathrm{II}_b$ and $\mathrm{III}_c$ limits.

\subsubsection{Examples with \texorpdfstring{$h^{1,1}=3$}{h11=3}}
\label{sec:h113}
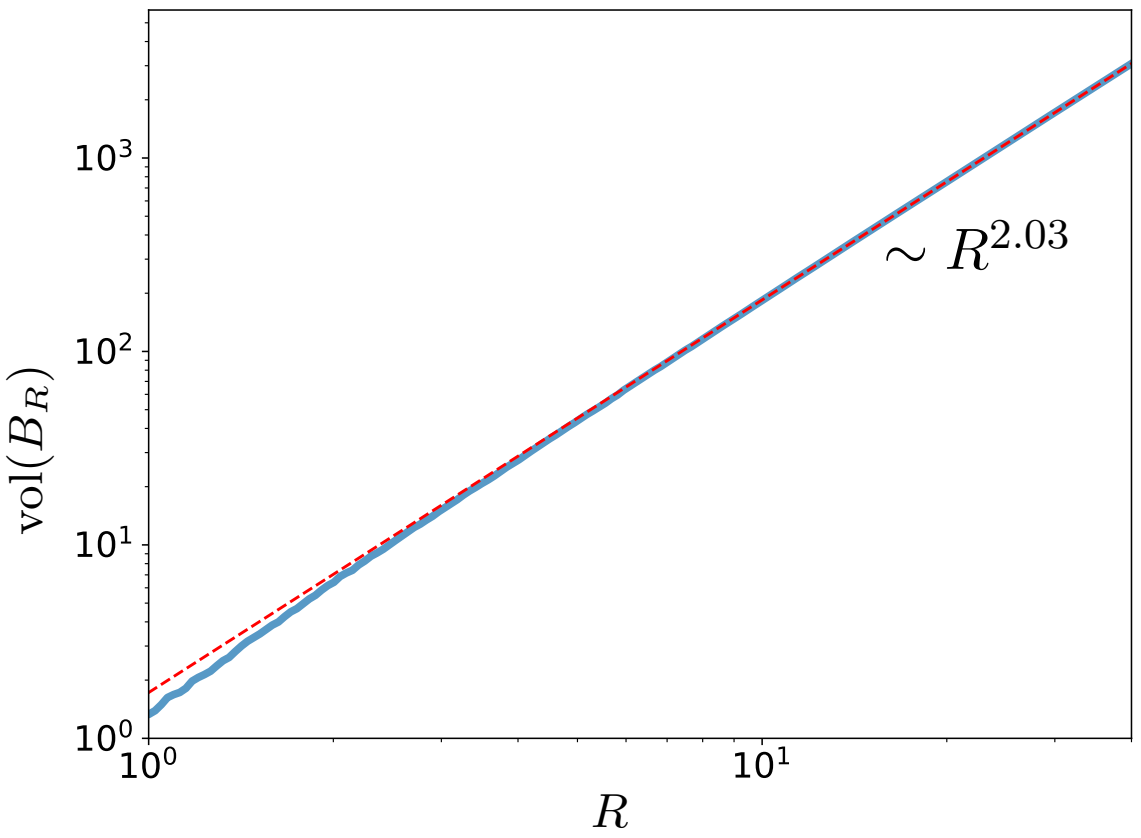
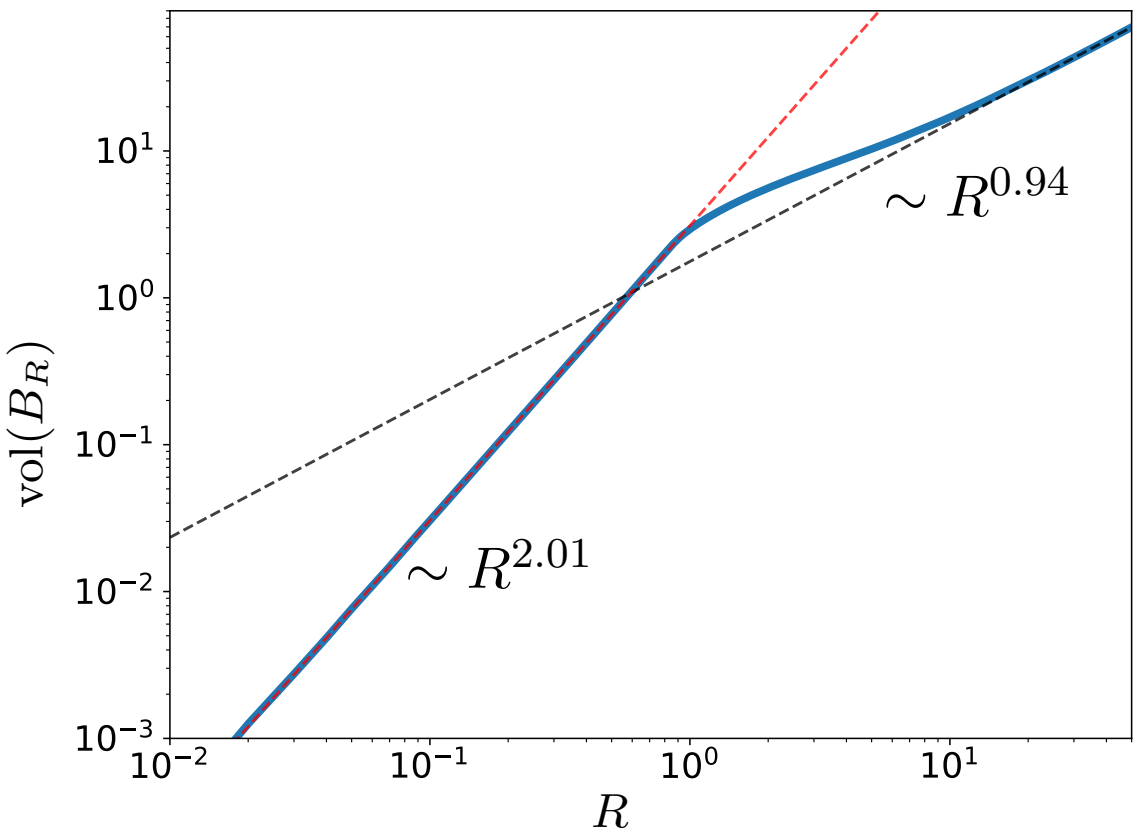
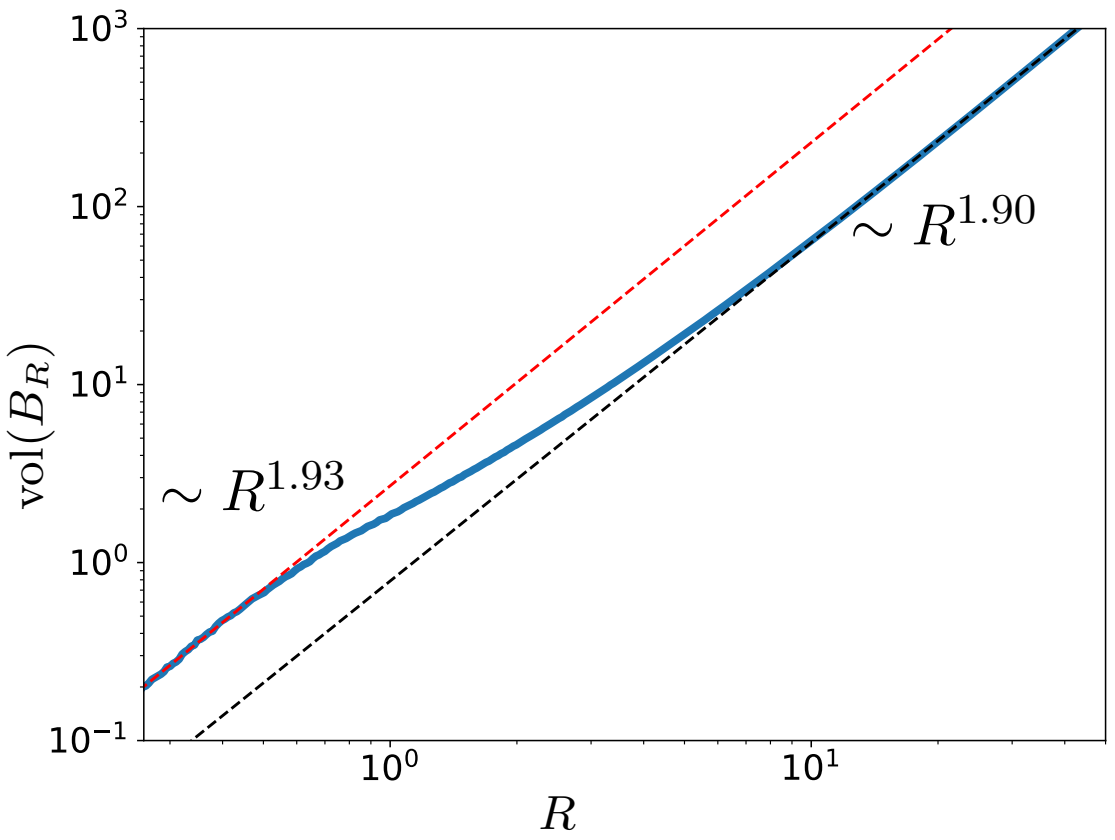
\begin{figure}[tp]
    \centering
    \begin{subfigure}{.475\textwidth}
    \includegraphics[width=\linewidth]{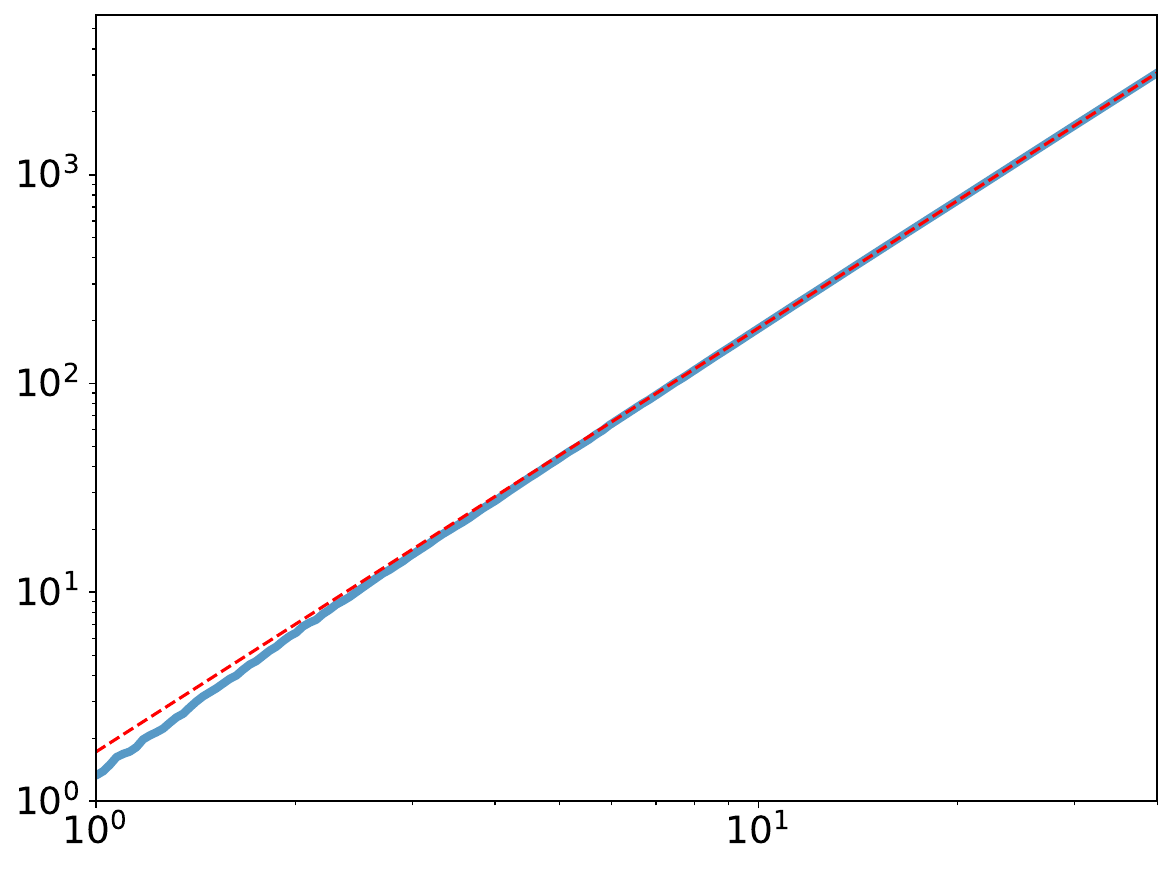}
    \begin{picture}(0,0)
        % \put(95,20){\footnotesize $R$}
        \put(155,115){$\sim R^{2.03}$}
        % \put(0,65){\rotatebox{90}{\footnotesize $\mathrm{vol}(B_R)$}}
        \put(100,10){\footnotesize $R$}
        \put(-10, 65){\rotatebox{90}{\footnotesize $\mathrm{vol}(B_R)$}}
    \end{picture}\vspace*{-0.3cm}
    \caption{STU model}\label{fig:STU}
    \end{subfigure}
    \hfill
    \begin{subfigure}{.475\textwidth}
    \includegraphics[width=\linewidth]{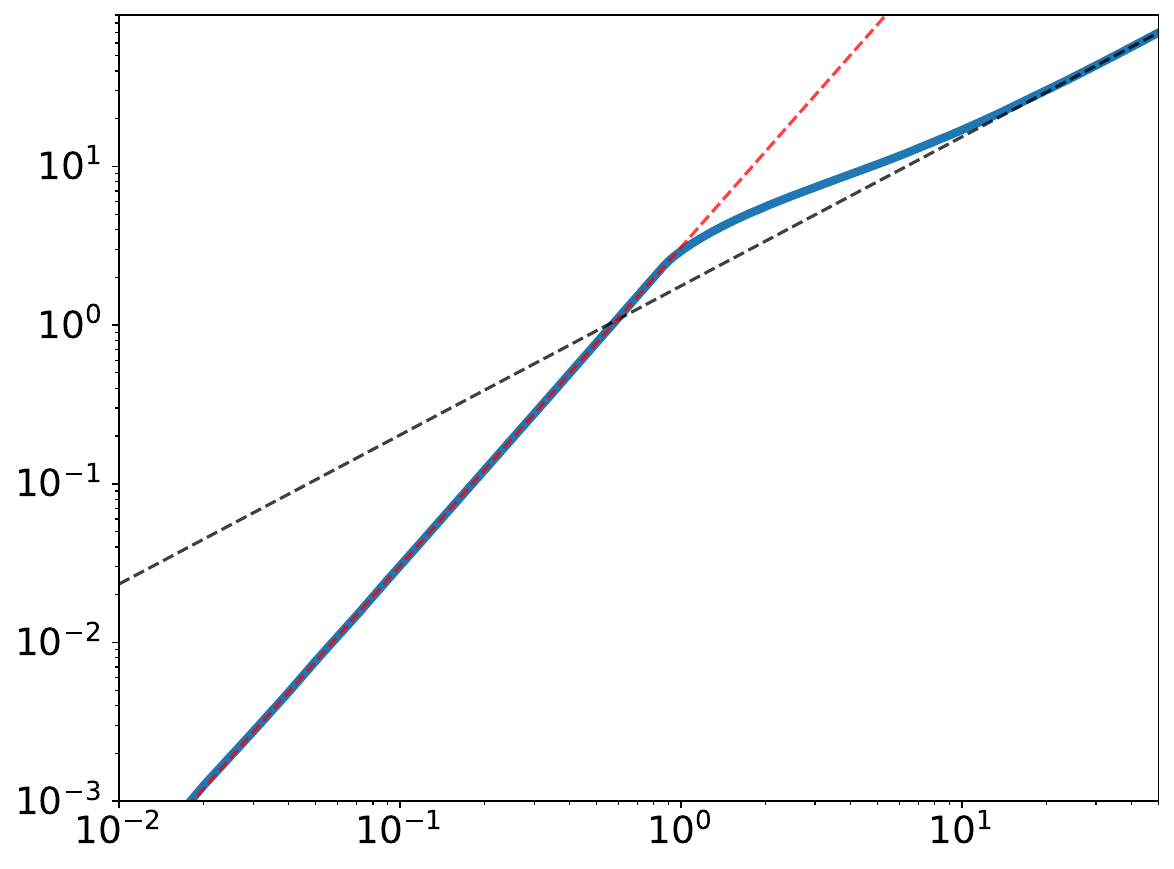}
    \begin{picture}(0,0)
        \put(100,10){\footnotesize $R$}
        \put(-10, 70){\rotatebox{90}{\footnotesize $\mathrm{vol}(B_R)$}}
        \put(65,55){$\sim R^{2.01}$}
        \put(155,125){$\sim R^{0.94}$}
    \end{picture}\vspace*{-0.3cm}
    \caption{CICY 7870}
    \label{fig:7870}
    \end{subfigure}
    \hfill
    \begin{subfigure}{.475\textwidth}
    \includegraphics[width=\linewidth]{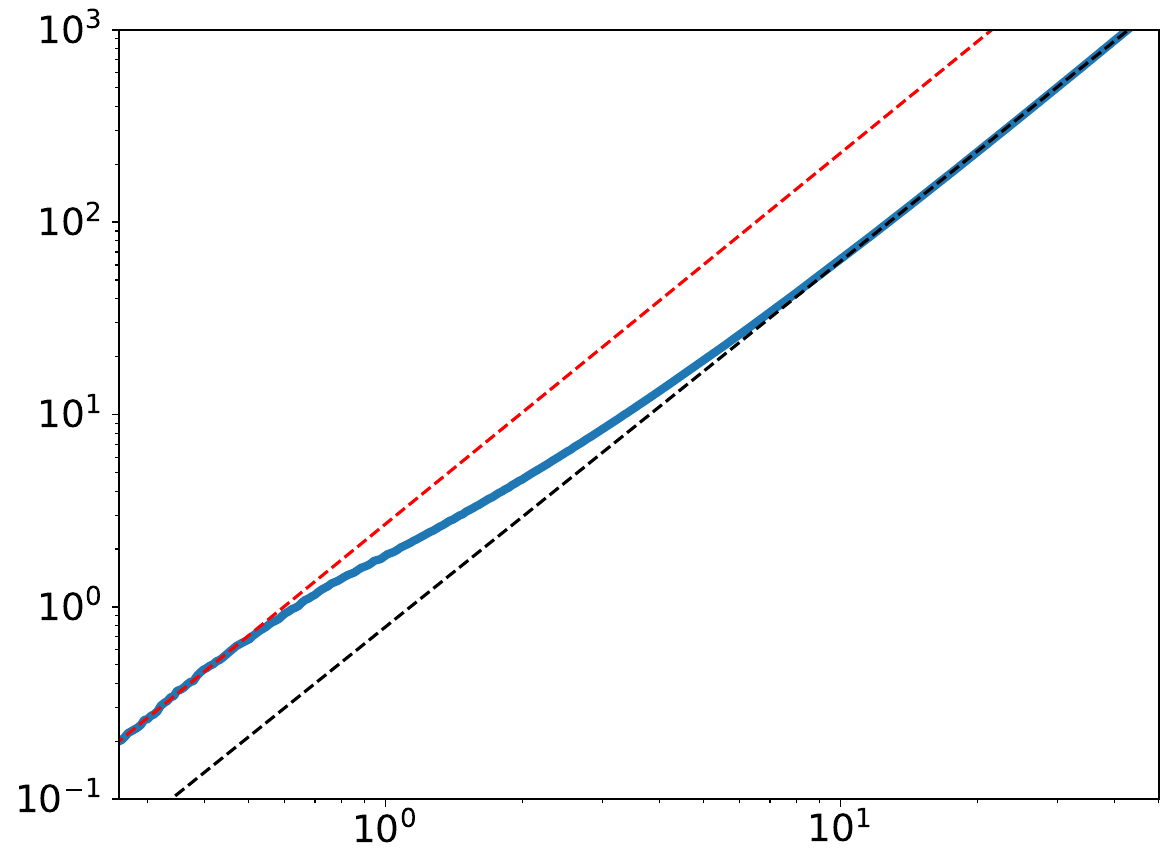}
        \begin{picture}(0,0)\vspace*{-1.2cm}
            \put(95,10){\footnotesize $R$}
            \put(20,70){ $\sim R^{1.93}$}
            \put(150,120){ $\sim R^{1.90}$}
            \put(-5,70){\rotatebox{90}{\footnotesize $\mathrm{vol}(B_R)$}}
        \end{picture}\vspace*{-0.3cm}
        \caption{KMV Calabi--Yau threefold}
        \label{fig:XKMV volume}
\end{subfigure}
    \caption{The volume growths of the three Calabi--Yau threefold examples with $h^{1,1}=3$. The blue curves indicate the volume of geodesic balls computed from the numerical volume estimator. The dashed lines give the asymptotes of these volume curves as power-laws in $R$. For the KMV Calabi--Yau threefold we have also indicated the finite distance to the flop wall by a vertical dashed line.}
    \label{fig:volumesh11=3}
\end{figure}

We begin our example analysis from three Calabi--Yau threefolds with $h^{1,1}=3$: the STU model, the CICY 7870 and the KMV Calabi--Yau threefold. Each serves a different purpose: an example where we compute the volume growth analytically, a tractable example where we apply the asymptotic method of section \ref{ssec:5dvolumes}, and an example where we compute the volume growth across multiple chambers of the K\"ahler cone. We encounter quadratic volume growths for the STU model and the KMV Calabi--Yau threefold, while the volume of CICY 7870 grows linearly with the radius. We also provide a numerical analysis of the moduli space volume as depicted in figure \ref{fig:volumesh11=3}.

\paragraph{STU model.} As first example at $h^{1,1}=3$ we consider the so-called STU model, named for the form of its prepotential. Geometrically, it arises as the K\"ahler moduli space of a six-torus compactification on $T^6 = (T^2)^3$ (including suitable orbifolding to remove additional moduli). Each field corresponds to the real K\"ahler modulus of one of the two-tori. This model serves as a good starting point, since the prepotential is so simple that the volume can be computed analytically. In this way, it sets the benchmarks for our asymptotic and numerical analyses. Let us first write down the prepotential as
\begin{equation}
    \cF=X^1X^2X^3\,,
\end{equation}
following the conventions used throughout this paper. The K\"ahler cone is given by the positive octant $X^1, X^2, X^3 \geq 0$. Let us briefly discuss the  infinite distance limits that can arise. By using the $S_3$ exchange symmetry of the coordinates, there are two possible situations while keeping $\cF$ finite: (1) sending $X^1 \sim \lambda$ and $X^{2}, X^3 \sim \lambda^{-1/2}$ with $\lambda \to \infty$, resulting in an emergent string limit; and (2), $X^1, X^2 \sim \lambda$ and $X^3 \sim \lambda^{-2}$ resulting in a 6d decompactification limit. From these infinite distance limits, we expect a quadratic volume growth on the $\mathcal{F}=1$ hypersurface, or equivalently a cubic growth in the full K\"ahler cone.

Let us now compute the volume growth explicitly. First, we fix a convenient parametrization of the moduli space, which is given by
\begin{equation}
    X^1 = e^{\frac{1}{\sqrt{3}} u^1 + u^2}\, , \quad X^2 = e^{\frac{1}{\sqrt{3}} u^1 -u^2}\, , \quad X^3 = e^{-\frac{2}{\sqrt{3}}u^1}\, .
\end{equation}
In these coordinates we get the two-dimensional Euclidean metric on the $\mathcal{F}=1$ hypersurface
\begin{equation}
    \dd s^2 = \dd u_1^2+\dd u_2^2\, .
\end{equation}
Consequently, the volume of geodesic balls inside the moduli space must grow as
\begin{equation}
    \vol (B_R ) = \pi R^2\, .
\end{equation}
While this analytical result is undisputed, it is nevertheless instructive to briefly compare against our numerical and asymptotic methods. Both approaches also give a quadratic volume growth of the $\mathcal{F}=1$ hypersurface: the growth using the volume estimator is depicted in figure \ref{fig:STU}, while the exponents for the volume measure are collected in table \ref{tab:STU}. The agreement of these alternative methods is particularly encouraging for the other models, where an analytical computation of the volume is not feasible.

\paragraph{CICY 7870.} We next turn to an example of a Calabi--Yau threefold given by a complete intersection in projective space. For general classifications of such CICYs we refer to \cite{Candelas:1987kf,Anderson:2017aux}. Following the labeling of the latter reference, we consider CICY 7870. This model we find to have a volume that grows linearly with the radius. However, in contrast to the STU model, we can no longer rely on analytic methods, and have to study the volume growth by numerical and asymptotic techniques. Before we get into this, let us review this geometry briefly. The configuration matrix of this CICY is given by
\begin{equation}
    X_{7870} = \left[
{\setlength{\arraycolsep}{5pt}
\begin{array}{c|cccccc}
\mathbb{P}^1 & 0 & 2\\
\mathbb{P}^2 & 1 & 2 \\
\mathbb{P}^2 & 1 & 2
\end{array}
}
\right].
\end{equation}
The K\"ahler cone for this example is the first orthant. This can be verified explicitly: the K\"ahler cone of the ambient variety provides an inner bound of the K\"ahler cone of the Calabi-Yau. Because the ambient variety is a product of projective spaces, its K\"ahler cone is the first orthant.  An outer bound can be obtained by computing Gopakumar-Vafa (GV) invariants of curves in the geometry. This compuation can be performed using the algorithm of \cite{Hosono:1993qy,Hosono:1994ax}, as implemented in \texttt{CYTools} \cite{Demirtas:2023als, Demirtas:2022hqf}. The cone of non-vanishing GV invariants for this example is the first orthant: the GV invariants of the generators are $48$, $60$, and $60$, respectively. This provides an inner bound for the Mori cone, which dualizing gives an outer bound for the K\"ahler cone. Since the inner bound and outer bound agree, we find that the K\"ahler cone of CICY 7870 is exactly the first orthant.

We can further analyze what happens on each of the faces of this K\"ahler cone. Each of the facets is characterized by $X_i \rightarrow 0$. Using the methods of \cite{Gendler:2022ztv}, one can show that each facet is a flop wall: at each wall, a nilpotent curve shrinks, and crossing the facet yields a birationally equivalent Calabi-Yau threefold. In fact, the flopped phases are indeed isomorphic to the original threefold. This can be shown by finding  explicit linear maps that take the generators of the original K\"ahler cone to the generators of the new K\"ahler cones, as well as the intersection numbers, second Chern class, and GV invariants. It therefore suffices to study the volume growth in the original phase to understand the global volume growth.

The cubic prepotential for M-theory on this CICY is given by
\begin{equation}
    \mathcal{F} = X_1 X_2^2 + 4 X_1 X_2 X_3 + X_2^2 X_3 + X_1 X_3^2 + X_2 X_3^2\, .
\end{equation}
From this prepotential we see that there are two possible types of infinite distance limits on the $\mathcal{F}=1$ hypersurface: (1) an emergent string limit, where we send $X_1 \sim \lambda \to \infty$ and $X_2, X_3 \sim \lambda^{-1/2} \to 0$, or (2) a 6d decompactification limit where either $X^2 \sim \lambda \to \infty$ and $X^1,X^3 \sim \lambda^{-2} \to 0$ or $X^3 \sim \lambda \to \infty$ and $X^1,X^2 \sim \lambda^{-2} \to 0$. Indeed this Calabi--Yau threefold admits K3 and $T^2$ fibrations, as one may independently verify from the configuration matrix given above. Since the one-modulus limits lie in different parts of the moduli space, the volume grows at most linearly with $R$, which is indeed the case
\begin{equation}
    \vol (B_R ) \sim R\, .
\end{equation}
This is confirmed numerically in figure \ref{fig:7870}: the volume growth starts quadratically in the interior of the moduli space---as expected from a two-dimensional space---but then falls off to a linear rate asymptotically. Also the exponents in the table \ref{tab:7870} indicate this behavior: only the emergent string limit contributes a factor of $R$, while the 6d decompactification limits have convergent integrals.

Let us now investigate this asymptotic behavior in detail by following the approach of section \ref{ssec:5dvolumes}. Since the infinite distance where the volume diverges lies along $X^1 \to \infty$, we take the asymptotic regime
\begin{equation}
    X^1 \gg X^2 \gg X^3\, .
\end{equation}
The other ordering $X^1 \gg X^3 \gg X^2$ follows analogously. We integrate each of these ratios $X^1/X^2$ and $X^2/X^3$ from some finite value to infinity. The dependence of the volume measure on these ratios is given by  \ref{eq:asympmeasure}, where all exponents of this CICY have been collected in table \ref{tab:7870}. Let us briefly go over the exponents needed for our asymptotic regime. The scaling exponents of the prepotential are $q_{\mathcal{I}} = (1, 3, 3)$ for $\mathcal{I} = \{1\}, \{1,2\}, \{1,2,3\}$. The ranks associated to the intersection numbers are given by
\begin{equation}
    \text{rk}(K^{\mathcal{I}}_{IJ} ) = (2, 3,3)\, .
\end{equation}
This leads to $p_{\mathcal{I}} = (1,3,3)$, since the first entry needs to be shifted by one when $q_{\mathcal{I}} = 1$. In total, the volume measure then scales with exponents $\tfrac{1}{2}(p_{\mathcal{I}} -3 q_{\mathcal{I}}) + |\mathcal{I}|$ as
\begin{equation}
    \dd V \sim \left(\frac{X^1}{X^2}\right)^{-1} \left( \frac{X^2}{X^3}\right)^{-2} (X^3)^{-1}\ \dd \Big(\frac{X^1}{X^2}\Big) \dd \Big(\frac{X^2}{X^3}\Big) \dd X^3\, .
\end{equation}
The integral over $X^3$ simply corresponds to the overall volume $\mathcal{F} = \rho^3$ of the Calabi--Yau threefold, which is kept fixed in the vector multiplet sector, and hence may be disregarded. On the other hand, out of the integrals over the ratios $t^1 = X^1/X^2$ and $t^2 = X^2/X^3$, we see that the first is divergent and therefore gives $\vol (B_R ) \sim R$. This linear growth matches with the numerical simulation in figure \ref{fig:7870}.

\begin{table}
\begin{subtable}{0.5\textwidth}
\begin{tabular}{lcccc}
$\mathcal{I}$ & Type & $p_{\mathcal{I}}$ & $q_{\mathcal{I}}$ & $\tfrac{p_{\mathcal{I}}-3 q_{\mathcal{I}}}{2}+|\mathcal{I}|$\\ \hline
\{1\} & $\mathrm{II}_{2}$ & 1 & 1 & 0 \\
\{2\} & $\mathrm{II}_{2}$ & 1 & 1 & 0 \\
\{3\} & $\mathrm{II}_{2}$ & 1 & 1 & 0 \\
\{1, 2\} & $\mathrm{III}_0$ & 2 & 2 & 0\\
\{1, 3\} & $\mathrm{III}_0$ & 2 & 2 & 0\\
\{2, 3\} & $\mathrm{III}_0$ & 2 & 2 & 0\\  
\{1, 2, 3\} & $\mathrm{IV}_3$ & 3 & 3 & 0
\end{tabular}
\caption{STU model.}\label{tab:STU}
\end{subtable}
\begin{subtable}{0.5\textwidth}
\begin{tabular}{lcccc}
$\mathcal{I}$ & Type & $p_{\mathcal{I}}$  & $q_{\mathcal{I}}$ & $\tfrac{p_{\mathcal{I}}-3 q_{\mathcal{I}}}{2}+|\mathcal{I}|$\\ \hline
\{1\} & $\mathrm{II}_{2}$ & 1 & 1 & 0 \\
\{2\} & $\mathrm{III}_1$ & 3 & 2 & $-\frac{1}{2}$ \\
\{3\} & $\mathrm{III}_1$ & 3 & 2 & $-\frac{1}{2}$ \\
\{1, 2\} & $\mathrm{IV}_3$ & 3 & 3 & $-1$\\
\{1, 3\} & $\mathrm{IV}_3$ & 3 & 3 & $-1$\\
\{2, 3\} & $\mathrm{IV}_3$ & 3 & 3 & $-1$\\  
\{1, 2, 3\} & $\mathrm{IV}_3$ & 3 & 3 & 0
\end{tabular}
\caption{CICY 7870.}\label{tab:7870}
\end{subtable}
\begin{subtable}{0.5\textwidth}
\begin{tabular}{lcccc}
$\mathcal{I}$ & Type & $p_{\mathcal{I}}$ & $q_{\mathcal{I}}$ & $\tfrac{p_{\mathcal{I}}-3 q_{\mathcal{I}}}{2}+|\mathcal{I}|$\\ \hline
\{1\} & $\mathrm{IV}_2$ & 2 & 3 & $-\frac{5}{2}$ \\
\{2\} & $\mathrm{III}_0$ & 2 & 2 & $-1$ \\
\{3\} & $\mathrm{II}_{2}$ & 1 & 1 & 0 \\
\{1, 2\} & $\mathrm{IV}_3$ & 3 & 3 & $-1$\\
\{1, 3\} & $\mathrm{IV}_3$ & 3 & 3 & $-1$\\
\{2, 3\} & $\mathrm{III}_0$ & 2 & 2 & 0\\  
\{1, 2, 3\} & $\mathrm{IV}_3$ & 3 & 3 & 0
\end{tabular}
\caption{KMV threefold phase I.}\label{tab:KMV_I}
\end{subtable}
\begin{subtable}{0.5\textwidth}
\begin{tabular}{lcccc}
$\mathcal{I}$ & Type & $p_{\mathcal{I}}$ & $q_{\mathcal{I}}$ & $\tfrac{p_{\mathcal{I}}-3 q_{\mathcal{I}}}{2}+|\mathcal{I}|$\\ \hline
\{1\} & $\mathrm{IV}_2$ & 2 & 3 & $-\frac{5}{2}$ \\
\{2\} & $\mathrm{III}_0$ & 2 & 2 & $-1$ \\
\{3\} & $\mathrm{IV}_1$& 1 & 3 & $-3$ \\
\{1, 2\} & $\mathrm{IV}_3$ & 3 & 3 & $-1$\\
\{1, 3\} & $\mathrm{IV}_2$ & 2 & 3 & $-\frac{3}{2}$\\
\{2, 3\} & $\mathrm{IV}_2$& 2 & 3 & $-\frac{3}{2}$\\  
\{1, 2, 3\} & $\mathrm{IV}_3$& 3 & 3 & 0
\end{tabular}
\caption{KMV threefold phase II.}\label{tab:KMV_II}
\end{subtable}
\caption{Exponents in the infinite distance behavior of the volume measure of the $h^{1,1}=3$ Calabi--Yau threefolds. The tables list the sets $\mathcal{I}$ of moduli taken to the limit, the rank of the corresponding matrix $K^{\mathcal{I}}_{IJ}$, and the scaling of the prepotential. }\label{tab:h11=3}
\end{table}

\paragraph{Calabi--Yau threefold $X_{\rm KMV}$.} As final example with $h^{1,1}=3$ we consider the Calabi--Yau threefold studied in \cite{Klemm:1996hh,Alim:2021vhs} which we will refer to as $X_{\rm KMV}$. This model gives rise to a volume that grows quadratically with $R$, but---unlike the STU model---cannot be computed by purely analytic methods. Moreover, it features an extended K\"ahler cone that has two chambers, and we analyze the volume across both of these. Before we compute this volume, let us first summarize the relevant aspects of this geometry. The prepotentials in the two chambers can be respectively parameterized as
\begin{align}
    \cF^{(I)}&=\frac43 (X^1)^3+\frac32 (X^1)^2X^2+\frac12 X^1(X^2)^2+(X^1)^2X^3+X^1X^2X^3\,,\\
    \cF^{(II)}&=\cF^{(I)}-\frac16(X^3)^3\,,
\end{align}
such that the extended K\"ahler cone is
\begin{align}
    K_\infty[X_{\rm KMV}]&=K_I\cup K_{II}
    % =\big\{X^1,X^2,X^3\geq 0\big\}\cup \big\{X^1+X^3,X^2+X^3,-X^3\geq 0\big\}\,,\nonumber\\
    % &
    =\big\{X^1,X^2\geq 0\, ;\ X^1, X^2\geq -X^3\big\}\,.
\end{align}
The two phases correspond to $X^3 \geq 0$ and $X^3 \leq 0$, so $\cF^{(I)}$ is readily given in a K\"ahler cone basis with $X^1, X^2, X^3 \geq 0$. On the other hand, for $\cF^{(II)}$ we can perform the change of coordinates 
$X^1 = Y^1+Y^3, X^2=Y^2+Y^3, X^3 = - Y^3$, which yields
\begin{equation}
\begin{aligned}
    \mathcal{F}^{(II)} = \, &\frac{4}{3}(Y^1)^3 + \frac{3}{2} (Y^1)^2 Y^2 + \frac{1}{2} Y^1 (Y^2)^2 + \frac{9}{2} (Y^1)^2 Y^3 + 3 Y^1 Y^2 Y^3 \\
    &+\frac{1}{2} (Y^2)^2 Y^3 + \frac{9}{2} Y^1 (Y^3)^2 + \frac{3}{2} Y^2 (Y^3)^2 + \frac{3}{2} (Y^3)^3\, ,
\end{aligned}
\end{equation}
with $K_{II}$ now given by $Y^1, Y^2, Y^3 \geq 0$.

As analyzed in \cite{Alim:2021vhs}, $K_\infty[X_{\rm KMV}]$ has four finite-distance boundaries: (1) a flop wall connecting the two chambers at $X^3=0$; (2) two CFT walls each located along the co-dimension one slices $X^1=-X^3$ and $X^2=-X^3$; and (3) an $SU(2)$ wall located along $X^2=0$. On the other hand, for the volume to diverge we need infinite distance limits. These can be most conveniently read off from $\mathcal{F}^{(I)}$ as: (1) an emergent string limit when $X^3 \sim \lambda \to \infty$ while $X^1, X^2 \sim \lambda^{-1/2} \to 0$; and (2) a 6d decompactification limit where $X^2 \sim \lambda \to \infty$  while $X^1 \sim \lambda^{-2} \to 0$ (and $X^3 \lesssim \lambda$ can go to infinity or be kept finite). The 6d decompactification limit also extends to phase II of the K\"ahler cone as $Y^2 \sim \lambda \to \infty$ while $Y^1, Y^3 \sim \lambda^{-2} \to 0$.

Given this infinite distance structure, let us now consider the volume growth. K\"ahler cone $K_{II}$ has less infinite distance limits, so let us focus on K\"ahler subcone $K_{I}$. It has both an emergent string limit and 6d decompactification limit, which are moreover sequential: we can take $X^3 \to \infty$ first and $X^2 \to \infty$ thereafter, triggering both of these limits. This suggests that a quadratic volume growth could be possible
\begin{equation}\label{eq:volKMV}
    \vol(B_R ) \sim R^2
\end{equation}
which we indeed confirm numerically in figure \ref{fig:XKMV volume}. To be precise, we see that the volume first grows quadratically for small $R$, the growth then falls off slightly, and then increases back to quadratic growth for large $R$.

We can support this conclusion from the asymptotic behavior of the volume measure, as summarized by the exponents given in tables \ref{tab:KMV_I} and \ref{tab:KMV_II}. For the second phase, we see from table \ref{tab:KMV_II} that none of the exponents vanish---apart from $\{ Y^1, Y^2, Y^3\}$ which can be ignored, since it corresponds to the direction perpendicular to the $\mathcal{F}=1$ hypersurface---so its volume is finite. For the first phase, however, we see in table \ref{tab:KMV_I} that some exponents vanish, so we can consider the volume growth of the sector 
\begin{equation}
    X^3 \gg X^2 \gg X^1\, .
\end{equation}
This is precisely the limit that triggers both the emergent string and 6d decompactification limit, with scaling exponents $q_{\mathcal{I}} = (1,2,3)$ for the prepotential for $\mathcal{I} = \{3\}, \{2,3\}, \{1,2,3\}$. Similarly, the ranks of the intersection numbers for these index sets are
\begin{equation}
    \text{rk}( K^{\mathcal{I}}_{IJ} ) = (2,2,3)\, .
\end{equation}
For the exponents we get $p_{\mathcal{I}} = (1,2,3)$, where the first exponent is lowered by one compared to the ranks since $q_{\{3\}}=1$. Using \eqref{eq:asympmeasure}, the scaling of the volume measure reads
\begin{equation}
    \dd V \sim \left(\frac{X^3}{X^2}\right)^{-1} \left( \frac{X^2}{X^1}\right)^{-1} (X^1)^{-1}\  \dd\left(\frac{X^3}{X^2}\right)\dd \left(\frac{X^2}{X^1}\right)\dd X^1\, .
\end{equation}
The last integral over $X^1$ corresponds to the direction perpendicular to the $\mathcal{F}=1$ hypersurface, so we disregard it. This leaves us with two divergent integrals, each contributing a factor of $R$, in agreement with the volume behavior \eqref{eq:volKMV} from the numerical analysis.\footnote{With our results, let us briefly comment on the properties of geodesics across the flop wall. In the one-dimensional setting, continuity and smoothness of the geodesic across flop walls is straightforward from a global parameterization of the moduli space. However, in the higher-dimensional settings, as in the case of $\cM_{\rm KMV}$, the properties of geodesics across flop walls become less obvious, which brings slight concern to our computations of volumes in extended K\"ahler cones.
To this end, in the $(X^1,X^2,X^3)$ basis, the pullback metric along the constant-volume slice computed from the prepotentials associated to each phase of the extended K\"ahler cone satisfies 
\begin{equation}
    g_{ij}^{(I)}\big\vert_{X^3=0}=g_{ij}^{(II)}\big\vert_{X^3=0}\,,\qquad \det g\neq 0\,.
\end{equation}
Namely, the metric along the constant-volume slice in the extended K\"ahler cone is continuous and non-degenerate. As we additionally have $g_{ij}\dot{x}^j\vert_{-}^+=0$ from extremizing the action $S=\frac12\int  g_{ij}\dot{x}^i\dot{x}^j\dd\lambda$ for geodesic trajectories and combining the above properties of the metric across the flop wall, we obtain
\begin{equation}
    x^j_-=x^j_+\,,\qquad \dot{x}^j_-=\dot{x}^j_+\,.
\end{equation}
Hence, all geodesics in $\cM_{\rm KMV}$ are continuous and regular across the flop wall.
This provides an explicit higher-dimensional example for the observations and arguments made in~\cite{Brodie:2021nit}.}

\subsubsection{Examples with \texorpdfstring{$h^{1,1}=4$}{h11=4}}\label{ssec:examplesh11=4}
Having studied various two-dimensional moduli spaces, we next turn to three-dimensional moduli spaces arising from Calabi--Yau threefolds with $h^{1,1}=4$. Specifically, we consider two favorable CICY threefolds here: the CICY 4756 which has a finite volume moduli space (in a single K\"ahler cone), and the CICY 7857 whose moduli space has a linear growth rate (also in a single phase). While our discussion here restricts attention to just these two examples, we have not found any CICY threefold with a quadratic volume growth. 

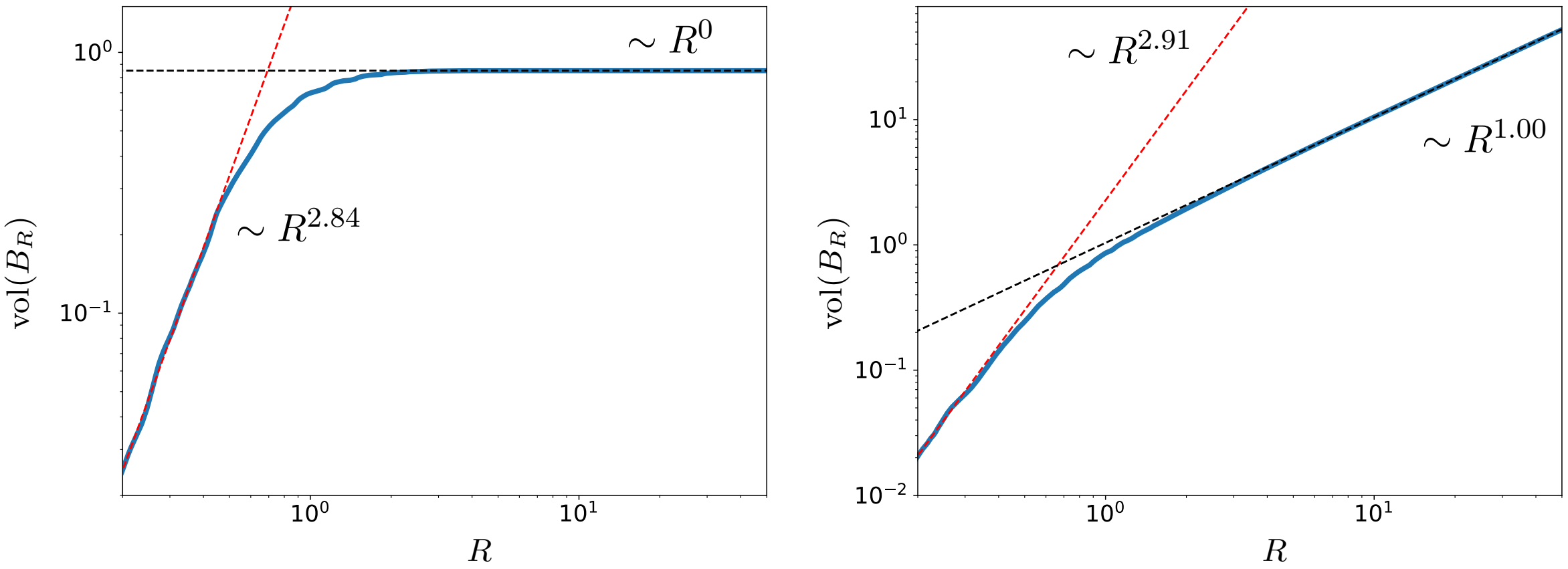
\begin{figure}
    \centering
    \begin{subfigure}{.48\textwidth}
        \centering
        \includegraphics[width=\linewidth]{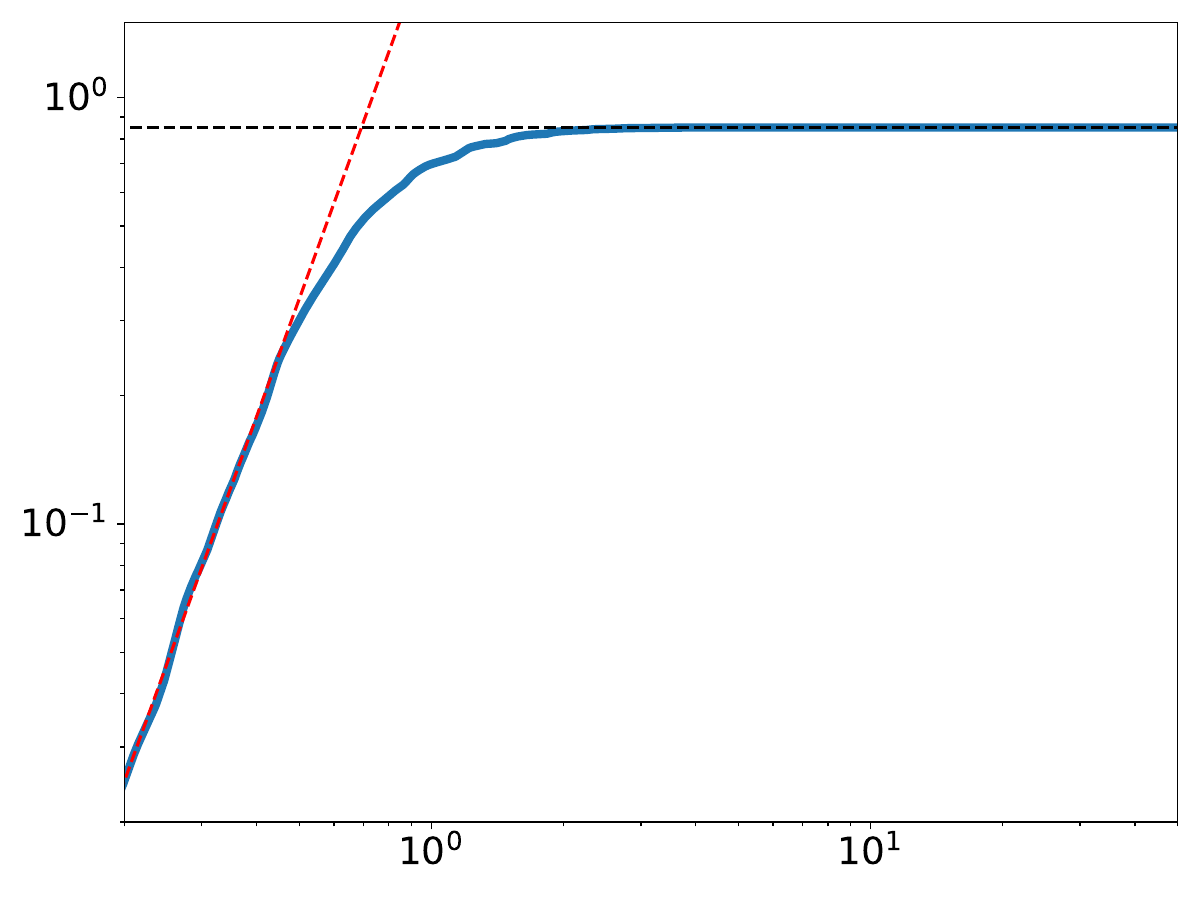}
        \begin{picture}(0,0)\vspace*{-1.2cm}
            \put(15,10){\footnotesize $R$}
            \put(-115,75){\rotatebox{90}{\footnotesize $\mathrm{vol}(B_R)$}}
            \put(60,153){$\sim R^{0}$}
            \put(-50,100){$\sim R^{2.84}$}
        \end{picture}\vspace*{-0.25cm}
        \caption{CICY 4756}
        \label{fig:X4756}
    \end{subfigure}
    \hfill
    \begin{subfigure}{.48\textwidth}
        \centering
        \includegraphics[width=\linewidth]{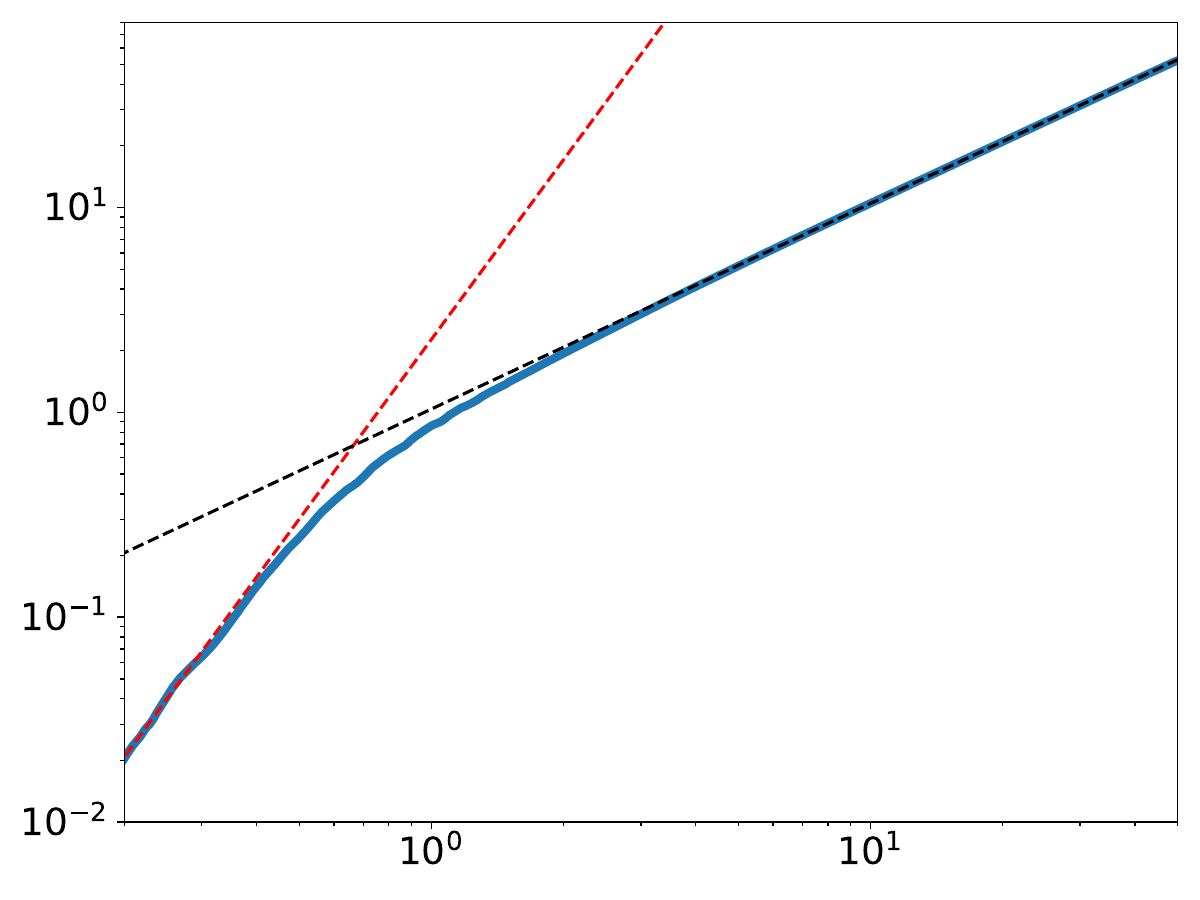}
        \begin{picture}(0,0)\vspace*{-1.2cm}
            \put(15,10){\footnotesize $R$}
            \put(-110,75){\rotatebox{90}{\footnotesize $\mathrm{vol}(B_R)$}}
            \put(-40,150){$\sim R^{2.91}$}
            \put(60,125){$\sim R^{1.00}$}
        \end{picture}\vspace*{-0.25cm}
        \caption{CICY 7857}
        \label{fig:X7857}
    \end{subfigure}\vspace*{0.25cm}
    \caption{The two distinct behaviors of volume growth of the simplicial K\"ahler cone of CICYs restricted to the constant volume slice at $h^{1,1}=4$.}
    \label{fig:h11=4}
\end{figure}

\subsubsection*{CICY 4756 --- finite-volume}
As the first Calabi--Yau threefold with $h^{1,1}=4$, we consider an example with a moduli space (restricted to the domain of a single-phase K\"ahler cone) of finite volume. While many finite-volume examples arise due to a lack of infinite distance limits, this particular model actually has several such limits, as we will see shortly. It is precisely this feature that motivates our choice of example. First, let us give the complete intersection that defines this Calabi--Yau threefold
\[
X_{4756}
=
\left[
{\setlength{\arraycolsep}{5pt}
\begin{array}{c|cccccc}
\mathbb{P}^2 & 2 & 1 & 0 & 0 & 0 & 0\\
\mathbb{P}^2 & 1 & 0 & 1 & 1 & 0 & 0\\
\mathbb{P}^2 & 0 & 1 & 0 & 0 & 1 & 1\\
\mathbb{P}^3 & 0 & 0 & 1 & 1 & 1 & 1
\end{array}
}
\right].
\]
The cubic prepotential obtained from M-theory on this CICY is given by
\begin{equation}
\begin{aligned}\label{eq:F4const}
\mathcal{F} ={}& (X^1)^2 X^2 + 2 X^1 (X^2)^2 + (X^1)^2 X^3 + 6 X^1 X^2 X^3 + 2 (X^2)^2 X^3 + X^1 (X^3)^2 \\
&+ 2 X^2 (X^3)^2 + 2 (X^1)^2 X^4 + 9 X^1 X^2 X^4 + (X^2)^2 X^4 + 6 X^1 X^3 X^4 + 8 X^2 X^3 X^4 \\
&+ (X^3)^2 X^4 + 3 X^1 (X^4)^2 + 2 X^2 (X^4)^2 + 2 X^3 (X^4)^2 + \tfrac13 (X^4)^3
\end{aligned}
\end{equation}
\begin{comment}    \mathcal{F}=(X^1)^2 X^2 + 2 X^1 (X^2)^2 + (X^1)^2 X^3 + 6 X^1 X^2 X^3 + 2 (X^2)^2 X^3\\
    + X^1 (X^3)^2 + 2 X^2 (X^3)^2 + 2 (X^1)^2 X^4 + 9 X^1 X^2 X^4 + (X^2)^2 X^4 \\
    + 6 X^1 X^3 X^4 + 8 X^2 X^3 X^4 + (X^3)^2 X^4 + 3 X^1 (X^4)^2 + 2 X^2 (X^4)^2\\
    + 2 X^3 (X^4)^2 + \frac13(X^4)^3\,.
\end{comment}
The K\"ahler cone of this geometry is simplicial, and is simply the positive orthant in $\mathbb{R}^4$, given by $X^1, \ldots, X^4 \geq 0$ (this can be verified by computing GV invariants and using the same argument from \ref{sec:h113}). Again using the methods from \cite{Gendler:2022ztv}, we can verify that all four of the walls of the K\"ahler cone are flop walls. Three of these flops are to genuinely distinct Calabi-Yau threefolds (sending $X^{2,3,4} \rightarrow 0$) while the remaining flop wall ($X^1 \rightarrow 0$) leads to an isomorphic geometry. From the structure of this prepotential we see that the moduli space along the $\mathcal{F}=1$ hypersurface has several infinite distance limits: the moduli $X^1,X^2,X^3$ each appear only quadratically, and thus can be sent to infinity by sending other moduli to zero. Because they appear quadratically, these limits correspond to sending the base volume of an elliptic fibration to infinity, resulting in a decompactification to 6d supergravity. 

Let us now turn to the volume growth of this example. Our numerical volume estimation has been depicted in figure \ref{fig:X4756}, where we see that for large radius $R$ it asymptotes to a constant value, so 
\begin{equation}
   \lim_{R \to \infty } \vol B_R < \infty\, .
\end{equation}
Since this is somewhat surprising due to the presence of infinite distance limits, let us investigate the asymptotic behavior of the volume measure. We have collected the exponents appearing in the volume measure in table \ref{tab:4756}, from which we will see that the volume should remain finite. For concreteness, we focus on the asymptotic regime 
\[X^1 \gg X^2 \gg X^3 \gg X^4 \, .\]
The limit $X^1 \to \infty$ corresponds to one of the infinite distance limits, so if the volume would have diverged, this region might have been sensitive to it. The ranks of intersection numbers associated with this regime may be collected as
\begin{equation}
    p_{\mathcal{I}} = \text{rk}(K^{\mathcal{I}}_{IJ}) = \{4, 4, 4, 4\}\, ,
\end{equation}
for all sets $\{1\}, \{1,2\}, \{1,2,3\}, \{1,2,3,4\}$. Similarly, the growth rates of the cubic prepotential take the values
\begin{equation}
    q_{\mathcal{I}} = \{2,3,3,3\}\, .
\end{equation}
The corresponding volume measure then reads
\begin{equation}
    \dd V  \sim \left( \frac{X^1}{X^2}\right)^{-2}\left( \frac{X^2}{X^3}\right)^{-3}\left( \frac{X^3}{X^4}\right)^{-2}  (X^4)^{-1}\ \dd\Big(\frac{X_1}{X_2}\Big) \dd\Big(\frac{X_2}{X_3}\Big)\dd\Big(\frac{X_3}{X_4}\Big)\dd X^4
\end{equation}
So, apart from the integral over $X^4$---corresponding to the overall Calabi--Yau volume $\mathcal{F}$, which we keep fixed---all other integrals are finite due to the negative exponents. This finiteness fits with our general analysis of 6d decompactification limits, i.e.~with exponents $q_{\mathcal{I}} = 2$, in subsection \ref{ssec:5dvolumes}: only when all but one moduli come from the base of the elliptic fibration, so $|\mathcal{I}| = h^{1,1}-1$, then this limit contributes a factor of $R$ to the volume growth. Since in table \ref{tab:4756} only one-modulus limits, i.e.~$|\mathcal{I}|=1$, have $q_{\mathcal{I}}=2$, these do not contribute any diverging factors to the volume growth. All other limits have $q_{\mathcal{I}}=3$, and so do not correspond to infinite distance limits on the $\mathcal{F}=1$ hypersurface.

\begin{table}
\begin{minipage}{0.45\textwidth}
\begin{tabular}{lcccc}
$\mathcal{I}$ & Type & $p_{\mathcal{I}}$ & $q_{\mathcal{I}}$ & $\tfrac{p_{\mathcal{I}}-4 q_{\mathcal{I}}}{2}+|\mathcal{I}|$\\ \hline
\{1\} & $\mathrm{III}_2$ & 4 & 2 & $-1$\\
\{2\} & $\mathrm{III}_2$ & 4 & 2 & $-1$\\
\{3\} & $\mathrm{III}_2$ & 4 & 2 & $-1$\\
\{4\} & $\mathrm{IV}_4$ & 4 & 3 & $-3$\\
\{1, 2\} & $\mathrm{IV}_4$ & 4 & 3 & $-2$\\
\{1, 3\} & $\mathrm{IV}_4$ & 4 & 3 & $-2$\\
\{1, 4\} & $\mathrm{IV}_4$ & 4 & 3 & $-2$\\  
\vdots & \vdots & \vdots
\end{tabular}
\end{minipage}
\begin{minipage}{0.55\textwidth}
\begin{tabular}{lcccc}
$\mathcal{I}$ & Type & $p_{\mathcal{I}}$ & $q_{\mathcal{I}}$ & $\tfrac{p_{\mathcal{I}}-4 q_{\mathcal{I}}}{2}+|\mathcal{I}|$\\ \hline
\{2, 3\} & $\mathrm{IV}_4$ & 4 & 3 & $-2$\\
\{2, 4\} & $\mathrm{IV}_4$ & 4 & 3 & $-2$\\
\{3, 4\} & $\mathrm{IV}_4$ & 4 & 3 & $-2$\\
\{1, 2, 3\} & $\mathrm{IV}_4$ & 4 & 3 & $-1$\\
\{1, 2, 4\} & $\mathrm{IV}_4$ & 4 & 3 & $-1$\\
\{1, 3, 4\} & $\mathrm{IV}_4$ & 4 & 3 & $-1$\\
\{2, 3, 4\} & $\mathrm{IV}_4$ & 4 & 3 & $-1$\\
\{1, 2, 3, 4\} & $\mathrm{IV}_4$ & 4 & 3 & 0
\end{tabular}
\end{minipage}
\caption{Exponents in the infinite distance behavior of the volume measure of CICY 4756 with prepotential \eqref{eq:F4const}. The table lists the sets $\mathcal{I}$ of moduli taken to the limit, the rank of the corresponding matrix $C^{\mathcal{I}}_{IJ}$, and the scaling of the prepotential. }\label{tab:4756}
\end{table}

\subsubsection*{CICY 7857 --- linear volume growth}
Having discussed a three-dimensional moduli space of finite volume, let us next turn to an example whose volume does diverge. More precisely, it grows linearly in the radius $R$, which is the fastest growth rate we have encountered among all CICYs with $h^{1,1}=4$. For the example at hand this linear behavior is in fact somewhat surprising: the  geometry admits many elliptic and K3 fibrations, so its infinite distance limits comprise both decompactifications to 6d or emergent string limits. With these two distinct types of infinite distance limits available, the emergent string conjecture would naively have permitted a quadratic growth rate. However, in line with our argument around \eqref{eq:enhance} using asymptotic Hodge theory, the volume can at most be linear since $h^{1,1}>3$. Before getting to the bottom of this, let us examine this geometry more closely. The Calabi--Yau threefold we consider is CICY 7857, with configuration matrix
\begin{equation}
X_{7857} = \left[{\setlength{\arraycolsep}{5pt}
\begin{array}{c|cccc}
    \mathbb{P}^1 & 1 & 1 & 0 \\
    \mathbb{P}^1 & 1 & 0 & 1 \\
    \mathbb{P}^2 & 1 & 1 & 1 \\
    \mathbb{P}^2 & 3 & 0 & 0 
    \end{array}}\right]\, .
\end{equation}
Its prepotential takes on the following form
\begin{equation}\label{eq:F4linear}
    \cF=3X^1X^2X^4+3X^1X^3X^4+3X^2X^3X^4+\frac32(X^3)^2X^4+X^1(X^4)^2+X^2(X^4)^2+\frac32 X^3(X^4)^2\,.
\end{equation}
By computing GV invariants, we find that this CICY's K\"ahler cone is simply the positive orthant in $\mathbb{R}^4$, given by $X^1, X^2,X^3, X^4 \geq 0$, and in particular it is simplicial. Three walls of the K\"ahler cone ($X^{1,2,3} \rightarrow 0$) are flop walls, leading to distinct geometries, while the wall $X^4 \rightarrow 0$ lies at infinite distance. This moduli space has several infinite distance limits of both types. Sending $X^1$ or $X^2$ individually to infinity yields an emergent string limit, since each of these moduli appears only linearly in the prepotential \eqref{eq:F4linear}. Sending $X^3 $ or $X^4$ to infinity, or any pair $\{X^I, X^J\} $ without $X^4$, or the triple $\{X^1,X^2,X^3\}$, instead yields a decompactification limit to 6d supergravity; one readily verifies that each of these sets of moduli appears quadratically in \eqref{eq:F4linear}.

\begin{table}
\begin{minipage}{0.45\textwidth}
\begin{tabular}{lcccc}
$\mathcal{I}$ & Type & $p_\mathcal{I}$ & $q_\mathcal{I}$ & $\tfrac{p_{\mathcal{I}}-4 q_{\mathcal{I}}}{2}+|\mathcal{I}|$\\ \hline
\{1\} & $\mathrm{II}_2$ & 1 & 1 & $-\tfrac{1}{2}$\\
\{2\} & $\mathrm{II}_2$ & 1 & 1 & $-\tfrac{1}{2}$\\
\{3\} & $\mathrm{III}_0 $ & 2 & 2 & $-2$\\
\{4\} & $\mathrm{III}_2$ & 4 & 2 & $-1$\\
\{1, 2\} & $\mathrm{III}_0$ & 2 & 2 & $-1$\\
\{1, 3\} & $\mathrm{III}_0$ & 2 & 2 & $-1$\\
\{1, 4\} & $\mathrm{IV}_4$ & 4 & 3 & $-2$\\
\vdots & \vdots & \vdots
\end{tabular}
\end{minipage}
\begin{minipage}{0.55\textwidth}
\begin{tabular}{lcccc}
$\mathcal{I}$ & Type & $p_\mathcal{I}$ & $q_\mathcal{I}$ & $\tfrac{p_{\mathcal{I}}-4 q_{\mathcal{I}}}{2}+|\mathcal{I}|$ \\ \hline
\{2, 3\} & $\mathrm{III}_0$ & 2 & 2 & $-1$\\
\{2, 4\} & $\mathrm{IV}_4$ & 4 & 3 & $-2$\\
\{3, 4\} & $\mathrm{IV}_4$ & 4 & 3 & $-2$\\
\{1, 2, 3\} & $\mathrm{III}_0$ & 2 & 2 & 0\\
\{1, 2, 4\} & $\mathrm{IV}_4$ & 4 & 3 & $-1$\\
\{1, 3, 4\} & $\mathrm{IV}_4$ & 4 & 3 & $-1$\\
\{2, 3, 4\} & $\mathrm{IV}_4$ & 4 & 3 & $-1$\\
\{1, 2, 3, 4\} & $\mathrm{IV}_4$ & 4 & 3 & 0
\end{tabular}
\end{minipage}
\caption{Exponents in the infinite distance behavior of the volume measure of CICY 7857 with prepotential \eqref{eq:F4linear}. The table lists the sets $\mathcal{I}$ of moduli taken to the limit, the rank of the corresponding matrix $C^{\mathcal{I}}_{IJ}$, and the scaling of the prepotential. \label{tab:7857}}
\end{table}

Let us now turn to the volume of this chamber in moduli space. The results of our numerical volume estimation is displayed in figure \ref{fig:X7857}. At small radius $R$ the volume grows cubically, as one expects for a three-dimensional moduli space. At large $R$, however, the growth rate drops to linear
\begin{equation}
    \vol B_R \sim R\, .
\end{equation}
This behavior is somewhat surprising in light of the prepotential \eqref{eq:F4linear}, which admits several sequential emergent string and decompactification limits. To see why these limits do not produce a quadratic scaling, let us consider one such regime
\begin{equation}
    X^1 \gg X^2 \gg X^3 \gg X^4\, ,
\end{equation}
For $X^1 \to \infty$ the prepotential scales linearly, while for $X^1, X^2  \to \infty$ and $X^1,X^2, X^3 \to \infty$ it scales quadratically, corresponding to an emergent string and two decompactification limits respectively. As in the finite-volume example discussed previously, the lower-than-expected rate can be traced back to the exponents appearing in the volume measure. For completeness, these are collected in table \ref{tab:7857}. In the regime under consideration the measure behaves as
\begin{equation}
    \dd V \sim \left( \frac{X^1}{X^2}\right)^{-\tfrac{3}{2}}\left( \frac{X^2}{X^3}\right)^{-2}\left( \frac{X^3}{X^4}\right)^{-1} (X^4)^{-1}\  \dd \Big(\frac{X^1}{X^2}\Big) \dd\Big(\frac{X^2}{X^3}\Big) \dd \Big(\frac{X^3}{X^4}\Big) \dd X^4\, .
\end{equation}
Since we are mainly interested in the $\mathcal{F}=1$ hypersurface, we can ignore the integral over $t^4 = X^4$. The linear volume growth then originates entirely from the $t^3 = X^3/X^4$, the limit taking the base volume of the elliptic fibration to infinity. Indeed, an elliptic fibration can contribute a factor of $R$ to the volume growth only if its base has $h^{1,1}(B_2) = 3 = h^{1,1}(X_{7857})-1$. On the other hand, the integral over $t^1=X^1/X^2$, associated to the K3 fibration, instead carries a negative exponent and therefore contributes no growth. Inspecting the exponent more closely, we find $p_{\{1\}}+1 = \text{rank}(C_{1IJ})=2$, one less than its maximal possible value; in other words, the K3 surface has Picard rank $\rho(K3)=2$ rather than the maximal $h^{1,1}(X_{7857})-1=3$. An analogous pattern holds in every other asymptotic regime, since only the triple $\{X^1,X^2,X^3\}$ has a vanishing exponent in table \ref{tab:7857}. Thus, we conclude that the volume growth should indeed be linear in $R$.

\section{Conclusions}

We have investigated growths of volumes in tensor and vector multiplet moduli spaces of F- and M-theory compactifications. Through general asymptotic arguments and by studying explicit examples, we have found that the volume growth rate is significantly slower than any naive estimates. Specifically, the growth rate is bounded by
\begin{align}
\label{eq:univ bound}
    \text{vol}(B_{R}) \lesssim R^2\,.
\end{align}
In fact, many geometries we analyzed had linear growth rates in the radius, or were even finite (i.e. the volume was constant as a function of the ball's radius). We were able to establish this fact via two complementary avenues: in the first method, we used general facts and features of Calabi-Yau moduli spaces in asymptotic limits to show that the growth rate is bounded. In fact, using these methods we were able to show that for Calabi-Yau threefolds with $h^{1,1} \geq 4$ the volume grows at most linearly with the radius, while for $h^{1,1}\geq 21$ they \textit{always} exhibit finite volumes. The second method was numerical: we corroborated general arguments by computing volumes of geodesic balls with varying radii in a set of explicit examples. These studies confirmed the analytic asymptotics: all explicit examples studied numerically had volumes that scaled at most quadratically as a function of the radius.

This investigation inspires several pressing questions for future work. First off, we leave open the question of what scenarios, if any, can violate the bounds that we have found. For example, it would be interesting to understand whether moduli space volume growth behaves differently in geometric compactifications that are not Calabi-Yau, or even in supergravity solutions that are not geometric at all, cf.~\cite{Baykara:2023plc, Gkountoumis:2024dwc} for recent examples. Secondly, a worthwhile investigation would be to understand how the inclusion of scalar potentials changes the growth rates seen in this work. This task first involves determining a suitable definition of this rate in the presence of non-trivial sources of stress-energy. 

Finally, one would like to know how the slow volume growth rates exhibited here impact the question of statistical measure on the moduli space. We have seen that volume growth rates are largely independent of the dimension of the moduli space. This may put compactifications with vastly different numbers of scalar fields on more equal footing with respect to the measure. Of course, the moduli space does not comprise the entirety of the parameter space that determines the landscape of vacua. In particular, one needs the discrete data specifying the fluxes. In principle, the size of the vacuum landscape may grow exponentially $\mathcal{O}(N^{h^{p,q}})$ with the number of independent fluxes \cite{Bousso:2000xa,Denef:2004ze}. The universal bounds obtained in the present work have a potential interplay with these counting estimates. For related suggestions on the distribution of the landscape, cf.~\cite{Grimm:2023lrf, Grimm:2024fip, Baykara:2025nnc}.

\subsubsection*{Acknowledgments}
It is a pleasure to thank Thomas Grimm, Cumrun Vafa, and Stefan Vandoren for useful discussions. NG is supported by the Sivian Fund at the Institute for Advanced Study and gratefully acknowledges support from DOE grant DE-SC0009988.  The work of DW is supported in part by a grant from the Simons Foundation (602883, CV) and the DellaPietra Foundation. DW thanks the organizers of the programme ``The Unreasonable Effectiveness of Toric Geometry: Bridging Mathematics, Computation, and String Theory'' at the Erwin Schr\"odinger Institute and the 2026 Summer Workshop at the Simons Center for Geometry and Physics for kind hospitality. The authors acknowledge use of Claude Opus 5.5 and ChatGPT Astra 6.0 and 6.2 for supplying some arguments and feedback on the draft. The authors take full responsibility for the results.
\appendix

\section{Constraints on intersection numbers from positive kinetic terms}
\label{sec:constraints}
In this appendix we derive some results on structures of the intersection numbers coming from positive-definiteness of the moduli space metric. We assume that we are working in a two-form basis that spans (part of) the K\"ahler cone. In particular, the K\"ahler moduli then lie in the positive orthant, and the intersection numbers are non-negative. We consider both K\"ahler surfaces and Calabi--Yau threefolds, i.e.~the tensor multiplet sector of 6d supergravities arising from F-theory and the vector multiplet sector of 5d supergravities from M-theory.

\subsection{Required mixing in intersection numbers}\label{app:mixing}
Our first result concerns how moduli should couple to one another through the intersection numbers. We show that positive-definiteness of the moduli space metric forbids the prepotential to split into decoupled sectors. 

Explicitly, say that we split the moduli as $t^I=(t^a,t^i)$. Then there must always be some mixed term between the $t^a$ and the $t^i$. At the level of the intersection numbers this means that we cannot have that all $C_{abi}=C_{aij}=0$ for threefolds and all $C_{ai}=0$ for surfaces. We show this by contradiction. For the prepotential where the moduli would split we write
\begin{equation}
    \mathcal{F}(t^I) = P(t^a)+Q(t^i)\, ,
\end{equation}
with $P,Q$ two quadratic or cubic polynomials. The metric corresponding to this prepotential reads
\begin{equation}
    -\partial_I \partial_J \log \mathcal{F}\big|_{\mathcal{F}=1} = \begin{pmatrix}
        \partial_a P \partial_b P - \partial_a \partial_b P & \partial_a P \partial_j Q \\
        \partial_i Q \partial_b P & \partial_i Q \partial_j Q-\partial_i\partial_j Q
    \end{pmatrix}\, .
\end{equation}
where for simplicity we restricted the moduli to the constant prepotential slice $\mathcal{F}(t^a,t^i)=1$. In order to see that the metric has at least one negative eigenvalue, we contract with the vector $v^I = (t^a, -t^i)$, which yields
\begin{equation}
    - v^I v^J \partial_I \partial_J \log \mathcal{F} \big|_{\mathcal{F}=1}= m^2 (P-Q)^2 - m(m-1) \big|_{P+Q=1}\, .
\end{equation}
where the degree $m=2,3$ of the polynomials for surfaces and threefolds respectively. By rescaling $t^a$ and $t^i$ independently,\footnote{These rescalings are guaranteed to stay within the K\"ahler cone, because $t^a$ and $t^i$ are written in its generating basis here.} for instance such that $P=Q=\frac{1}{2}$, we can always find a point in the moduli space where this vector $v^I$ has a negative norm $-m(m-1)<0$, and hence the kinetic terms would not be positive definite. Thus, there must be an additional mixed term in the prepotential, i.e.~some non-vanishing intersection numbers $C_{abi}\neq0$ or $C_{aij}\neq 0$ for threefolds, or $C_{ai}\neq 0$ for surfaces.

\subsection{Uniqueness of emergent string limits}\label{app:uniqueness}
Our second result shows that emergent string limits can only arise as one-parameter limits from the intersection numbers and positive kinetic terms. This result has been observed previously from geometric considerations in \cite{Lee:2019wij}. Concretely, say that there are two emergent string limits $t^1 \to \infty$ and $t^2 \to \infty$, which means that all $C_{11I}=C_{22I}=0$ for threefolds, and $C_{11}=C_{22}=0$ for surfaces. We will show that a positive-definite metric implies that $C_{12I}\neq 0$ and $C_{12} \neq 0$, so that joint limits $t^1, t^2 \to \infty$ are not of emergent string type.

Let us consider explicitly the metric
\begin{equation}
    g_{IJ} = - \partial_I \partial_{J} \log \mathcal{F}  \big|_{\mathcal{F}=1} = \partial_I \mathcal{F} \partial_J \mathcal{F} - \partial_I \partial_J \mathcal{F}\big|_{\mathcal{F}=1}\, .
\end{equation}
It is a standard fact that the metric can only be positive definite if the determinants of all its upper-left subblocks are positive. Let us now assume erroneously that $C_{12I} = 0$ for all $I$ (for threefolds) or $C_{12} = 0$ (for K\"ahler bases). Considering the subblock $g_{ij}$ with $i,j=1,2$, we straightforwardly see from $\partial_i \partial_j \mathcal{F} = 0$ that
\begin{equation}
    \det g_{ij} = 0\, ,
\end{equation}
since the remaining piece $\partial_i \mathcal{F} \partial_j \mathcal{F}$ has rank one instead of two. Thus we conclude that the components $C_{12I}$ (for threefolds) $C_{12}$ (for K\"ahler bases) cannot (all) vanish, and hence the emergent string limits must be unique. For 5d M-theory the limit $t^1 , t^2 \to \infty$ can become a decompactification limit to six dimensions, while for 6d F-theory it is obstructed by the requirement that $\mathcal{F}=1$ and $\mathcal{F}$ contains the non-vanishing term $C_{12}t^1 t^2$.

\subsection{Rank bound for Type \texorpdfstring{$\mathrm{III}_c$}{IIIc} limits}\label{app:III}
In this appendix we consider a Type $\mathrm{III}_c$ limit for moduli with $\mathcal{I}=(1,\ldots, r)$. We argue for an upper bound on the rank of the matrix $C^{\cI}_{IJ}$ defined in \eqref{eq:KIJ}. Using the properties \eqref{eq:types} of the intersection numbers, we can write this matrix as
\begin{equation}
    C_{IJ}^{\mathcal{I}} = \begin{pmatrix}
        0 & B_{i\lambda}
         \\
        B_{j\kappa} &  D_{\kappa  \lambda }
    \end{pmatrix}\, , \qquad B_{iK} = c^k C_{k i \kappa}\, , \quad D_{\kappa \lambda} = c^k C_{k \kappa \lambda}\, , 
\end{equation}
where $c^k >0$, and we split the indices as $I = (i,\kappa)$ and $J = (i, \lambda )$ with $\kappa, \lambda >r$. We will now bound the rank of $C_{IJ}^{\cI}$ by bounding the ranks of $B$ and $D$. The bound we need on the matrix $D_{\kappa\lambda}$ is obtained straightforwardly: it has at most rank $n-r$, as follows directly from its number of components. 

On the other hand, for $B$ we will show that its rank is bounded as $\text{rk}(B) \leq 1$. To do this, let us show this by contradiction: assume that it has rank two, so there are two vectors $w_a = (0, w_a^\kappa)$ (with $a=1,2$) such that $B w_1 = B_{i\kappa } w_1^\kappa $ and $B w_2 = B_{i\kappa} w_2^\kappa $ are linearly independent. Let us consider the subspace $V = \langle w_1, w_2, B w_1, Bw_2\rangle$ these four vectors generate together. Writing $Bw_1, Bw_2$ as basis vectors $u_1 = (u_1^i, 0)$ and $u_2=(u_2^i,0)$, we may perform a basis change such that
\begin{equation}
    u_a^T B w_b = u_a^i B_{i \kappa} w_{b}^\kappa = \delta_{ab}\, . 
\end{equation}
Writing $(u_1,u_2,w_1,w_2)$ as basis for this subspace $V$, the pairing reduces to
\begin{equation}
    C_{IJ}^\cI \big|_{V} = \begin{pmatrix}
        0 & \mathbb{I}_2 \\
        \mathbb{I}_2 & d 
    \end{pmatrix}\, , \qquad d_{ab} = w_a^T D w_b = w_a^\kappa D_{\kappa \lambda} w_b^\lambda\, ,
\end{equation}
where $\mathbb{I}_2$ denotes a $2\times 2$ identity matrix subblock. We may furthermore shift the two vectors $w_a$ as
\begin{equation}
    w_a \to w_a' = w_a - \tfrac{1}{2} d_{a1} u_1 -\tfrac{1}{2} d_{a2} u_2\, .
\end{equation}
In the basis $(u_1,u_2,w_1',w_2')$ it takes the block form
\begin{equation}
    C_{IJ}^\cI \big|_{V} = \begin{pmatrix}
        0 & \mathbb{I}_2 \\
        \mathbb{I}_2 & 0 
    \end{pmatrix}\, .
\end{equation}
To see the contradiction, we now look at the signs of the eigenvalues. The matrix $C_{IJ}^\cI$ restricted to the subspace $V$ has two positive and two negative eigenvalues. On the other hand, from positive-definiteness of the metric $G_{IJ}$ it follows that $\cF_{IJ}$ has one positive and $n-1$ negative eigenvalues anywhere inside the K\"ahler cone. On the boundary it coincides with $\cF_{IJ}(X^I = (c^i, 0) ) = C_{IJ}^{\cI}$. As we go towards this boundary the eigenvalues vary continuously, so eigenvalues can vanish but cannot change sign. This leads to a contradiction, because $C_{IJ}^{\cI}$ restricted to $V$ has two positive eigenvalues, while $C_{IJ}^{\cI}$ should have at most one positive eigenvalue. 

Thus we know that $B$ has at most rank equal to one. Combined with the fact that $D$ has at most rank $n-r$, we find that $C_{IJ}^{\cI}$ has its rank bounded by
\begin{equation}
    \text{rank}(C_{IJ}^{\cI}) \leq n-r +1\, .
\end{equation}
In subsection \ref{ssec:5dvolumes} we also discuss briefly how this bound fits with the geometrical structure given by elliptic fibration, where $n=h^{1,1}(Y_3)$ and $r \leq h^{1,1}(B_2)$.

\section{Coordinate ranges from gradient estimates}\label{app:gradients}
In this section we review some elements of Riemannian geometry concerning gradient estimates, adapted from \cite{petersen2016riemannian}; specifically sections 3.2.2 and 5.3.2. We then apply these results to coordinate functions that set the integration limits of the moduli space volume. Concretely, whenever certain gradient bounds are satisfied, we obtain bounds on the coordinates $X^I$ that are exponential in geodesic radius $R$.

\subsection{Gradient bounds and Lipschitz continuity}\label{app:lipschitz}
Let us begin by stating these gradient bounds. We work in some region of moduli space, $U \subseteq \mathcal{M}$, for instance an asymptotic regime of the form \eqref{eq:asympregime}. For a function $r(X^I)$ we then assume that
\begin{equation}\label{eq:gradbound}
    \|\nabla r\|^2 = G^{IJ}\  \partial_I r\,  \partial_J r \leq a^2\, , \qquad \text{throughout $U$}\, ,
\end{equation}
for some positive constant $a \in \mathbb{R}$. Later we will make explicit choices such as $r(X) = \log(D^I \partial_I \log \mathcal{F}(X))$ for some coefficients $D^I$, but for now the function is kept arbitrary.

Next, consider two points $p,q \in U$ and let their distance along a geodesic curve $\gamma$ be
\begin{equation}
    d(p,q) = \int_{0}^1 \sqrt{G_{IJ} \dot X^I \dot X^J} \dd t\, ,
\end{equation}
where $X^I(t)$ parametrizes $\gamma$ such that $X^I(1) = p^I$ and $X^I(0) = q^I$. The variation of $r$ along this geodesic is then estimated by
\begin{equation}\label{eq:gradinequality}
\begin{aligned}
    |r(p) - r(q)| &= \int_0^1 \dd t \ \left| \frac{\dd}{\dd t} \, r(X^I(t))\right| = \int_0^1 \dd t \ \left| \partial_I r \, \dot X^I \right| = \int_0^1 \dd t \ \left| g_{IJ} \; \partial^J r \, \dot X^I \right|\\
    &\leq \int_0^1  \sqrt{g^{IJ} \partial_I r \partial_J r} \sqrt{g_{IJ} \dot X^I \dot X^J}\leq a\int_0^1  \sqrt{g_{IJ} \dot X^I \dot X^J} = a\, d(p, q)\, .
\end{aligned}
\end{equation}
In the first inequality we applied the Cauchy--Schwarz inequality on the integrand: it reads $|\langle v, w \rangle|^2 \leq \langle v , v \rangle \langle w, w\rangle $, where we define $\langle v, w \rangle = g_{IJ} v^I w^J$ and choose $v^I = g^{IJ} \partial_J r $ and $w^I =X^I $. In the second inequality we used the gradient bound \eqref{eq:gradbound}. A function satisfying an inequality of the form \eqref{eq:gradinequality} is said to be \textit{Lipschitz continuous}.

\subsection{Bounds on coordinate ranges}
Let us now apply \eqref{eq:gradinequality} to the coordinate ranges that enter the volume estimates. We write $m$ for the degree of $\mathcal{F}$, so that $m=2$ for the K\"ahler base in 6d and $m=3$ for the Calabi--Yau threefold in 5d. In this subsection we focus on the case of a simplicial K\"ahler (sub)cone, while the following subsection addresses the extended K\"ahler cone. We fix a reference point $q$ in the interior of the K\"ahler cone and consider points $p$ at geodesic distance $d(p,q) \leq R$. We first derive an upper bound on each coordinate $X^I(p)$. We then determine which lower bounds are needed to regulate the volume integrals near the boundary of the cone. 

Write $[J] = X^I [J_I]$ for the K\"ahler class, where the $J_I$ are the nef generators of a simplicial (sub)cone; we will indicate divisors explicitly by square brackets whenever there may potentially be confusion. Consider a fixed real nef divisor class $[D] = D^I [J_I]$. Its coefficients will play, among others, the role of the point $p$ by setting $D_p^I = X^I(p)$. We define a function associated to this divisor as
\begin{equation}
    \mathcal{V}_D(X) = \partial_D \log \mathcal{F}(X) = \frac{\partial_D \mathcal{F}(X)}{\mathcal{F}(X)}\, , \qquad \partial_D = D^I \partial_I\, .
\end{equation}
Since $D$ represents a nef divisor, the above numerator gives its volume: $\partial_D \mathcal{F} = J^2 \cdot D$ for threefolds or $\partial_D \mathcal{F} = J \cdot D$ for K\"ahler bases.  For the purposes of constraining coordinate ranges following the approach of appendix \ref{app:lipschitz}, it is convenient to bound the logarithmic gradient norm
\begin{equation}
    \| \nabla \log \mathcal{V}_D(X) \|^2 = \frac{4 G_{IJ}(X) \, D^I D^J}{\mathcal{V}_D^2} = 2 - 2 \frac{\mathcal{F}\, \partial_D^2 \mathcal{F}}{(\partial_D \mathcal{F})^2} \leq 2\, .
\end{equation}
Here we used that $\partial_D^2 \mathcal{F}$ is non-negative: for $m=2$ it is the self-intersection $D^2 = C_{IJ}D^I D^J$, while for $m=3$ the intersection $D^2$ defines an effective curve with volume given by the $J \cdot D^2$. This bound holds throughout the simplicial K\"ahler subcone, i.e.~for any values $X^I \geq 0$ that lie within it. The constant $a^2 = 2$ in the upper bound of the gradient norm is the same for every choice of $[D] = D^I [J_I]$.  Applying \eqref{eq:gradinequality}, we find upper and lower bounds on $\mathcal{V}_D(p)$ exponential in $R$, given by
\begin{equation}\label{eq:Vbound}
    e^{-a R} \mathcal{V}_D(q) \leq \mathcal{V}_D(p) \leq e^{aR} \mathcal{V}_D(q)\, .
\end{equation}
To obtain an upper bound on the coordinates, choose as real nef divisor $[D_p] = \sum_I X^I(p) [J_I]$ and hold this class fixed along the path from $q$ to $p$, i.e.~do not vary the coefficients $D^I = X^I(p)$ as we move. At the endpoint $p$, homogeneity of $\mathcal{F}$ gives $\mathcal{V}_{D_p}(p) = m$. At the starting point $q$, the lower bound in \eqref{eq:Vbound} then gives
\begin{equation}
    \mathcal{V}_{D_p}(q) \leq m\,  e^{a R}\, .
\end{equation}
To see how this bounds the individual coordinates $X^I(p)$, we expand componentwise as
\begin{equation}
    \mathcal{V}_{D_p}(q) = \sum_I X^I(p) \mathcal{V}_{J_I}(q) \leq m \, e^{a R}\, .
\end{equation}
Each term in the sum is non-negative, and $\mathcal{V}_{J_I}(q)$ is strictly positive since $q$ lies in the interior of the K\"ahler cone. So it follows that
\begin{equation}\label{eq:appXAupper}
    X^I(p) \leq \frac{m}{\mathcal{V}_{J_I}(q)}e^{a R}\, .
\end{equation}
Taking the largest among the finite number of prefactors $m/\mathcal{V}_{J_I}(q)$ gives the box containing the geodesic ball used in \eqref{eq:box}.

Let us next consider the lower bounds of the coordinate ranges. We begin with the 6d analysis of section \ref{ssec:6dvolumes}, where the asymptotic measure contains the denominator $C_{0i}X^i$. If two or more coordinates appear in this denominator, the integral \eqref{eq:6dvolume} converges even when their lower endpoints are set to zero. A radius-dependent lower bound is therefore only needed when a single coordinate, say $X^1$, appears. In this case $C_{00}=0$ and, on $\mathcal{F}=1$, we have $\mathcal{V}_{J_0} = C_{01}X^1$. The lower inequality in \eqref{eq:Vbound} then gives directly
\begin{equation}\label{eq:X1app}
    X^1(p) \geq X^1(q) e^{- a R}\, .
\end{equation}
Thus the logarithmic integral $\int \dd X^1/X^1$ from this lower bound to a fixed upper endpoint contributes one factor of $R$.

We next consider the 5d analysis of section \ref{ssec:5dvolumes}. The integration variables are now the ratios $t^r = X^r/X^{r+1}$ in an ordered region $X^1 \geq \ldots \geq X^n$. To bound the $t^r$ from above, we have already established an upper bound on its numerator $X^r$ from \eqref{eq:appXAupper}. It
remains to bound the denominator $X^{r+1}$ from below. The relevant face of the cone is $X^{r+1}=\ldots = X^n = 0$, since the ordering forces all subsequent coordinates to vanish together with $X^{r+1}$. 

For a Type $\mathrm{II}$ or Type $\mathrm{III}$ limit the prepotential vanishes identically on this face, $\mathcal{F}(X^{r+1}=\ldots = X^n = 0)=0$, since every monomial contains at least one of these moduli. Introducing the divisor $[D_r] = [J_{r+1}] + \ldots + [J_n]$ for convenience in notation, a useful inequality for bounding $X^{r+1}(p)$ is given by
\begin{equation}
    1 \leq \sum_{i>r} X^i(p) \frac{\partial_i \mathcal F(p)}{\mathcal F(p)} \leq X^{r+1}(p) \mathcal{V}_{D_r}(p)\, ,
\end{equation}
In the first step we used that $\sum_{i>r} X^i(p) \partial_i \mathcal{F} \geq \mathcal{F}$, since each monomial of $\mathcal{F}$ is non-negative and contains at least one of these coordinates; in the second step we used that $X^{r+1} \geq X^{r+2}, \ldots, X^{n}$. Using the upper bound in \eqref{eq:Vbound} to obtain $\mathcal{V}_{D_r}(p) \leq e^{a R} \mathcal{V}_{D_r}(q)$, we find as lower bound on the coordinate
\begin{equation}\label{eq:appXAlower}
    X^{r+1}(p) \geq \frac{1}{\mathcal{V}_{D_r}(p)} \geq \frac{1}{\mathcal{V}_{D_r}(q)} e^{-a R}\, .
\end{equation}
In turn, combining this lower bound with the upper bound on $X^r(p)$ from \eqref{eq:appXAupper} yields
\begin{equation}
    t^r(p) = \frac{X^r(p)}{X^{r+1}(p)} \leq b e^{2aR}\, ,
\end{equation}
for some coefficient $b>0$. This estimate also holds while other coordinate ratios are varied throughout the region $X^1  \geq \ldots \geq X^n$. It justifies the exponential upper cutoff in the integral \eqref{eq:singleintegral}: whenever the measure contains $\dd t^r/t^r$, integration over the allowed domain contributes a factor of $R$. 

Finally, for a Type $\mathrm{IV}$ limit with $r<n$, the prepotential takes a finite value on the face: $\mathcal{F}(X^{r+1}=\ldots = X^n = 0) \neq 0$. Fixing the other coordinates $X^1, \ldots, X^r$, the face can be approached at finite distance. As shown in \eqref{eq:IVintegral}, the integral over $t^r$ converges even when its upper bound is sent to infinity. The remaining variable $t^n = X^n$ parametrizes the overall scale at fixed ratios. Its integral does diverge, but since by \eqref{eq:appXAupper} it is bounded from above by $b e^{aR}$, this contributes a factor of $R$. Equivalently, this divergence can be attributed to the integral over the radius $\rho = \mathcal{F}^{1/3}$ in \eqref{eq:lineelement}. When restricting to the $\mathcal{F}=1$ hypersurface, $\rho$ is fixed and only the integrals over the ratios $t^1, \ldots, t^{n-1}$ remain.

While the above bounds show that the geodesic ball is contained inside a box, $X^I(p) \leq b e^{a R}$, let us also find a similar box contained in the geodesic ball. Together, this will show that whenever the volume of the box grows as a power of $R$, the geodesic ball grows with the same power. Suppose that $X^I(p) \leq e^L X^I(q)$ for every coordinate for some $L > 0$. Define the corresponding divisor $[D] = (e^L X^I(q) - X^I(p)) [J_I]$, which is nef because it is a non-negative combination of generators $J_I$. Consider the trajectory $X^I(s) = X^I(p) + s D^I$. Its length is bounded as
\begin{equation}
    \int_0^1 \dd s\sqrt{G_{IJ} D^I D^J} \leq \frac{1}{\sqrt{2}} \int_0^1 \dd s\frac{\partial_D \mathcal{F}}{\mathcal{F}} = \frac{m}{\sqrt{2}} L\, .
\end{equation}
In the first step we used \eqref{eq:gradbound} and that both $\partial_D \mathcal{F}\geq 0$ and $\partial_D^2 \mathcal{F} \geq 0$ hold along the trajectory; in the second step we used that $\mathcal{F}( e^L J(q)) = e^{m L}$ and $\mathcal{F}(J(p)) = 1$. By the form of the line element in \eqref{eq:lineelement}, projecting this trajectory to the $\mathcal{F}=1$ hypersurface can only shorten its length. Setting $L=\frac{\sqrt{2}}{m}R$ we find that $p$ and $q$ lie at most a distance $R$ apart from each other, so we find the inclusion
\begin{equation}\label{eq:boxcontained}
    \mathcal{M}_{\rm box}(R) = \{ X^I \; | \; \; 0 \leq X^I \leq e^{\sqrt{2} R/m} X^I(q)\, , \; \mathcal{F}(X)=1 \} \subseteq B_R(q)\, .
\end{equation}
For a wall at which $\mathcal{F}(X^A=0)=0$, the box also gives a lower bound on $X^A$ through the constraint $\mathcal{F}(X)=1$. Every monomial in $\mathcal{F}$ contains $X^A$, so we may write $\mathcal{F} = X^A P_A$ (no summation intended), where $P_A$ is homogeneous of degree $m-1$ with non-negative coefficients. The upper bounds $X^I(p) \leq e^{L} X^I(q)$ then give $P_A(p) \leq e^{(m-1)L} P_A(q)$. Since $\mathcal{F}(p)=\mathcal{F}(q)=1$, it follows that
\begin{equation}
    X^A(p) \geq e^{-\sqrt{2} (m-1)R/m} X^A(q)\, .
\end{equation}
One may choose to include this bound into the definition of \eqref{eq:boxcontained} for all coordinates, or only those with finite distance walls. In either case, the volume of this box will scale with the same power of $R$ as our upper bound---since we always have the domains $t^r \in [1, e^{\sqrt{2}R/m})$ to integrate over---and so the volume of the geodesic ball must grow at this rate as well.

\subsection{Coordinate bounds across flop walls}
Let us extend the coordinate bounds to paths across the extended K\"ahler cone and, in particular, those that cross flop walls. For the sake of definiteness we focus on the case of Calabi--Yau threefolds, although K\"ahler bases should follow analogously. We take points $p,q$ in neighboring chambers $\mathcal{K}_I$ and $\mathcal{K}_{II}$ related by a flop. We let $\text{Vol}(C) = J(X) \cdot C = C_I X^I$ denote the volume of the flop curve, such that the wall lies as $C_I X^I = 0$. In these coordinates the prepotentials in the two chambers are related by
\begin{equation}
    \mathcal{F}^{II}(X) = \mathcal{F}^I(X) - \frac{N}{6} (C_I X^I)^3\, , 
\end{equation}
where $N$ corresponds to the multiplicity of the flop curve. Thus $\mathcal{F}(X)$ is $C^2$ across the flop wall, i.e.~it is twice differentiable with continuous second derivative. In particular, for a fixed divisor class $D$, we have
\begin{equation}
    \mathcal{V}_D^{II} = \frac{\partial_D \mathcal F^I - \frac{N}{2} (D \cdot C) (C_I X^I)^2}{\mathcal{F}^{I} - \frac{N}{6}(C_I X^I)^3} = \mathcal{V}_D^I + \mathcal{O}( (C_I X^I)^2)\, ,
\end{equation}
where we expanded around the flop wall for small $C_I X^I$. Since $\mathcal{F} >0$ at the flop wall, $\mathcal V_D$ and its first derivative are continuous across it. To get the bounds on the coordinate ranges, the relevant coordinate function is
\begin{equation}
    \mathcal{V}^{\rm ext}_D(X) = \partial_D \log \mathcal{F}^{\rm ext}(X) = \frac{\partial_D \mathcal{F}^{\rm ext}(X)}{\mathcal{F}^{\rm ext}(X)}\, , 
\end{equation}
where $\mathcal{F}^{\rm ext}(X)$ is the prepotential on the extended K\"ahler cone, i.e.~$\mathcal{F}^{\rm ext}|_I = \mathcal{F}^I$ and $\mathcal{F}^{\rm ext}|_{II} = \mathcal{F}^{II}$. It is important to use the $C^1$ function $\mathcal{V}^{\rm ext}_D(X)$ rather than the smooth functions $\mathcal{V}^{I, II}_D(X)$ defined from a particular phase of the K\"ahler cone; being continuously differentiable is sufficient for the bound \eqref{eq:gradinequality}, and only $\mathcal{V}^{\rm ext}_D(X)$ satisfies the right boundedness conditions on its logarithmic gradient. 

Fix now a real divisor class $D$ that is nef in one phase of the K\"ahler cone, like the divisor classes $[D_p] = X^I(p) [J_I]$ and $[D_r] = [J_{r+1}]+\ldots + [J_n]$ used in the previous subsection. This divisor lies in the movable cone, so its pairing with $J^2$---the volume $\partial _D \mathcal{F} = J^2 \cdot D$---is strictly positive for $J$ in the interior of the extended K\"ahler cone (see also footnote 41 in \cite{Alim:2021vhs}). Thus the function $\log \mathcal{V}^{\rm ext}_D$ is well-defined. We can then compute and bound the gradient norm as
\begin{equation}
    \| \nabla \log \mathcal{V}_D^{\rm ext} \|^2 = 2 - 2 \frac{\mathcal{F}^{\rm ext} \partial_D^2 \mathcal{F}^{\rm ext}}{(\partial_D \mathcal{F}^{\rm ext})^2} \leq 2\, .
\end{equation}
The upper bound follows from the fact that $\partial_D^2 \mathcal{F} = J \cdot D^2 \geq 0$: for a movable divisor $D$ its self-intersection defines an effective curve $D^2$, which must have non-negative volume $J \cdot D^2 \geq 0$. This yields the distance bounds 
\begin{equation}\label{eq:extVbound}
    e^{-a R} \mathcal{V}^{\rm ext}_D(q) \leq \mathcal{V}^{\rm ext}_D(p) \leq e^{a R} \mathcal{V}^{\rm ext}_D(q) \, ,
\end{equation}
but this time on the extended K\"ahler cone rather than a simplicial subcone. 

Using the same strategy as in the previous subsection, we obtain the coordinate bounds straightforwardly. Write $J_I$ for the K\"ahler cone generators of $\mathcal{K}_I$ in which $p$ lies, while the starting point $q$ lies in $\mathcal{K}_{II}$. We then get the upper bound
\begin{equation}
    \sum_I X^I(p) \mathcal{V}_{J_i}^{\rm ext}(q) = \mathcal{V}_{D_p}(q) \leq 3 e^{a R}\, ,
\end{equation}
where we plugged in $\mathcal{V}_{D_p}(p) = 3$. Since $X^I(p) \geq 0$ and $\mathcal{V}_{J_I}^{\rm ext}(q)>0$ even when $q$ lies in a different chamber (since a movable divisor has strictly positive volume on the interior), each term gives the upper bound
\begin{equation}\label{eq:extupper}
    X^I(p) \leq \frac{3}{\mathcal{V}_{J_I}(q)}e^{aR}\, .
\end{equation}

For the lower bound we consider the divisor $[D_r] = [J_{r+1}]+\ldots + [J_n]$ and the corresponding face $X^{r+1}=\ldots = X^n = 0$. This divisor $D_r$ is nef in chamber $\mathcal{K}_I$ in which $p$ lies, so \eqref{eq:extVbound} applies. Consider first a Type II or III limit. As in the previous subsection, we can use the inequality $1 \leq X^{r+1}(p) \mathcal{V}^{\rm ext}_{D_r}(p)$ at the endpoint $p$, since we are working within the same chamber. In turn, the coordinate is bounded from below as
\begin{equation}
    X^{r+1}(p) \geq \frac{1}{\mathcal{V}_{D_r}^{\rm ext}(p)} \geq \frac{1}{\mathcal{V}_{D_r}^{\rm ext}(q)}e^{-a R}\, ,
\end{equation}
where $\mathcal{V}_{D_r}^{\rm ext}(q)$ is strictly positive for an interior point $q$ in the extended K\"ahler cone. Combining the constraints, the coordinate ratio appearing in the volume integral is then bounded as
\begin{equation}
    t^r(p) \leq b e^{2 a R}\, ,
\end{equation}
for some constant $b>0$. For Type IV limits with $r<n$, the volume integral over $t^r$ already converges, while $t^n=X^n$ is bounded by \eqref{eq:extupper}.

\section{Convergence analysis}
\label{sec:convergence}

There are three relevant approximations we have made in computing the numerical volumes of geodesic balls presented in this paper: 1) the moduli space is approximated by a finite collection of sampled points, 2) the geodesic distance is approximated by the shortest-path distance on the weighted graph, and 3) the integral defining the volume is approximated by the weighted sum in \cref{eq:monte carlo volume}. In this appendix, we demonstrate that our findings are robust against all three approximations by performing three primary convergence tests: 1) varying the local connectivity of the graph $k$ (and hence increasing the sampling density $N$), 2) enlarging the graph stencil $k$, and 3) enlarging the $n$-dimensional computational domain $\Omega=[-R_{\rm min},R_{\rm min}]^n$. Additionally, when extracting the asymptotic growth of $\volume(B_R)$, we verify that the behavior is stable under changes of the fitting interval. 

We start by examining the convergence under the refinement of the sampled set $V$, namely we decrease the grid spacing $h$ while keeping all other numerical choices fixed. For a fixed $n$-dimensional coordinate domain, the number of sampled points scale as $N\sim h^{-n}$, so this is equivalently a refinement in $N$. Given two successive samples with $h_{\rm fine}>h_{\rm coarse}$, we introduce the relative difference 
\begin{equation}
\epsilon_h(R)=\frac{\left|\volume_{h_{\rm fine}}(B_R)-\volume_{h_{\rm coarse}}(B_R)\right|}{\volume_{h_{\rm fine}}(B_R)}\,.
\end{equation}
Convergence requires $\epsilon_h(R)$ to decrease as the sampling density is increased. 
In practice, we monitor the maximum and median values of $\epsilon_h$, together with its value at the largest radius of interest. We also exclude a small neighborhood of $R=0$ from a relative convergence criterion. At sufficiently small $R$, only a small number of sampled vertices contribute to the cumulative sum and also the approximation of $\volume(B_R)$, so the relative error can be artificially enhanced. The numerical convergence is hence only imposed for $R\geq R_{\rm min}$ with $R_{\rm min}\sim 1$ for the examples considered.

Next, we consider the directional resolution of the Cartesian grid used to approximate the geodesic distances. This approximation depends on the number of local neighbors $k$ retained at each sampled point. If $k$ is too small, the graph provides an insufficient set of local directions and the approximation to the geodesic can be systematically overestimated. On the other hand, when $k$ is unnecessarily large, the vertices may connect to points which are no longer sufficiently local and can create artificial shortcuts. We again introduce a convergence parameter 
\begin{equation}
\epsilon_k(R)=\frac{\left|\volume_{N,k_2}(B_R)-\volume_{N,k_1}(B_R)\right|}{\volume_{N,k_2}(B_R)}\,.
\end{equation}
Then, convergence on $k$ is demonstrated via the decrease in $\epsilon_k$ when $k$ increases.

With the above established, we then must ensure that the computational region $\Omega$ is sufficiently large that the geodesic balls under consideration do not encounter an artificial numerical boundary. We can check this by enlarging $\Omega\subset \Omega'$ while holding $h$ and $k$ fixed and comparing $\volume_\Omega(B_R)$ against $\volume_{\Omega'}(B_R)$. We introduce the parameter 
\begin{equation}
\epsilon_\Omega(R)=\frac{\left|\volume_{\Omega'}(B_R)-\volume_{\Omega}(B_R)\right|}{\volume_{\Omega'}(B_R)}\,,
\end{equation}
to capture the relative change. As an additional diagnostic, we examine the graph distances to selected points approaching the artificial cutoff $R_{\rm max}$ and require the radii used in the analysis to lie below those distances.

Finally, once $\volume(B_R)$ is numerically stable over the radial interval under consideration, we test the stability of the asymptotic growth power-law behavior. To do this, we consider the local logarithmic slope 
\begin{equation}
\alpha(R)=\frac{\dd\log\volume(B_r)}{\dd\log r}\,,
\end{equation}
as well as fits over several large-$R$ intervals.

For illustration purposes, we present these convergence analyses on a single geometry, namely $X_{7870}$ in \cref{sec:h113}, while analogous numerical stability checks have been performed for the other geometries considered in this paper. 

\begin{figure}
    \centering
    \begin{subfigure}{.475\textwidth}
        \includegraphics[width=\linewidth]{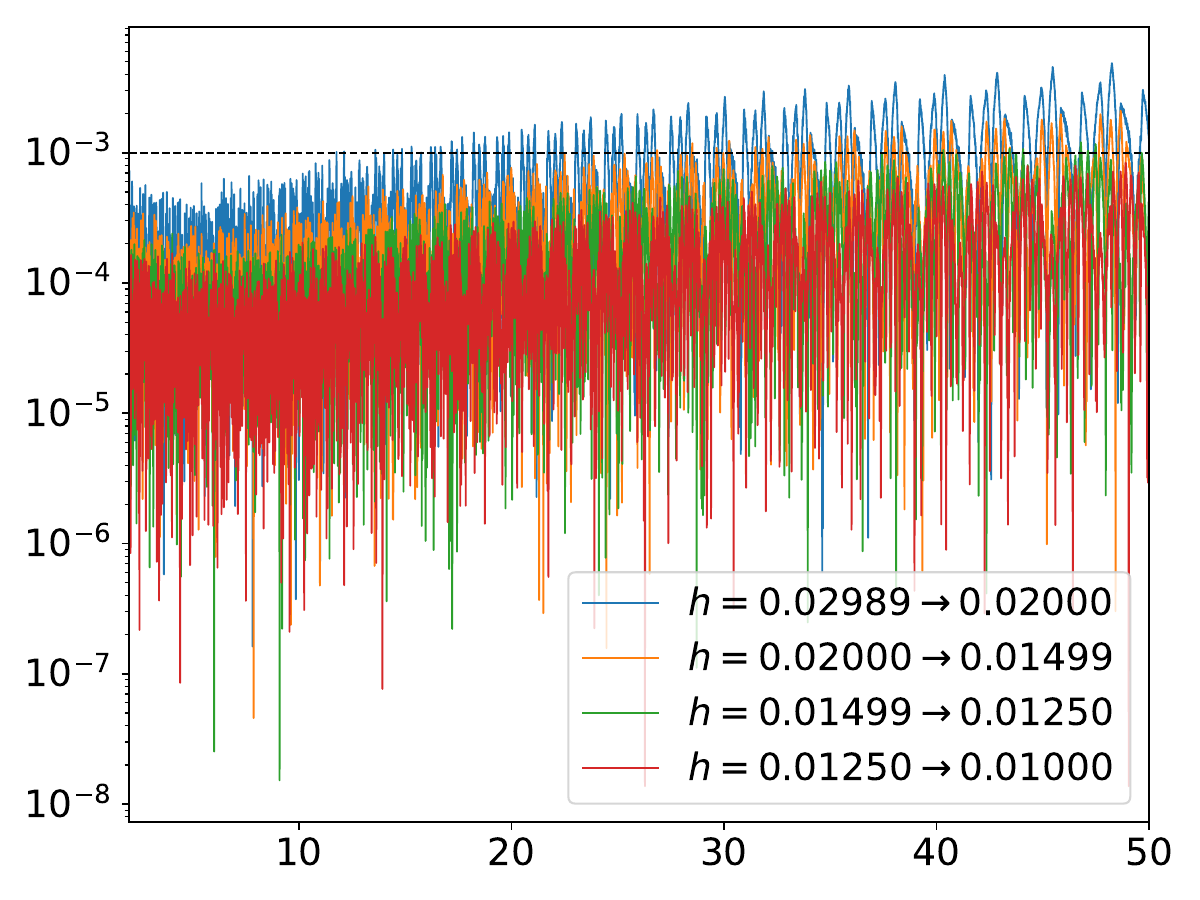}
    \begin{picture}(0,0)
        \put(100,10){\footnotesize $R$}
        \put(-10, 85){\footnotesize $\epsilon_h$}
    \end{picture}
    \end{subfigure}
    \hfill
    \begin{subfigure}{.475\textwidth}
        \includegraphics[width=\linewidth]{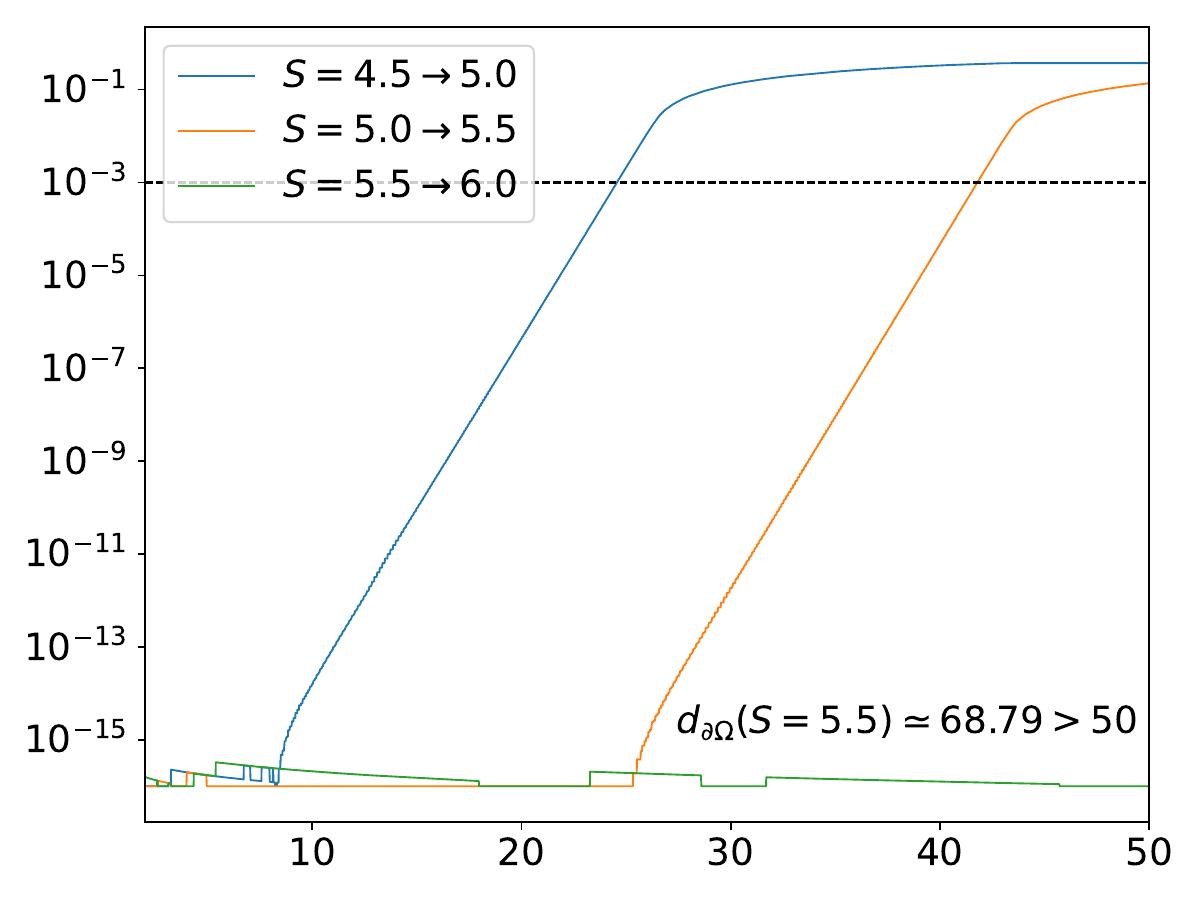}
    \begin{picture}(0,0)
        \put(100,10){\footnotesize $R$}
        \put(-10, 85){\footnotesize $\epsilon_\Omega$}
    \end{picture}
    \end{subfigure}
    \hfill
    \begin{subfigure}{.475\textwidth}
        \includegraphics[width=\linewidth]{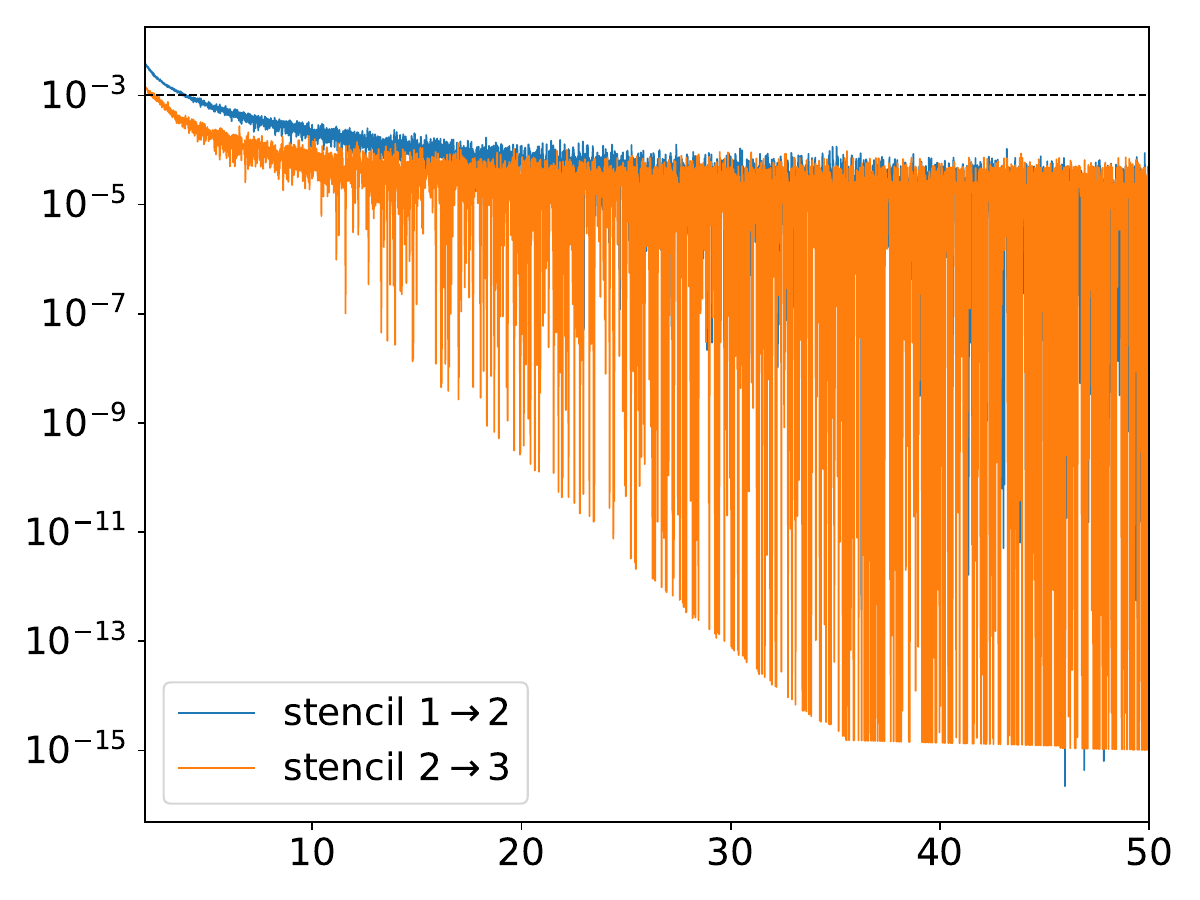}
    \begin{picture}(0,0)
        \put(100,10){\footnotesize $R$}
        \put(-10, 85){\footnotesize $\epsilon_k$}
    \end{picture}
    \end{subfigure}
    \hfill
    \begin{subfigure}{.475\textwidth}
        \includegraphics[width=\linewidth]{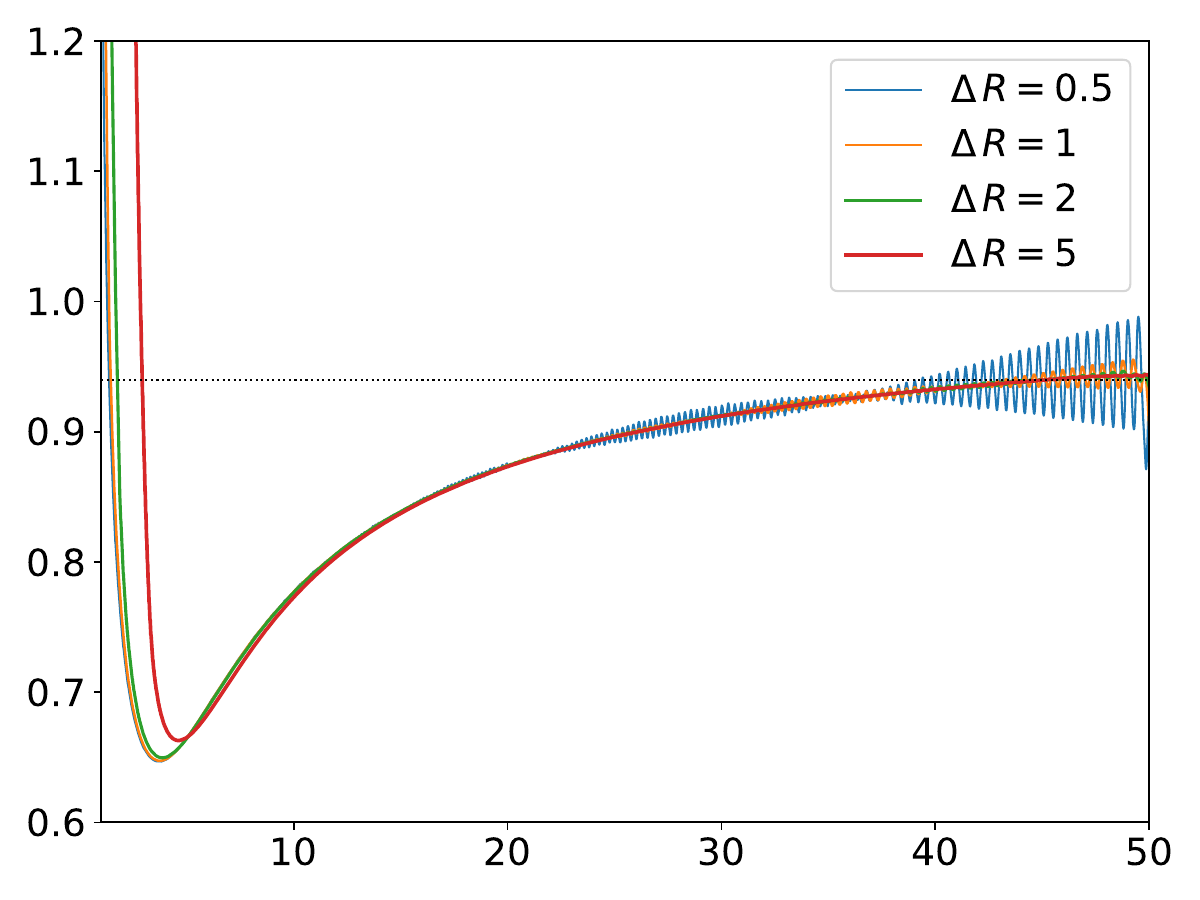}
    \begin{picture}(0,0)
        \put(100,10){\footnotesize $R$}
        \put(-10, 85){\footnotesize $\alpha$}
    \end{picture}
    \end{subfigure}
    \caption{Convergence results for $\volume(B_R)$ of $\cM[X_{7870}]$.}
    \label{fig:conv results}
\end{figure}

In $X_{7870}$, the sampled points form a Cartesian lattice in the $s^i$ coordinates. It is therefore convenient to characterize the sampling density by the lattice spacing $h$. Namely, $N\sim \volume(\Omega)/h^n$ where $n=h^{1,1}-1=2$ in this case. At fixed $\Omega$, decreasing $h$ is equivalent to increasing $N$. As we can see in \cref{fig:conv results}, with successive refinements of the sampling grid, the relative error $\epsilon_h$ decreases. For the finest comparison, $h=0.0125\to 0.01$, the relative change is at or below $10^{-3}$ throughout the entire interval of interest. We can then also increase the local graph approximation by enlarging the local lattice stencil. Here, the lattice stencil is iteratively increased from 1 to 3. For stencil $k=1$, the code allows edges to be formed on nearest axial and diagonal directions. Each vertex is connected to $8$ nearest vertices. For stencil $k=2$, the code constructs all edges whose (primitive) lattice spacing are less than or equal to 2, for example, $(1,2)$. This results in each vertex connecting to $16$ nearby vertices. For stencil $k=3$, this allows spacings less than or equal to 3, resulting in each vertex connecting to $32$ nearby vertices. The resulting relative difference $\epsilon_k$ is shown in the lower left of \cref{fig:conv results} which again is well below $10^{-3}$ and is typically of the order of $10^{-5}\sim 10^{-6}$. Hence, the result is insensitive to a substantial enlargement of the set of allowed local graph directions. Next, introducing $\Omega=[-S,S]^{n}$, we enlarged the domain from $S=4.5\to 6.0$ while keeping the lattice spacing and graph construction fixed. We can see that the effect from $5.5\to 6$ becomes negligible while a lower resolution produces measurable change in the volume of the geodesic ball as shown in the upper right of \cref{fig:conv results}. Hence, $S=5.5$ is the numerical convergent setting. This is consistent with the independent geometric check that the smallest distance from $x_i$ to the asymptotic probes of the truncated domain is $d\sim 68.79$, beyond the largest radius $R_{\rm max}=50$ considered in this example. Lastly, we examine the stability of the inferred volume growth exponent. As can be seen in the lower right of \cref{fig:conv results}, the upward drift toward $\alpha_{\rm eff}=1$ is consistent with the approximately linear large-radius growth observed in $\volume(B_R)$. Hence, collectively, these convergence results show that the linear growth observed in this example is not a numerical artifact, but a genuine physics behavior of the moduli space.

\bibliographystyle{JHEP}
\inputencoding{latin2}
\bibliography{papers}

@article{Alim:2021vhs,
    author = "Alim, Murad and Heidenreich, Ben and Rudelius, Tom",
    title = "{The Weak Gravity Conjecture and BPS Particles}",
    eprint = "2108.08309",
    archivePrefix = "arXiv",
    primaryClass = "hep-th",
    reportNumber = "ACFI-T21-09",
    doi = "10.1002/prop.202100125",
    journal = "Fortsch. Phys.",
    volume = "69",
    number = "11-12",
    pages = "2100125",
    year = "2021"
}

@article{Hosono:1993qy,
    author = "Hosono, S. and Klemm, A. and Theisen, S. and Yau, Shing-Tung",
    title = "{Mirror symmetry, mirror map and applications to Calabi-Yau hypersurfaces}",
    eprint = "hep-th/9308122",
    archivePrefix = "arXiv",
    reportNumber = "HUTMP-93-0801, LMU-TPW-93-22",
    doi = "10.1007/BF02100589",
    journal = "Commun. Math. Phys.",
    volume = "167",
    pages = "301--350",
    year = "1995"
}

@misc{trenner2010asymptoticcurvaturemodulispaces,
      title={Asymptotic curvature of moduli spaces for Calabi-Yau threefolds}, 
      author={Thomas Trenner and P. M. H. Wilson},
      year={2010},
      eprint={0902.4611},
      archivePrefix={arXiv},
      primaryClass={math.AG},
      url={https://arxiv.org/abs/0902.4611}, 
}

@article{Demirtas:2022hqf,
    author = "Demirtas, Mehmet and Rios-Tascon, Andres and McAllister, Liam",
    title = "{CYTools: A Software Package for Analyzing Calabi-Yau Manifolds}",
    eprint = "2211.03823",
    archivePrefix = "arXiv",
    primaryClass = "hep-th",
    month = "11",
    year = "2022"
}

@article{Hosono:1994ax,
    author = "Hosono, S. and Klemm, A. and Theisen, S. and Yau, Shing-Tung",
    editor = "Greene, B. and Yau, Shing-Tung",
    title = "{Mirror symmetry, mirror map and applications to complete intersection Calabi-Yau spaces}",
    eprint = "hep-th/9406055",
    archivePrefix = "arXiv",
    reportNumber = "HUTMP-94-02, CERN-TH-7303-94, LMU-TPW-94-03",
    doi = "10.1016/0550-3213(94)00440-P",
    journal = "Nucl. Phys. B",
    volume = "433",
    pages = "501--554",
    year = "1995"
}

@article{Demirtas:2023als,
    author = "Demirtas, Mehmet and Kim, Manki and McAllister, Liam and Moritz, Jakob and Rios-Tascon, Andres",
    title = "{Computational Mirror Symmetry}",
    eprint = "2303.00757",
    archivePrefix = "arXiv",
    primaryClass = "hep-th",
    reportNumber = "MIT-CTP/5528",
    doi = "10.1007/JHEP01(2024)184",
    journal = "JHEP",
    volume = "01",
    pages = "184",
    year = "2024"
}

@article{Denef:2004ze,
    author = "Denef, Frederik and Douglas, Michael R.",
    title = "{Distributions of flux vacua}",
    eprint = "hep-th/0404116",
    archivePrefix = "arXiv",
    doi = "10.1088/1126-6708/2004/05/072",
    journal = "JHEP",
    volume = "05",
    pages = "072",
    year = "2004"
}

@article{Delgado:2024skw,
    author = "Delgado, Matilda and van de Heisteeg, Damian and Raman, Sanjay and Torres, Ethan and Vafa, Cumrun and Xu, Kai",
    title = "{Finiteness and the emergence of dualities}",
    eprint = "2412.03640",
    archivePrefix = "arXiv",
    primaryClass = "hep-th",
    reportNumber = "MPP-2024-224, CERN-TH-2024-204",
    doi = "10.21468/SciPostPhys.19.2.047",
    journal = "SciPost Phys.",
    volume = "19",
    number = "2",
    pages = "047",
    year = "2025"
}

@article{Ooguri:2006in,
    author = "Ooguri, Hirosi and Vafa, Cumrun",
    title = "{On the Geometry of the String Landscape and the Swampland}",
    eprint = "hep-th/0605264",
    archivePrefix = "arXiv",
    reportNumber = "CALT-68-2600, HUTP-06-A017",
    doi = "10.1016/j.nuclphysb.2006.10.033",
    journal = "Nucl. Phys. B",
    volume = "766",
    pages = "21--33",
    year = "2007"
}

@article{Lee:2019wij,
    author = "Lee, Seung-Joo and Lerche, Wolfgang and Weigand, Timo",
    title = "{Emergent strings from infinite distance limits}",
    eprint = "1910.01135",
    archivePrefix = "arXiv",
    primaryClass = "hep-th",
    reportNumber = "CERN-TH-2019-159",
    doi = "10.1007/JHEP02(2022)190",
    journal = "JHEP",
    volume = "02",
    pages = "190",
    year = "2022"
}

@article{Bonetti:2011mw,
    author = "Bonetti, Federico and Grimm, Thomas W.",
    title = "{Six-dimensional (1,0) effective action of F-theory via M-theory on Calabi-Yau threefolds}",
    eprint = "1112.1082",
    archivePrefix = "arXiv",
    primaryClass = "hep-th",
    reportNumber = "MPP-2011-136",
    doi = "10.1007/JHEP05(2012)019",
    journal = "JHEP",
    volume = "05",
    pages = "019",
    year = "2012"
}

@article{Gendler:2022qof,
    author = "Gendler, Naomi and Kim, Manki and McAllister, Liam and Moritz, Jakob and Stillman, Mike",
    title = "{Superpotentials from singular divisors}",
    eprint = "2204.06566",
    archivePrefix = "arXiv",
    primaryClass = "hep-th",
    reportNumber = "MIT-CTP/5388",
    doi = "10.1007/JHEP11(2022)142",
    journal = "JHEP",
    volume = "11",
    pages = "142",
    year = "2022"
}

@article{Brodie:2021ain,
    author = "Brodie, Callum R. and Constantin, Andrei and Lukas, Andre and Ruehle, Fabian",
    title = "{Swampland conjectures and infinite flop chains}",
    eprint = "2104.03325",
    archivePrefix = "arXiv",
    primaryClass = "hep-th",
    reportNumber = "CERN-TH-2021-051",
    doi = "10.1103/PhysRevD.104.046008",
    journal = "Phys. Rev. D",
    volume = "104",
    number = "4",
    pages = "046008",
    year = "2021"
}

@article{Lee:2018urn,
    author = "Lee, Seung-Joo and Lerche, Wolfgang and Weigand, Timo",
    title = "{Tensionless Strings and the Weak Gravity Conjecture}",
    eprint = "1808.05958",
    archivePrefix = "arXiv",
    primaryClass = "hep-th",
    reportNumber = "CERN-TH-2018-190",
    doi = "10.1007/JHEP10(2018)164",
    journal = "JHEP",
    volume = "10",
    pages = "164",
    year = "2018"
}

@article{Lee:2018spm,
    author = "Lee, Seung-Joo and Lerche, Wolfgang and Weigand, Timo",
    title = "{A Stringy Test of the Scalar Weak Gravity Conjecture}",
    eprint = "1810.05169",
    archivePrefix = "arXiv",
    primaryClass = "hep-th",
    reportNumber = "CERN-TH-2018-220",
    doi = "10.1016/j.nuclphysb.2018.11.001",
    journal = "Nucl. Phys. B",
    volume = "938",
    pages = "321--350",
    year = "2019"
}

@article{Grimm:2018cpv,
    author = "Grimm, Thomas W. and Li, Chongchuo and Palti, Eran",
    title = "{Infinite Distance Networks in Field Space and Charge Orbits}",
    eprint = "1811.02571",
    archivePrefix = "arXiv",
    primaryClass = "hep-th",
    reportNumber = "MPP-2018-260",
    doi = "10.1007/JHEP03(2019)016",
    journal = "JHEP",
    volume = "03",
    pages = "016",
    year = "2019"
}

@article{Corvilain:2018lgw,
    author = "Corvilain, Pierre and Grimm, Thomas W. and Valenzuela, Irene",
    title = {{The Swampland Distance Conjecture for K{\"a}hler moduli}},
    eprint = "1812.07548",
    archivePrefix = "arXiv",
    primaryClass = "hep-th",
    doi = "10.1007/JHEP08(2019)075",
    journal = "JHEP",
    volume = "08",
    pages = "075",
    year = "2019"
}

@article{Aharony:2007du,
    author = "Aharony, Ofer and Komargodski, Zohar and Patir, Assaf",
    title = "{The Moduli space and M(atrix) theory of 9d N=1 backgrounds of M/string theory}",
    eprint = "hep-th/0702195",
    archivePrefix = "arXiv",
    reportNumber = "SLAC-PUB-12404, WIS-02-07-FEB-DPP",
    doi = "10.1088/1126-6708/2007/05/073",
    journal = "JHEP",
    volume = "05",
    pages = "073",
    year = "2007"
}

@article{Acharya:2006zw,
    author = "Acharya, Bobby Samir and Douglas, Michael R",
    title = "{A Finite landscape?}",
    eprint = "hep-th/0606212",
    archivePrefix = "arXiv",
    reportNumber = "IC-2006-42",
    month = "6",
    year = "2006"
}

@article{Vafa:2005ui,
    author = "Vafa, Cumrun",
    title = "{The String landscape and the swampland}",
    eprint = "hep-th/0509212",
    archivePrefix = "arXiv",
    reportNumber = "HUTP-05-A043",
    month = "9",
    year = "2005"
}

@article{Raman:2024fcv,
    author = "Raman, Sanjay and Vafa, Cumrun",
    title = "{Swampland and the Geometry of Marked Moduli Spaces}",
    eprint = "2405.11611",
    archivePrefix = "arXiv",
    primaryClass = "hep-th",
    month = "5",
    year = "2024"
}

@article{Marchesano:2023thx,
    author = "Marchesano, Fernando and Melotti, Luca and Paoloni, Lorenzo",
    title = "{On the moduli space curvature at infinity}",
    eprint = "2311.07979",
    archivePrefix = "arXiv",
    primaryClass = "hep-th",
    doi = "10.1007/JHEP02(2024)103",
    journal = "JHEP",
    volume = "02",
    pages = "103",
    year = "2024"
}

@article{Marchesano:2024tod,
    author = "Marchesano, Fernando and Melotti, Luca and Wiesner, Max",
    title = "{Asymptotic curvature divergences and non-gravitational theories}",
    eprint = "2409.02991",
    archivePrefix = "arXiv",
    primaryClass = "hep-th",
    doi = "10.1007/JHEP02(2025)151",
    journal = "JHEP",
    volume = "02",
    pages = "151",
    year = "2025"
}

@article{Castellano:2024gwi,
    author = "Castellano, Alberto and Marchesano, Fernando and Melotti, Luca and Paoloni, Lorenzo",
    title = "{Moduli space curvature and the weak gravity conjecture}",
    eprint = "2410.10966",
    archivePrefix = "arXiv",
    primaryClass = "hep-th",
    doi = "10.1103/4tf1-c9l7",
    journal = "Phys. Rev. D",
    volume = "114",
    number = "2",
    pages = "026022",
    year = "2026"
}

@article{Blanco:2025qom,
    author = "Blanco, Alejandro and Marchesano, Fernando and Melotti, Luca",
    title = "{Curvature divergences in 5d $\mathcal{N}=1$ supergravity}",
    eprint = "2505.05558",
    archivePrefix = "arXiv",
    primaryClass = "hep-th",
    doi = "10.1007/JHEP11(2025)026",
    journal = "JHEP",
    volume = "11",
    pages = "026",
    year = "2025"
}

@article{Donagi:2004ia,
    author = "Donagi, Ron and He, Yang-Hui and Ovrut, Burt A. and Reinbacher, Rene",
    title = "{The Particle spectrum of heterotic compactifications}",
    eprint = "hep-th/0405014",
    archivePrefix = "arXiv",
    reportNumber = "UPR-1080-T",
    doi = "10.1088/1126-6708/2004/12/054",
    journal = "JHEP",
    volume = "12",
    pages = "054",
    year = "2004"
}

@article{Candelas:1987kf,
    author = "Candelas, P. and Dale, A. M. and Lutken, C. A. and Schimmrigk, R.",
    title = "{Complete Intersection Calabi-Yau Manifolds}",
    reportNumber = "UTTG-10-87, CERN-TH-4694-87",
    doi = "10.1016/0550-3213(88)90352-5",
    journal = "Nucl. Phys. B",
    volume = "298",
    pages = "493",
    year = "1988"
}

@article{Grimm:2019wtx,
    author = "Grimm, Thomas W. and Van De Heisteeg, Damian",
    title = "{Infinite Distances and the Axion Weak Gravity Conjecture}",
    eprint = "1905.00901",
    archivePrefix = "arXiv",
    primaryClass = "hep-th",
    doi = "10.1007/JHEP03(2020)020",
    journal = "JHEP",
    volume = "03",
    pages = "020",
    year = "2020"
}

@article{Bastian:2020egp,
    author = "Bastian, Brice and Grimm, Thomas W. and van de Heisteeg, Damian",
    title = "{Weak gravity bounds in asymptotic string compactifications}",
    eprint = "2011.08854",
    archivePrefix = "arXiv",
    primaryClass = "hep-th",
    doi = "10.1007/JHEP06(2021)162",
    journal = "JHEP",
    volume = "06",
    pages = "162",
    year = "2021"
}

@article{Grimm:2019ixq,
    author = "Grimm, Thomas W. and Li, Chongchuo and Valenzuela, Irene",
    title = "{Asymptotic Flux Compactifications and the Swampland}",
    eprint = "1910.09549",
    archivePrefix = "arXiv",
    primaryClass = "hep-th",
    doi = "10.1007/JHEP06(2020)009",
    journal = "JHEP",
    volume = "06",
    pages = "009",
    year = "2020",
    note = "[Erratum: JHEP 01, 007 (2021)]"
}

@article{Grimm:2019bey,
    author = "Grimm, Thomas W. and Ruehle, Fabian and van de Heisteeg, Damian",
    title = "{Classifying Calabi{\textendash}Yau Threefolds Using Infinite Distance Limits}",
    eprint = "1910.02963",
    archivePrefix = "arXiv",
    primaryClass = "hep-th",
    doi = "10.1007/s00220-021-03972-9",
    journal = "Commun. Math. Phys.",
    volume = "382",
    number = "1",
    pages = "239--275",
    year = "2021"
}

@article{Gendler:2020dfp,
    author = "Gendler, Naomi and Valenzuela, Irene",
    title = "{Merging the weak gravity and distance conjectures using BPS extremal black holes}",
    eprint = "2004.10768",
    archivePrefix = "arXiv",
    primaryClass = "hep-th",
    doi = "10.1007/JHEP01(2021)176",
    journal = "JHEP",
    volume = "01",
    pages = "176",
    year = "2021"
}

@article{Hassfeld:2025uoy,
    author = "Hassfeld, Bjoern and Monnee, Jeroen and Weigand, Timo and Wiesner, Max",
    title = "{Emergent strings in Type IIB Calabi-Yau compactifications}",
    eprint = "2504.01066",
    archivePrefix = "arXiv",
    primaryClass = "hep-th",
    doi = "10.1007/JHEP01(2026)140",
    journal = "JHEP",
    volume = "01",
    pages = "140",
    year = "2026"
}

@article{Monnee:2025ynn,
    author = "Monnee, Jeroen and Weigand, Timo and Wiesner, Max",
    title = "{Physics and geometry of complex structure limits in type IIB Calabi-Yau compactifications}",
    eprint = "2509.07056",
    archivePrefix = "arXiv",
    primaryClass = "hep-th",
    doi = "10.1007/JHEP03(2026)063",
    journal = "JHEP",
    volume = "03",
    pages = "063",
    year = "2026"
}

@article{Hattab:2025aok,
    author = "Hattab, Jarod and Palti, Eran and Quirant, Joan",
    title = "{On the K-point in moduli space}",
    eprint = "2509.11949",
    archivePrefix = "arXiv",
    primaryClass = "hep-th",
    doi = "10.1007/JHEP03(2026)228",
    journal = "JHEP",
    volume = "03",
    pages = "228",
    year = "2026"
}

@article{Weigand:2018rez,
    author = "Weigand, Timo",
    title = "{F-theory}",
    eprint = "1806.01854",
    archivePrefix = "arXiv",
    primaryClass = "hep-th",
    reportNumber = "CERN-TH-2018-126",
    journal = "PoS",
    volume = "TASI2017",
    pages = "016",
    year = "2018"
}

@article{Grimm:2024fip,
    author = "Grimm, Thomas W. and van de Heisteeg, Damian",
    title = "{Exact flux vacua, symmetries, and the structure of the landscape}",
    eprint = "2404.12422",
    archivePrefix = "arXiv",
    primaryClass = "hep-th",
    doi = "10.1007/JHEP01(2025)005",
    journal = "JHEP",
    volume = "01",
    pages = "005",
    year = "2025"
}

@article{Grimm:2023lrf,
    author = "Grimm, Thomas W. and Monnee, Jeroen",
    title = "{Finiteness theorems and counting conjectures for the flux landscape}",
    eprint = "2311.09295",
    archivePrefix = "arXiv",
    primaryClass = "hep-th",
    doi = "10.1007/JHEP08(2024)039",
    journal = "JHEP",
    volume = "08",
    pages = "039",
    year = "2024"
}

@article{Monnee:2025msf,
    author = "Monnee, Jeroen and Weigand, Timo and Wiesner, Max",
    title = "{K points and type IIB/heterotic duality with NS5-branes}",
    eprint = "2510.02435",
    archivePrefix = "arXiv",
    primaryClass = "hep-th",
    reportNumber = "ZMP-HH-25/18",
    doi = "10.1103/kcbz-jf16",
    journal = "Phys. Rev. D",
    volume = "113",
    number = "6",
    pages = "066002",
    year = "2026"
}

@article{Kaufmann:2026fli,
    author = "Kaufmann, Lukas and Monnee, Jeroen and Weigand, Timo and Wiesner, Max",
    title = "{Quantum obstructions for $N=1$ infinite distance limits -- Part I: $g_s$ obstructions}",
    eprint = "2603.12315",
    archivePrefix = "arXiv",
    primaryClass = "hep-th",
    doi = "10.1103/blb9-hrwd",
    journal = "Phys. Rev. D",
    volume = "113",
    number = "12",
    pages = "126027",
    year = "2026"
}

@article{Kaufmann:2026mha,
    author = "Kaufmann, Lukas and Monnee, Jeroen and Weigand, Timo and Wiesner, Max",
    title = {{Quantum obstructions for $N=1$ infinite distance limits -- Part II: K{\"a}hler obstructions}},
    eprint = "2603.13470",
    archivePrefix = "arXiv",
    primaryClass = "hep-th",
    doi = "10.1103/ypyx-mg6r",
    journal = "Phys. Rev. D",
    volume = "113",
    number = "12",
    pages = "126028",
    year = "2026"
}

@article{Kaufmann:2026tsy,
    author = "Kaufmann, Lukas and Weigand, Timo and Wiesner, Max",
    title = "{On Quantum Obstructions in Type IIA Orientifolds}",
    eprint = "2604.25988",
    archivePrefix = "arXiv",
    primaryClass = "hep-th",
    month = "4",
    year = "2026"
}

@article{Kaufmann:2026rcn,
    author = "Kaufmann, Lukas and Weigand, Timo",
    title = "{Quantum Gravity Principles for 4d $\mathcal{N}=2$ Supergravity Theories and Asymptotic Hodge Theory}",
    eprint = "2609.38307",
    archivePrefix = "arXiv",
    primaryClass = "hep-th",
    reportNumber = "ZMP-HH/26-32",
    month = "9",
    year = "2026"
}

@article{Hattab:2026lho,
    author = "Hattab, Jarod and Palti, Eran",
    title = "{On Type II$_0$ Loci in Moduli Space}",
    eprint = "2603.07746",
    archivePrefix = "arXiv",
    primaryClass = "hep-th",
    month = "3",
    year = "2026"
}

@article{Schmid,
  author  = {Schmid, Wilfried},
  title   = {Variation of hodge structure: {The} singularities of the period mapping},
  journal = {Inventiones Mathematicae},
  volume  = {22},
  number  = {3},
  pages   = {211--319},
  year    = {1973},
  doi     = {10.1007/BF01389674},
  url     = {https://doi.org}
}

@article{CattaniKaplanSchmid,
 ISSN = {0003486X, 19398980},
 URL = {http://www.jstor.org/stable/1971333},
 author = {Eduardo Cattani and Aroldo Kaplan and Wilfried Schmid},
 journal = {Annals of Mathematics},
 number = {3},
 pages = {457--535},
 publisher = {[Annals of Mathematics, Trustees of Princeton University on Behalf of the Annals of Mathematics, Mathematics Department, Princeton University]},
 title = {Degeneration of Hodge Structures},
 volume = {123},
 year = {1986}
}

@article{Morrison:1996pp,
    author = "Morrison, David R. and Vafa, Cumrun",
    title = "{Compactifications of F theory on Calabi-Yau threefolds. 2.}",
    eprint = "hep-th/9603161",
    archivePrefix = "arXiv",
    reportNumber = "DUKE-TH-96-107, HUTP-96-A012",
    doi = "10.1016/0550-3213(96)00369-0",
    journal = "Nucl. Phys. B",
    volume = "476",
    pages = "437--469",
    year = "1996"
}

@article{Wilson1992KahlerCone,
  author    = {Wilson, P. M. H.},
  title     = {The K{\"a}hler cone on Calabi--Yau threefolds},
  journal   = {Inventiones Mathematicae},
  volume    = {107},
  number    = {3},
  pages     = {561--583},
  year      = {1992},
  doi       = {10.1007/BF01231899}
}

@article{Witten:1996qb,
    author = "Witten, Edward",
    title = "{Phase transitions in M theory and F theory}",
    eprint = "hep-th/9603150",
    archivePrefix = "arXiv",
    reportNumber = "IASSNS-HEP-96-26",
    doi = "10.1016/0550-3213(96)00212-X",
    journal = "Nucl. Phys. B",
    volume = "471",
    pages = "195--216",
    year = "1996"
}

@article{kerr2019polarized,
  title={Polarized relations on horizontal SL (2)'s},
  author={Kerr, Matt and Pearlstein, Gregory J and Robles, Colleen},
  journal={Documenta Mathematica},
  volume={24},
  pages={1295},
  year={2019},
  publisher={European Mathematical Society (EMS)}
}

@article{Castellano:2026bnx,
    author = "Castellano, Alberto and Marchesano, Fernando and Paoloni, Lorenzo",
    title = "{Curvature divergences and gravity decoupling in Calabi--Yau rigid limits}",
    eprint = "2602.04957",
    archivePrefix = "arXiv",
    primaryClass = "hep-th",
    reportNumber = "IFT-UAM/CSIC-26-008, EFI-26-1",
    month = "2",
    year = "2026"
}

@article{Baykara:2025nnc,
    author = "Baykara, Zihni Kaan and Tomasiello, Alessandro and Vafa, Cumrun",
    title = "{Counting AdS vacua}",
    eprint = "2512.04151",
    archivePrefix = "arXiv",
    primaryClass = "hep-th",
    doi = "10.1007/JHEP08(2026)011",
    journal = "JHEP",
    volume = "08",
    pages = "011",
    year = "2026"
}

@article{Bousso:2000xa,
    author = "Bousso, Raphael and Polchinski, Joseph",
    title = "{Quantization of four form fluxes and dynamical neutralization of the cosmological constant}",
    eprint = "hep-th/0004134",
    archivePrefix = "arXiv",
    reportNumber = "SU-ITP-00-12, NSF-ITP-00-40",
    doi = "10.1088/1126-6708/2000/06/006",
    journal = "JHEP",
    volume = "06",
    pages = "006",
    year = "2000"
}

@book{petersen2016riemannian,
  title     = {Riemannian Geometry},
  author    = {Petersen, Peter},
  edition   = {3},
  series    = {Graduate Texts in Mathematics},
  volume    = {171},
  publisher = {Springer International Publishing},
  year      = {2016},
  isbn      = {978-3-319-26652-7},
  doi       = {10.1007/978-3-319-26654-1}
}

@phdthesis{vandeHeisteeg:2022gsp,
    author = "van de Heisteeg, Damian Theodorus Engelbert",
    title = "{Asymptotic String Compactifications: Periods, flux potentials, and the swampland}",
    eprint = "2207.00303",
    archivePrefix = "arXiv",
    primaryClass = "hep-th",
    doi = "10.33540/1380",
    school = "Utrecht U.",
    year = "2022"
}

@phdthesis{Monnee:2024gsq,
    author = "Monnee, Jeroen",
    title = "{Asymptotic Hodge Theory in String Compactifications and Integrable Systems}",
    eprint = "2409.06794",
    archivePrefix = "arXiv",
    primaryClass = "hep-th",
    doi = "10.33540/2451",
    school = "Universiteit Utrecht, Utrecht U.",
    year = "2024"
}

@article{Aoufia:2026mqb,
    author = "Aoufia, Christian and Casas, Gonzalo F. and Marchesano, Fernando",
    title = "{Gravity Decoupling and Axionic Shift Symmetries}",
    eprint = "2605.28938",
    archivePrefix = "arXiv",
    primaryClass = "hep-th",
    reportNumber = "IFT-UAM/CSIC-26-67",
    month = "5",
    year = "2026"
}

@article{Grimm:2025lip,
    author = "Grimm, Thomas W. and Prieto, David and van Vliet, Mick",
    title = "{Tame embeddings, volume growth, and complexity of moduli spaces}",
    eprint = "2503.15601",
    archivePrefix = "arXiv",
    primaryClass = "hep-th",
    doi = "10.1103/d51c-j1s9",
    journal = "Phys. Rev. D",
    volume = "112",
    number = "10",
    pages = "106015",
    year = "2025"
}

@article{Baines:2025upi,
    author = "Baines, Stephanie and Collazuol, Veronica and Fraiman, Bernardo and Gra{\~n}a, Mariana and Waldram, Daniel",
    title = "{The Boundary of Symmetric Moduli Spaces and the Swampland Distance Conjecture}",
    eprint = "2508.18401",
    archivePrefix = "arXiv",
    primaryClass = "hep-th",
    reportNumber = "MPP-2025-78, Imperial/TP/2025/DW/1, IFT-UAM/CSIC-25-89",
    month = "8",
    year = "2025"
}

@article{vandeHeisteeg:2023uxj,
    author = "van de Heisteeg, Damian and Vafa, Cumrun and Wiesner, Max and Wu, David H.",
    title = "{Bounds on field range for slowly varying positive potentials}",
    eprint = "2305.07701",
    archivePrefix = "arXiv",
    primaryClass = "hep-th",
    doi = "10.1007/JHEP02(2024)175",
    journal = "JHEP",
    volume = "02",
    pages = "175",
    year = "2024"
}

@article{Hebecker:2018vxz,
    author = "Hebecker, Arthur and Wrase, Timm",
    title = "{The Asymptotic dS Swampland Conjecture - a Simplified Derivation and a Potential Loophole}",
    eprint = "1810.08182",
    archivePrefix = "arXiv",
    primaryClass = "hep-th",
    doi = "10.1002/prop.201800097",
    journal = "Fortsch. Phys.",
    volume = "67",
    number = "1-2",
    pages = "1800097",
    year = "2019"
}

@article{Scalisi:2018eaz,
    author = "Scalisi, Marco and Valenzuela, Irene",
    title = "{Swampland distance conjecture, inflation and $\alpha$-attractors}",
    eprint = "1812.07558",
    archivePrefix = "arXiv",
    primaryClass = "hep-th",
    doi = "10.1007/JHEP08(2019)160",
    journal = "JHEP",
    volume = "08",
    pages = "160",
    year = "2019"
}

@article{Hellerman:2005ja,
    author = "Hellerman, Simeon",
    title = "{New type II string theories with sixteen supercharges}",
    eprint = "hep-th/0512045",
    archivePrefix = "arXiv",
    month = "12",
    year = "2005"
}

@article{Grimm:2018ohb,
    author = "Grimm, Thomas W. and Palti, Eran and Valenzuela, Irene",
    title = "{Infinite Distances in Field Space and Massless Towers of States}",
    eprint = "1802.08264",
    archivePrefix = "arXiv",
    primaryClass = "hep-th",
    doi = "10.1007/JHEP08(2018)143",
    journal = "JHEP",
    volume = "08",
    pages = "143",
    year = "2018"
}

@article{Kumar:2010ru,
    author = "Kumar, Vijay and Morrison, David R. and Taylor, Washington",
    title = "{Global aspects of the space of 6D N = 1 supergravities}",
    eprint = "1008.1062",
    archivePrefix = "arXiv",
    primaryClass = "hep-th",
    reportNumber = "MIT-CTP-4132, NSF-KITP-10-096, UCSB-MATH-2010-19",
    doi = "10.1007/JHEP11(2010)118",
    journal = "JHEP",
    volume = "11",
    pages = "118",
    year = "2010"
}

@article{Lee:2019xtm,
    author = "Lee, Seung-Joo and Lerche, Wolfgang and Weigand, Timo",
    title = "{Emergent strings, duality and weak coupling limits for two-form fields}",
    eprint = "1904.06344",
    archivePrefix = "arXiv",
    primaryClass = "hep-th",
    reportNumber = "CERN-TH-2019-044",
    doi = "10.1007/JHEP02(2022)096",
    journal = "JHEP",
    volume = "02",
    pages = "096",
    year = "2022"
}

@article{Anderson:2017aux,
    author = "Anderson, Lara B. and Gao, Xin and Gray, James and Lee, Seung-Joo",
    title = "{Fibrations in CICY Threefolds}",
    eprint = "1708.07907",
    archivePrefix = "arXiv",
    primaryClass = "hep-th",
    doi = "10.1007/JHEP10(2017)077",
    journal = "JHEP",
    volume = "10",
    pages = "077",
    year = "2017"
}

@article{vandeHeisteeg:2023dlw,
    author = "van de Heisteeg, Damian and Vafa, Cumrun and Wiesner, Max and Wu, David H.",
    title = "{Species scale in diverse dimensions}",
    eprint = "2310.07213",
    archivePrefix = "arXiv",
    primaryClass = "hep-th",
    doi = "10.1007/JHEP05(2024)112",
    journal = "JHEP",
    volume = "05",
    pages = "112",
    year = "2024"
}

@article{Monnee:2026bsj,
    author = "Monnee, Jeroen",
    title = "{No Shortcuts to Infinity: Weil-Petersson Distance in Calabi-Yau Complex Structure Moduli Space}",
    eprint = "2610.00470",
    archivePrefix = "arXiv",
    primaryClass = "hep-th",
    month = "9",
    year = "2026"
}

@article{Aoufia:2026hlb,
    author = "Aoufia, Christian and Maggiorotti, Giacomo and Wiesner, Max",
    title = "{Non-Geometric Heterotic Vacua from Type II$_0$ Loci}",
    eprint = "2610.28718",
    archivePrefix = "arXiv",
    primaryClass = "hep-th",
    reportNumber = "IFT-UAM/CSIC-26-156, ZMP-HH/26-35",
    month = "10",
    year = "2026"
}

@article{Lu:2005bj,
    author = "Lu, Zhiqin and Sun, Xiaofeng",
    title = "{On the Weil-Petersson volume and the first Chern class of the moduli space of Calabi-Yau manifolds}",
    eprint = "math/0510021",
    archivePrefix = "arXiv",
    doi = "10.1007/s00220-005-1441-3",
    journal = "Commun. Math. Phys.",
    volume = "261",
    pages = "297--322",
    year = "2006"
}

@article{Todorov:2004jg,
    author = "Todorov, Andrey",
    title = "{Weil-Petersson volumes of the moduli spaces of CY manifolds}",
    eprint = "hep-th/0408033",
    archivePrefix = "arXiv",
    month = "7",
    year = "2004"
}

@article{Gkountoumis:2024dwc,
    author = "Gkountoumis, George and Hull, Chris and Vandoren, Stefan",
    title = "{Exact moduli spaces for $ \mathcal{N} $ = 2, D = 5 freely acting orbifolds}",
    eprint = "2403.05650",
    archivePrefix = "arXiv",
    primaryClass = "hep-th",
    doi = "10.1007/JHEP07(2024)126",
    journal = "JHEP",
    volume = "07",
    pages = "126",
    year = "2024"
}

@article{Baykara:2023plc,
    author = "Baykara, Zihni Kaan and Hamada, Yuta and Tarazi, Houri-Christina and Vafa, Cumrun",
    title = "{On the string landscape without hypermultiplets}",
    eprint = "2309.15152",
    archivePrefix = "arXiv",
    primaryClass = "hep-th",
    reportNumber = "KEK-TH-2552",
    doi = "10.1007/JHEP04(2024)121",
    journal = "JHEP",
    volume = "04",
    pages = "121",
    year = "2024"
}

@article{Klemm:1996hh,
    author = "Klemm, Albrecht and Mayr, Peter and Vafa, Cumrun",
    editor = "Froehlich, J. and Rittenberg, V. and Schwimmer, A.",
    title = "{BPS states of exceptional noncritical strings}",
    eprint = "hep-th/9607139",
    archivePrefix = "arXiv",
    reportNumber = "CERN-TH-96-184, HUTP-96-A031",
    doi = "10.1016/S0920-5632(97)00422-2",
    journal = "Nucl. Phys. B Proc. Suppl.",
    volume = "58",
    pages = "177",
    year = "1997"
}

@article{Gendler:2022ztv,
    author = "Gendler, Naomi and Heidenreich, Ben and McAllister, Liam and Moritz, Jakob and Rudelius, Tom",
    title = "{Moduli space reconstruction and Weak Gravity}",
    eprint = "2212.10573",
    archivePrefix = "arXiv",
    primaryClass = "hep-th",
    reportNumber = "ACFI-T22-10",
    doi = "10.1007/JHEP12(2023)134",
    journal = "JHEP",
    volume = "12",
    pages = "134",
    year = "2023"
}

@article{Iqbal:2001ye,
    author = "Iqbal, Amer and Neitzke, Andrew and Vafa, Cumrun",
    title = "{A Mysterious duality}",
    eprint = "hep-th/0111068",
    archivePrefix = "arXiv",
    reportNumber = "HUTP-01-A053, UTTG-16-01",
    doi = "10.4310/ATMP.2001.v5.n4.a5",
    journal = "Adv. Theor. Math. Phys.",
    volume = "5",
    pages = "769--808",
    year = "2002"
}

@article{dolgachev2008reflection,
  title={Reflection groups in algebraic geometry},
  author={Dolgachev, Igor},
  journal={Bulletin of the American Mathematical Society},
  volume={45},
  number={1},
  pages={1--60},
  year={2008},
  eprint={math/0610938},
  arxivPrefix={arXiv},
}

@article{johnson1999size,
  title={The size of a hyperbolic Coxeter simplex},
  author={Johnson, Norman W and Kellerhals, Ruth and Ratcliffe, John G and Tschantz, Steven T},
  journal={Transformation Groups},
  volume={4},
  number={4},
  pages={329--353},
  year={1999},
  publisher={Springer}
}

@article{JOHNSON2002119,
title = {Commensurability classes of hyperbolic Coxeter groups},
journal = {Linear Algebra and its Applications},
volume = {345},
number = {1},
pages = {119-147},
year = {2002},
issn = {0024-3795},
doi = {https://doi.org/10.1016/S0024-3795(01)00477-3},
url = {https://www.sciencedirect.com/science/article/pii/S0024379501004773},
author = {N.W. Johnson and R. Kellerhals and J.G. Ratcliffe and S.T. Tschantz}
}

@article{amerik2016hyperbolic,
  title={Hyperbolic geometry of the ample cone of a hyperk{\"a}hler manifold},
  author={Amerik, Ekaterina and Verbitsky, Misha},
  journal={Research in the Mathematical Sciences},
  volume={3},
  number={1},
  pages={7},
  year={2016},
  publisher={Springer},
  eprint={1511.02403},
  arxivPrefix={arXiv}
}

@book{cox2011toric,
  title={Toric Varieties},
  author={Cox, D.A. and Little, J.B. and Schenck, H.K.},
  isbn={9780821848197},
  lccn={2010053054},
  series={Graduate studies in mathematics},
  url={https://books.google.com/books?id=AoSDAwAAQBAJ},
  year={2011},
  publisher={American Mathematical Society}
}

@book{Dolgachev_2012,
    place={Cambridge}, 
    title={Classical Algebraic Geometry: A Modern View}, 
    publisher={Cambridge University Press}, 
    author={Dolgachev, Igor V.}, 
    year={2012}
}

@book{ratcliffe2006foundations,
  title={Foundations of Hyperbolic Manifolds},
  author={Ratcliffe, J.},
  isbn={9780387331973},
  lccn={94008958},
  series={Graduate Texts in Mathematics},
  url={https://books.google.com/books?id=JV9m8o-ok6YC},
  year={2006},
  publisher={Springer New York}
}

@article{virtanen2020scipy,
  title   = {SciPy 1.0: Fundamental Algorithms for Scientific Computing in Python},
  author  = {Virtanen, Pauli and Gommers, Ralf and Oliphant, Travis E. and et al.},
  journal = {Nature Methods},
  volume  = {17},
  pages   = {261--272},
  year    = {2020},
  doi     = {10.1038/s41592-019-0686-2}
}

@article{Brodie:2020fiq,
    author = "Brodie, Callum R. and Constantin, Andrei and Lukas, Andre",
    title = "{Flops, Gromov-Witten invariants and symmetries of line bundle cohomology on Calabi-Yau three-folds}",
    eprint = "2010.06597",
    archivePrefix = "arXiv",
    primaryClass = "hep-th",
    doi = "10.1016/j.geomphys.2021.104398",
    journal = "J. Geom. Phys.",
    volume = "171",
    pages = "104398",
    year = "2022"
}

@article{Brodie:2021nit,
    author = "Brodie, Callum R. and Constantin, Andrei and Lukas, Andre and Ruehle, Fabian",
    title = {{Geodesics in the extended K{\"a}hler cone of Calabi-Yau threefolds}},
    eprint = "2108.10323",
    archivePrefix = "arXiv",
    primaryClass = "hep-th",
    reportNumber = "CERN-TH-2021-123",
    doi = "10.1007/JHEP03(2022)024",
    journal = "JHEP",
    volume = "03",
    pages = "024",
    year = "2022"
}
\inputencoding{utf8}

\end{document}